\documentclass[longauth,doublecolumn]{aa} 

\usepackage[utf8]{inputenc}
\usepackage{booktabs}
\makeatletter 
\newcommand\compacttablefoot{\renewcommand*\aa@tablefootfont{\scriptsize}%
  \renewcommand*\aa@tablefootnamefont{\scriptsize\bfseries}}
\makeatother
\usepackage{rotating}
\usepackage{float}
\usepackage[caption = false]{subfig}
\usepackage{graphicx}
\usepackage{natbib}
\usepackage{txfonts}
\usepackage{booktabs}
\usepackage{amsmath}
\usepackage{amsfonts}
\usepackage{amssymb}
\bibpunct{(}{)}{;}{a}{}{,}
\usepackage[english]{babel}
\usepackage{longtable}
\usepackage{placeins}

\usepackage[normalem]{ulem}

\usepackage{url}
\usepackage{hyperref}
\hypersetup{
    colorlinks = true,
    linkcolor = blue,
    anchorcolor = blue,
    citecolor = blue,
    filecolor = blue,
    urlcolor = blue
    }
    
\usepackage[table,dvipsnames]{xcolor}
\usepackage{booktabs} 

\usepackage{CJKutf8}
\newcommand{\orcid}[1]{\href{https://orcid.org/#1}{\includegraphics[width=10pt]{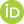}}}

\newcommand{\opticalspectra}{41}
\newcommand{\nirspectra}{7}

\newcommand{\texp}{60754.5}
\newcommand{\texperr}{60754.5 \pm 2.0}

\begin{document}

\makeatletter
\g@addto@macro\@enddocumenthook{\NAT@swatrue\let\bibcite\NAT@testdef}
\makeatother

\title{Among the few: Shock cooling and indications of central-engine power in the Type Ib supernova 2025few}

\titlerunning{Shock cooling and central-engine power in SN~2025few}

\authorrunning{Stritzinger et al.}

\author{ 
M. D. Stritzinger\inst{\ref{uni:aarhus}}\orcid{0000-0002-5571-1833}
\and 
S. Bose\inst{\ref{uni:aarhus}}\orcid{0000-0003-3529-3854}
\and 
P. A. Mazzali\inst{\ref{uni:LJM}}\orcid{0000-0001-6876-8284}
\and 
P.~Lundqvist\inst{\ref{uni:stockholm}}\orcid{0000-0003-0065-2933}
\and 
S. J. Smartt\inst{\ref{uni:oxford},\ref{uni:qub}}\orcid{0000-0002-8229-1731}
\and 
C. R. Burns\inst{\ref{uni:OCIW}}\orcid{0000-0003-4625-6629}
\and 
R. Chiba\inst{\ref{uni:tokyo},\ref{uni:sokendai}}\orcid{0009-0003-4594-3715}
\and 
L.~Galbany\inst{\ref{uni:CSIC},\ref{uni:IEEC}}\orcid{0000-0002-1296-6887}
\and 
C. P. Guti\'errez\inst{\ref{uni:CSIC},\ref{uni:IEEC}}\orcid{0000-0003-2375-2064}
\and 
W.~Hoogendam\inst{\ref{uni:hawaii}}\orcid{0000-0003-3953-9532}
\and 
K. Medler\inst{\ref{uni:hawaii}}\orcid{0000-0001-7186-105X}
\and 
N. Morrell\inst{\ref{uni:LCO}}\orcid{0000-0003-2535-3091}
\and
T. Nagao\inst{\ref{uni:tokyo}}\orcid{0000-0002-3933-7861} 
\and 
A. L. Piro\inst{\ref{uni:OCIW}}\orcid{0000-0001-6806-0673}
\and 
E. M. J{\o}rgensen\inst{\ref{uni:aarhus}}\orcid{0009-0000-7988-626X}
\and 
F. R{\o}n\inst{\ref{uni:aarhus}}\orcid{0009-0009-2366-863X}
\and 
C. Storgaard\inst{\ref{uni:aarhus}}
\and 
C. Ashall\inst{\ref{uni:hawaii}}\orcid{0000-0002-5221-7557}
\and 
K. Auchettl\inst{\ref{uni:UoM},\ref{uni:OzGrav}}\orcid{0000-0002-4449-9152}
\and
M. C. Bersten\inst{\ref{uni:laplata},\ref{uni:laplata2},\ref{uni:IPMU}}\orcid{0000-0002-6991-0550}
\and 
Y.-Z. Cai \begin{CJK*}{UTF8}{gbsn}(蔡永志)\end{CJK*}
\inst{\ref{uni:padua},\ref{uni:ICESUN}}\orcid{0000-0002-7714-493X}
\and 
P. Charalampopoulos\inst{\ref{uni:CSIC},\ref{uni:FINCA}}\orcid{0000-0002-0326-6715}
\and 
M. Dennefeld\inst{\ref{uni:IAP}}\orcid{0000-0002-8197-5410}
\and 
D. D. Desai\inst{\ref{uni:hawaii}}\orcid{0000-0002-2164-859X}
\and 
N. Elias Rosa\inst{\ref{uni:padua},\ref{uni:CSIC}}\orcid{0000-0002-1381-9125}
\and
M. Gromadzki\inst{\ref{uni:warsaw}}\orcid{0000-0002-1650-1518}
\and 
J. T. Hinkle\inst{\ref{uni:illinois},\ref{uni:Simons},\ref{uni:fellow}}\orcid{0000-0001-9668-2920}
\and 
E. Y. Hsiao\inst{\ref{uni:FSU}}\orcid{0000-0003-1039-2928}
\and 
M. E. Huber\inst{\ref{uni:hawaii}}\orcid{0000-0003-1059-9603}
\and 
T. Kangas\inst{\ref{uni:FINCA},\ref{uni:turku}}\orcid{0000-0002-5477-0217}
\and 
H. Kuncarayakti\inst{\ref{uni:turku},\ref{uni:FINCA}}\orcid{0000-0002-1132-1366}
\and 
T. Kravtsov\inst{\ref{uni:turku},\ref{uni:FINCA}}\orcid{0000-0003-0955-9102}
\and
K. Matilainen\inst{\ref{uni:turku}}\orcid{0000-0002-8111-4581}
\and 
T. J. Moriya\inst{\ref{uni:tokyo},\ref{uni:sokendai},\ref{uni:monash}}\orcid{0000-0003-1169-1954}
\and 
T. E. Müller-Bravo\inst{\ref{uni:TrinityDublin},\ref{uni:Prat}}\orcid{0000-0003-3939-7167}
\and 
A. Reguitti\inst{\ref{uni:padua}}\orcid{0000-0003-4254-2724}
\and 
L. M. Roman Aguilar\inst{\ref{uni:laplata},\ref{uni:laplata2}}\orcid{0009-0000-9810-4702}
\and 
B.\,E. Tucker\inst{\ref{uni:ANU},\ref{uni:ANUpublic}}\orcid{0000-0002-4283-5159} 
\and 
M. A. Tucker\inst{\ref{uni:OSU}}\orcid{0000-0002-2471-8442}
\and 
H. Xiao\inst{\ref{uni:FSU}}\orcid{0009-0006-9436-7197}
}

\institute{
Department of Physics and Astronomy, Aarhus University, Ny Munkegade 120, DK-8000 Aarhus C, Denmark\label{uni:aarhus}
\and
Astrophysics Research Institute, Liverpool John Moores University, IC2, 146 Brownlow Hill, Liverpool L3 5RF, UK\label{uni:LJM}
\and
The Oskar Klein Centre, Department of Astronomy, Stockholm University, AlbaNova, 10691 Stockholm, Sweden\label{uni:stockholm}
\and
Department of Physics, University of Oxford, Keble Road, Oxford OX1 3RH, UK\label{uni:oxford}
\and 
Astrophysics Research Centre, School of Maths and Physics, Queen's University Belfast, Belfast BT7 1NN, UK\label{uni:qub}
\and 
Observatories of the Carnegie Institution for Science, 813 Santa Barbara St., Pasadena, CA 91101, USA\label{uni:OCIW}
\and 
National Astronomical Observatory of Japan, National Institutes of Natural Sciences, 2-21-1 Osawa, Mitaka, Tokyo 181-8588, Japan\label{uni:tokyo}
\and 
Graduate Institute for Advanced Studies, SOKENDAI, 2-21-1 Osawa, Mitaka, Tokyo 181-8588, Japan\label{uni:sokendai}
\and
Institute of Space Sciences (ICE, CSIC), Campus UAB, Carrer de Can Magrans, s/n, E-08193 Barcelona, Spain\label{uni:CSIC}
\and 
Institut d’Estudis Espacials de Catalunya (IEEC), E-08034 Barcelona, Spain\label{uni:IEEC}
\and
Institute for Astronomy, University of Hawai'i, 2680 Woodlawn Drive, Honolulu, HI 96822, USA\label{uni:hawaii}
\and
Las Campanas Observatory, Casilla 601, La Serena, Chile\label{uni:LCO}
\and
School of Physics, The University of Melbourne, Parkville, VIC 3010, Australia\label{uni:UoM}
\and
OzGrav: The ARC Centre of Excellence for Gravitational Wave Discovery, Melbourne VIC 3010, Australia\label{uni:OzGrav}
\and
 Facultad de Ciencias Astronómicas y Geofísicas, Universidad Nacional de La Plata, Paseo del Bosque S/N B1900FWA, La Plata, Argentina\label{uni:laplata}
\and 
Instituto de Astrofísica de La Plata, CONICET-UNLP, Paseo del Bosque S/N B1900FWA, La Plata, Argentina\label{uni:laplata2}
\and
Kavli IPMU (WPI), UTIAS, The University of Tokyo, Kashiwa, Chiba 277-8583, Japan\label{uni:IPMU}
\and 
INAF - Osservatorio Astronomico di Padova, Vicolo dell’Osservatorio 5, I-35122 Padova, Italy\label{uni:padua}
\and
International Centre of Supernovae (ICESUN), Yunnan Key Laboratory of Supernova Research, Yunnan Observatories, Chinese Academy of Sciences (CAS), Kunming, 650216, China\label{uni:ICESUN}
\and
Finnish Centre for Astronomy with ESO (FINCA), FI-20014 University of Turku, Finland\label{uni:FINCA}
\and
Institut d'Astrophysique de Paris (IAP), Sorbonne Universite, CNRS, Paris, France\label{uni:IAP}
\and 
Astronomical Observatory, University of Warsaw, Al. Ujazdowskie 4, 00-478 Warszawa, Poland\label{uni:warsaw}
\and
Department of Astronomy, University of Illinois Urbana-Champaign, 1002 West Green Street, Urbana, IL 61801, USA\label{uni:illinois}
\and
NSF-Simons AI Institute for the Sky (SkAI), 172 E. Chestnut St., Chicago, IL 60611, USA\label{uni:Simons}
\and
NHFP Einstein Fellow\label{uni:fellow}
\and
Department of Physics, Florida State University, 77 Chieftain Way, Tallahassee, FL 32306, USA\label{uni:FSU}
\and
Department of Physics and Astronomy, FI-20014 University of Turku, Finland\label{uni:turku}
\and
School of Physics and Astronomy, Monash University, Clayton, VIC 3800, Australia\label{uni:monash}
\and
School of Physics, Trinity College Dublin, The University of Dublin, Dublin 2, Ireland\label{uni:TrinityDublin}
\and
Instituto de Ciencias Exactas y Naturales (ICEN), Universidad Arturo Prat, Chile\label{uni:Prat}
\and
Mt Stromlo Observatory, The Research School of Astronomy and Astrophysics, Australian National University, ACT 2611, Australia\label{uni:ANU}
\and
Australian National Centre for the Public Awareness of Science, Australian National University, ACT 2601, Australia\label{uni:ANUpublic}
\and
CCAPP Fellow, Center for Cosmology and Astroparticle Physics, The Ohio State University, 191 West Woodruff Ave, Columbus, OH 43210, USA\label{uni:OSU}
}
\abstract{We present optical and near-infrared photometry, spectroscopy, and imaging polarimetry of the slowly evolving Type~Ib supernova (SN)~2025few, first detected $+1.9$\, rest-frame days after the estimated explosion epoch and followed to $+329$\,days. The light curves resolve the rise and decline of an initial cooling peak, with maximum at $\simeq+3.9$\,days and a local minimum at $\simeq+7.3$\,days (a rise of $\simeq2.0$ and a decline of $\simeq3.4$ days), followed by a broad $\simeq50$\,day rise reaching peak $M_r=-18.9$\,mag. Transient \ion{N}{iii}/\ion{C}{iii} and \ion{He}{ii} emission at $+3.8$\,days disappears by $+11$\,days, constraining the flash-ionized material to $\sim(1.0$--$2.5)\times10^{15}$\,cm if its disappearance reflects ejecta overtaking the emitting region, while an analytic cooling fit gives $\simeq4.4\times10^{12}$\,cm ($\simeq63\,R_{\odot}$) for the extent of the emitting material, a radius that is model dependent at the factor-of-several level.  P\,Cygni \ion{He}{i} features subsequently emerge, and broad-band polarization reaches $\simeq1.9\%$ near maximum, consistent with substantially aspherical ejecta. Among the radioactive-only and hybrid models fitted to the bolometric light curve, the $^{56}$Ni plus magnetar model has the highest Bayesian evidence for the adopted priors, with  $M_{ej}\simeq11\,M_\odot$, $M_{Ni}$ constrained by the light curve only to  $\lesssim0.34\,M_\odot$, an initial spin period of  $\simeq14$\,ms, and a magnetic field of $\simeq3.2\times10^{14}$\,G.
At nebular epochs, the spectra resemble those of SN~2012au and magnetar-powered nebular models of \citet{Dessart2024}. A one-zone non-LTE fit to the line-emitting nebular component, with the underlying blue continuum assigned to a non-radioactive source, yields $M_{Ni}=0.28\,M_\odot$ and  $\simeq1.5\,M_\odot$ of oxygen- and carbon-rich material, although blueshifted [\ion{O}{i}] components at $\sim2000$\,km\,s$^{-1}$ are not reproduced.  Taken together, these properties suggest that SN~2025few harbors a magnetar whose relatively long initial spin period and strong magnetic field resemble those inferred for the luminous He-rich SNe~2005bf and 2012au, rather than the faster-spinning engines associated with SNe\,Ic-BL.}
\date{Received date / Accepted date }


\maketitle
\nolinenumbers
   
\section{Introduction}
\label{sec:introduction}

Stripped-envelope supernovae (SE SNe) are the explosions of massive stars that have lost most of their H envelopes, and in some cases a substantial fraction if not all of their He before undergoing core collapse. This progressive degree of envelope stripping underpins the spectroscopic sequence Type\,IIb $\rightarrow$ Type\,Ib $\rightarrow$ Type\,Ic, extending from H-poor events that retain detectable H, through H-deficient but He-rich explosions, to events deficient in both H and He. 
Homogeneous photometric and spectroscopic samples show broad distributions of luminosity, color, rise time, line velocity, ejecta mass, and nebular properties, demonstrating substantial diversity in envelope stripping, mixing, explosion physics, and stellar parameters at the moment of explosion \citep[e.g.,][]{Prentice2016,Taddia2018,Anderson2019,Modjaz2019,Prentice2019,Shivvers2019,Sollerman2022,Karamehmetoglu2023,Rodriguez2023}. Photometry obtained within days of explosion provides valuable insight into the structure of the outermost layers of SE SN progenitors. SNe\,IIb can exhibit prominent post-shock-breakout (SBO) cooling emission. The archetypal SN~1993J displayed a pronounced early peak followed by a cooling tail \citep{Richmond1994,Richmond1996}. Recent high-cadence surveys have shown that while some SNe\,IIb exhibit similar early excesses, others do not, likely reflecting differences in the extent and mass of their residual H envelopes, or the degree to which the progenitors possess extended versus compact outer layers \citep{Chevalier2010,Ayala2025}. Comparable post-SBO cooling tails have been identified in only a handful of SNe\,Ib, where the signatures are generally weaker and shorter lived. For example, SN~1999ex and LSQ13abf exhibit their most prominent early excesses in the bluer passbands. Modeling of these early cooling tails provides a  means of constraining the progenitor radius and the structure of the remaining envelope \citep[][hereafter S2020]{Stritzinger2020}.

The early light curve and spectral sequence are informative when analyzed together. Cooling constrains the outer-envelope structure, while the subsequent appearance of He lines and the possible presence of flash-ionized circumstellar material (CSM) help distinguish a He-rich ejecta from an interaction-dominated spectrum \citep{Chevalier2010}. The timing of the He lines also constrains radioactive mixing, since outwardly mixed $^{56}$Ni can excite He early, whereas an extended diluted envelope can delay the emergence of photospheric He features \citep{Dessart2018}. In LSQ13abf, the first spectrum, obtained within 4 days of explosion, showed no clear He I despite strong He I emerging later, consistent with an extended envelope and limited outward $^{56}$Ni mixing (S2020). Early He emission must first be distinguished from flash-ionized circumstellar emission before later \ion{He}{i} P\,Cygni features are used to constrain excitation and mixing in the ejecta.

Early flash spectra provide some of the most direct evidence for material lost shortly before core collapse. The Type~IIb SN~2013cu displayed a hot, highly ionized wind spectrum within hours of explosion, including emission from H, He, C, and N, interpreted as evidence for a dense pre-SN wind \citep{GalYam2014}. Similar short-lived high-ionization features were seen in SN~2018gjx, which evolved from an early CSM-ionized phase to a SN\,IIb-like spectrum and later He-rich interaction \citep{Prentice2020}. The widths of the earliest lines need not directly trace the progenitor-wind velocity because radiative acceleration and electron scattering can broaden the circumstellar emission \citep{Kochanek2019,Dessart2025,Dessart2026}. Flash spectroscopy therefore constrains the composition, density, and radial extent of nearby material, but requires a distinction between transient recombination emission from compact CSM and persistent narrow-line emission produced by sustained interaction. Transient Wolf-Rayet like emission complexes are informative when they occur in otherwise ordinary SE SNe lacking evidence for strong or sustained interaction.

SE SNe also include objects with unusually broad or slowly evolving light curves \citep{Karamehmetoglu2023}. Events such as the SN\,Ib LSQ13abf and the SN\,Ic iPTF15dtg show that an early cooling feature can coexist with a prolonged main peak, motivating models involving radioactive decay, central-engine power, and circumstellar
interaction (CSI) \citep{Taddia2019} and S2020. For iPTF15dtg, a hybrid  $^{56}$Ni decay and magnetar model provided a successful description without persistent signatures of CSI. More broadly, an analysis of 54 SE SNe found evidence that many require an additional non-radioactive power source, plausibly a magnetar \citep{Rodriguez2024}.

Circumstellar structures can also become apparent after maximum light, as seen in SE SNe that develop delayed CSI signatures when their ejecta encounter detached or radially confined CSM \citep[e.g.,][]{Chugai2006,Milisavljevic2015,Kuncarayakti2018,Mauerhan2018,Chandra2020,Sollerman2020,JacobsonGalan2024,Stritzinger2024,Pyykkinen2026,Humina2026,Fremling2026}. Consequently, both rapid early follow-up and long-baseline monitoring are required to relate SE-SN light curves and spectra to their progenitor systems and mass-loss histories. 
\begin{figure*}[!t]
  \centering
\includegraphics[width=0.9\linewidth]{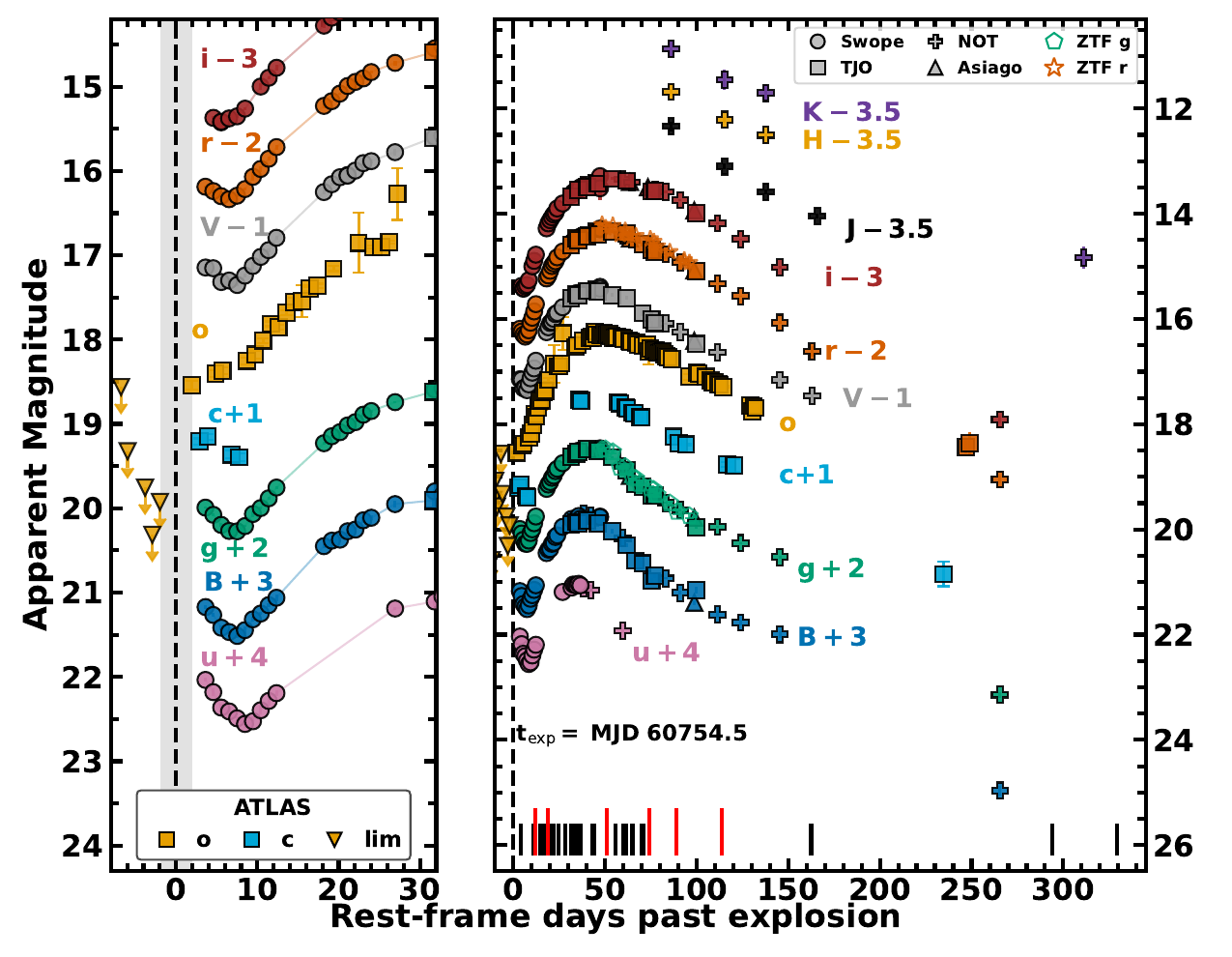}
    \caption{Optical and near-infrared photometry of SN\,2025few. \textit{Left:} Zoom-in on the early-phase evolution showing the post-shock break-out cooling tail documented from the $u$ to $i$ band. \textit{Right:} Full light-curve coverage vertically offset by constants for clarity. Segments at the bottom of the plot indicate phases of optical (black) and NIR (red) spectroscopy.}
   \label{fig:LCs}
\end{figure*}

SN~2025few provides an interesting case study in this context. It is a Type~Ib event discovered within days of explosion and followed with multi-band photometry and optical/NIR spectroscopy. The data reveal an early cooling signature, transient Wolf-Rayet like flash-ionization features, a luminous and broad main peak with a rise time of $\simeq$50~days, and a He-rich spectrum, but no typical signatures of CSI. We present the discovery and follow-up observations, analyze the early and photospheric spectroscopy, compare the late-time spectrum with SE events, and model the bolometric evolution using shock-cooling, radioactive and hybrid models. 
The combined photometric and spectroscopic constraints are then used to discuss the progenitor and the physical origin of the prolonged luminosity.

\section{Discovery and host-galaxy properties}

SN~2025few (ATLAS25cxa) was discovered by The ATLAS project (ATLAS is an asteroid impact early warning system; \citealt{Tonry2018,Smith2020}) on 2025 March 22.47 UT (MJD~60756.47) at $o_m = 18.6$~mag   \citep{Tonry2025}, and recovered by several other surveys.\footnote{see \href{https://www.wis-tns.org/object/2025few/}{https://www.wis-tns.org/object/2025few/}.} 
The recent non-detection and early rise (see Section\,\ref{sec:earlyphot}) prompted rapid follow-up by us and other teams.  
SN~2025few was associated with a SN by the SCAT team \citep{Desai2025}. Its blue and featureless continuum spectrum and some weak high ionisation emission lines made a classification ambiguous, but it was  classified more securely as a SN\,Ib a fortnight later  \citep{Kaur2025}.

The J2000 coordinates of SN~2025few correspond to  R.A. $=\,12^{h}33^{m}20^{s}.84$ and Decl.$=\,+27^{\circ}06^{m}34\farcs43$, placing  it  in the host-galaxy designated within the NASA Extragalactic Database (NED) as WISEA J123320.64+270637.9.
NED  lists a heliocentric redshift of $z= 0.025137 \pm 0.00001$ \citep{Rines2016}, which upon correcting for a Virgo,  Great Attractor and Shapley peculiar velocity model \citep{Mould2000}, is $z= 0.02698 \pm 0.00009$. Adopting the cosmological parameters of $\Omega_\Lambda = 0.73$, $\Omega_m = 0.27$, and an $H_0 = 73.30\pm1.04$ km~s$^{-1}$~Mpc$^{-1}$ \citep{Riess2022}, the  peculiar velocity corrected  redshift corresponds to a luminosity distance $D_L = 112.7\pm1.65$ Mpc, or a distance modulus $\mu = 35.260
\pm 0.032$ mag.
Throughout this work the heliocentric redshift is used to transform spectra to
the rest frame, while the peculiar-velocity-corrected redshift is adopted for the
luminosity distance and hence for the absolute flux scale. 

According to \citet{Schlafly2011}, the Milky Way reddening along the line of sight to SN~2025few corresponds to a color excess of $E(B-V)_{MW} = 0.018$ mag, equivalent to a visual extinction of $A_V^{MW} = 0.056$ mag. The \ion{Na}{i}\,D absorption in our highest-resolution spectrum, obtained with WiFeS at $+42.9$~days, provides only a weak upper limit on host reddening (Fig.~\ref{fig:NaID}). The colors of SN~2025few, corrected for Milky Way extinction, instead match the intrinsic colors of Type~Ib SNe (Sect.~\ref{sec:colors}), and we therefore conclude that host-galaxy reddening is minimal.

Host-galaxy properties of SN~2025few were retrieved from the \texttt{Blast} platform \citep{Jones2024}\footnote{\href{https://blast.scimma.org/transients/2025few/}{https://blast.scimma.org/transients/2025few/}.}, which derives physical parameters via spectral energy distribution (SED) fitting. The fitting is performed with the \texttt{Prospector}-$\alpha$ framework assuming a nonparametric star formation history \citep{Leja2019,Johnson2021_prospector,Jones2024}.
According to the global \texttt{Blast} results, the stellar mass is $\log_{10}(M_\ast/M_\odot)=9.04^{+0.12}_{-0.12}$, corresponding to $M_\ast \approx 1.1\times10^{9}\,M_\odot$. The star-formation rate is $\log_{10}(\mathrm{SFR}/M_\odot\,\mathrm{yr^{-1}})=-0.60^{+0.31}_{-0.37}$, corresponding to $\mathrm{SFR}\approx0.25\,M_\odot\,\mathrm{yr^{-1}}$, and the specific star-formation rate is $\log_{10}(\mathrm{sSFR}/\mathrm{yr^{-1}})=-9.62^{+0.30}_{-0.35}$, corresponding to $\mathrm{sSFR}\approx2.4\times10^{-10}\,\mathrm{yr^{-1}}$. The mass-weighted stellar age is $6.99^{+1.63}_{-1.35}$~Gyr. The stellar metallicity is sub-solar, with $\log_{10}(Z_\ast/Z_\odot) = -1.08^{+0.38}_{-0.45}$, corresponding to $Z_\ast \approx 0.08\,Z_\odot$ and a plausible range of $\sim 0.03$--$0.2\,Z_\odot$, adopting the solar abundance scale of \citet{Asplund2009}.  
The local \texttt{Blast} SED fit yields properties broadly consistent with the global host, with a lower stellar mass and star-formation rate reflecting the smaller physical region sampled. The inferred local stellar metallicity is also lower than the global value, suggesting that SN~2025few exploded in a relatively metal-poor environment.
Taken together, these properties indicate that the host is a low-mass, star-forming galaxy with an intermediate-age stellar population, characteristic of dwarf galaxies in the nearby Universe. 

\section{Observations}
\label{sec:obs}

Optical $uBgVri$ imaging of SN~2025few was obtained through the POISE \citep{Burns2021} and NUTS2 programs with the 1-m Swope telescope, the 0.8-m Joan Or\'o Telescope (TJO), the Nordic Optical Telescope (NOT), and the Asiago 67/92-cm Schmidt telescope, yielding 270 measurements between $+4$ and $+266$~days. These are complemented by 102 one-day stacked ATLAS $c$/$o$ \citep{Tonry2018,Shingles2021} measurements, two nightly means in the ATLAS wide ($w$) filter, and 28 ZTF $g$/$r$ \citep{Masci2023} forced-photometry measurements, and by NOT (+ NOTCam) $JHK$ imaging between $+86$ and $+312$~days. Photometry was measured by PSF fitting on host-subtracted images and calibrated to the ATLAS REFCAT2 catalog. The photometry table, available at the CDS, also lists the ATLAS one-day stacks and the ZTF forced photometry.  The resulting optical and NIR light curves are shown in Fig.~\ref{fig:LCs}.
In addition, imaging polarimetry was obtained with the NOT (+ ALFOSC) in $V$ and $R$ at four epochs between maximum light and $\approx+120$~days (Table~\ref{tab:pol_log}). Details of the reductions are given in Appendix~\ref{app:obs}.

We present \opticalspectra\ optical and \nirspectra\ NIR spectroscopic epochs, spanning $+3.8$ to $+329$~days and $+12$ to $+102$~days, respectively. They were obtained mainly through POISE, NUTS2, SCAT, and ePESSTO+ with UH88 (+ SNIFS), NOT (+ ALFOSC), Magellan Baade (+ IMACS and FIRE), the ANU 2.3-m telescope (+ WiFeS), Keck (+ LRIS), GTC (+ OSIRIS), NTT (+ EFOSC2), and IRTF (+ SpeX), and are supplemented by two further spectra from WISeREP \citep{Ofer2012}. The earliest spectrum, at $+3.8$~days, was reported to TNS as the classification spectrum. The reduction and flux calibration are described in Appendix~\ref{app:obs}. The optical and NIR spectral sequences are shown in Figs.~\ref{fig:optspec} and \ref{fig:nirspec}, respectively. 

\section{Analysis}

\subsection{Early photometry and explosion epoch}
\label{sec:earlyphot}

The optical and NIR light curves exhibit a double-peaked morphology,
comprising an early post-SBO cooling emission component and a much broader main peak
(Fig.~\ref{fig:LCs}). After the early minimum, the optical bands rise for
several weeks, with the redder filters peaking later and remaining broader
than the bluer filters. The post-maximum evolution is similarly wavelength
dependent: the blue bands fade more rapidly, while the red optical bands
decline more slowly. Quantitative peak epochs, absolute magnitudes, and rise
times are derived from Gaussian-process fits in the following subsection.

\begin{figure}[!t]
\centering
\includegraphics[width=\linewidth]{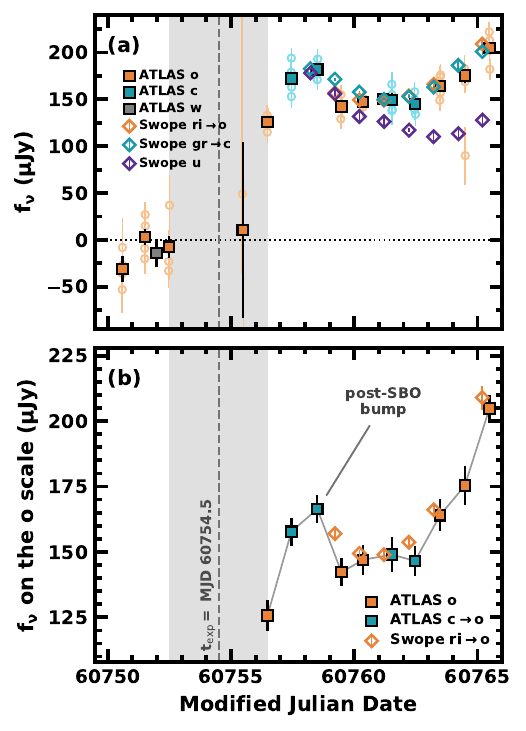}
\caption{Early ATLAS photometry of SN~2025few, in flux.
\textit{(a)} ATLAS $o$, $c$ and $w$ nightly means (filled squares, black error
bars) and individual frames (open circles), with $o$ and $c$ fluxes
synthesised from the Swope $gri$ photometry ($gr\rightarrow c$,
$ri\rightarrow o$) and the Swope $u$ band shown as open diamonds.
\textit{(b)} The same ATLAS nightly means on a common $o$ scale, the $c$
points divided by the measured $c/o$ flux ratio ($c\rightarrow o$); the line
connects them in time order.  In both panels the dashed line and shaded band mark the adopted explosion
epoch, MJD $\texperr$, taken as the midpoint of the interval between the last
constraining non-detection on MJD\,60752.48 and the first detection on MJD\,60756.47.}
\label{fig:early_sbo}
\end{figure}

The explosion epoch of SN~2025few is constrained by the last useful ATLAS
$o$-band non-detection on MJD~60752.48 ($o>20.0$~mag;
$M_o>-15.3$~mag) and the first detection on MJD~60756.47
(Fig.~\ref{fig:early_sbo}). An earlier non-detection on MJD~60751.51 is
deeper ($o>20.4$~mag) but provides a weaker temporal constraint. The
intervening observation on MJD~60755.47 reaches only $o>17.8$~mag,
0.8\,mag brighter than the discovery measurement, and therefore provides
no useful constraint. The midpoint between the last constraining
non-detection and the first detection is adopted as the reference
explosion epoch, $t_{exp,ref}=\mathrm{MJD}~\texp$, with half
the four-day interval, 2.0~days, adopted as its uncertainty.
This corresponds to a uniform probability between the two
constraining epochs. We distinguish this reference epoch from
the explosion epoch $t_{exp}$ inferred by each light-curve
model. Unless otherwise stated, phases throughout this paper are
quoted in rest-frame days relative to $t_{exp,ref}$; the first detection therefore occurred at $+1.9$~days. As shown in
Fig.~\ref{fig:early_sbo}, the early component rises from the first detection
to a maximum near MJD~60758.5 ($\simeq+3.9$~days), before declining to a
local minimum near MJD~60762 ($\simeq+7.3$~days). The observed rise and
decline therefore last  $\simeq 2.0$ and 3.4 rest-frame days,
respectively, and the feature is traced over at least 5.4~days from first
detection to the subsequent minimum.

The identification of the early component is supported independently by the
ATLAS and Swope photometry. The observed ATLAS $o$- and $c$-band fluxes agree
with synthetic measurements constructed from the contemporaneous Swope $gri$
photometry using $c=0.49g+0.51r$ and $o=0.55r+0.45i$ in flux space
(Fig.~\ref{fig:early_sbo}a). The apparently irregular ATLAS evolution
therefore results from the alternating $c$/$o$ cadence and the rapid color
evolution rather than a calibration offset. Placing the ATLAS nightly means
on a common $o$-band scale resolves the rise and decline of the early
component within the ATLAS data alone (Fig.~\ref{fig:early_sbo}b). The
correction applied to the $c$-band points is $-0.10$~mag at the two epochs
defining the early maximum and is negligible thereafter, showing that the
feature is not produced by the alternating filters, although its amplitude is
smaller than suggested by an uncorrected overlay.

The first multiband Swope observations, obtained at $\simeq+3.6$~days,
sampled the early component near maximum and its subsequent decline. From
this epoch to the local minimum preceding the main rise, the transient faded
by 0.52~mag in $u$, 0.34~mag in $B$, 0.28~mag in $g$, 0.21~mag in $V$, and
0.15~mag in $r$. The corresponding minima occurred at
$\simeq8.0$--9.0~days in $u$, $B$, $g$, and $V$, and at $\simeq7.0$~days in
$r$, with Galactic-extinction-corrected absolute magnitudes of
$M_u=-16.54$, $M_B=-16.58$, $M_g=-16.86$, $M_V=-16.78$, and
$M_r=-16.84$~mag. The $i$ band shows only a weak turnover, fading by
0.05~mag to $M_i=-16.77$~mag at $\simeq6.0$~days. The
wavelength-dependent decline supports an origin in cooling shock-heated
material, after which the optical light curves begin their sustained rise
toward the broad main maximum.

\subsection{Photometry and color evolution}
\label{sec:colors}

To characterize the main light-curve peaks, we fit each optical band independently with a Gaussian-process model in a restricted window around maximum light. The resulting peak epochs, apparent and absolute peak magnitudes, and rest-frame rise times are listed in Table~\ref{tab:phot_prop2025few}. 
The quoted uncertainties on $m_{\max}$ reflect the GP-derived uncertainty in the peak apparent magnitude, while the uncertainties on $M_{\max}$ additionally include the distance-modulus and Galactic-reddening uncertainties as described in Table~\ref{tab:phot_prop2025few}.
The peak times show a clear wavelength dependence: the $u$ band reaches maximum first at  MJD$=60789.25\pm1.05$, while the redder bands peak progressively later, with the $i$ band reaching maximum at MJD$=60810.05\pm1.65$. The corresponding rest-frame rise times increase from $33.84\pm2.20$~days in $u$ to $54.09\pm2.52$~days in $i$. SN~2025few reaches peak absolute magnitudes of $M_g=-18.67\pm0.07$ mag, $M_V=-18.69\pm0.06$ mag, and $M_r=-18.87\pm0.06$ mag, approximately 2 mag more luminous than the average SE SN in the CSP-I sample \citep{Stritzinger2018a,Taddia2018} and about 0.3\,mag more luminous than the brightest normal SE SN in that sample. Its broad, slowly evolving light curves  also depart from  the bulk of known He-rich SNe.
After peak, the $r$-band light curve then declines steadily toward the nebular phase. A weighted linear fit over 20--100 rest-frame days after $r$-band maximum gives a decline rate of $1.89\pm0.02$~mag~(100~d)$^{-1}$. Extending the fit to the latest photometric point yields rates of $\sim2.0$--$2.4$~mag~(100~d)$^{-1}$, suggesting that the light curve steepens at later phases.

\begin{figure}[!t]
\includegraphics[width=0.97\linewidth]{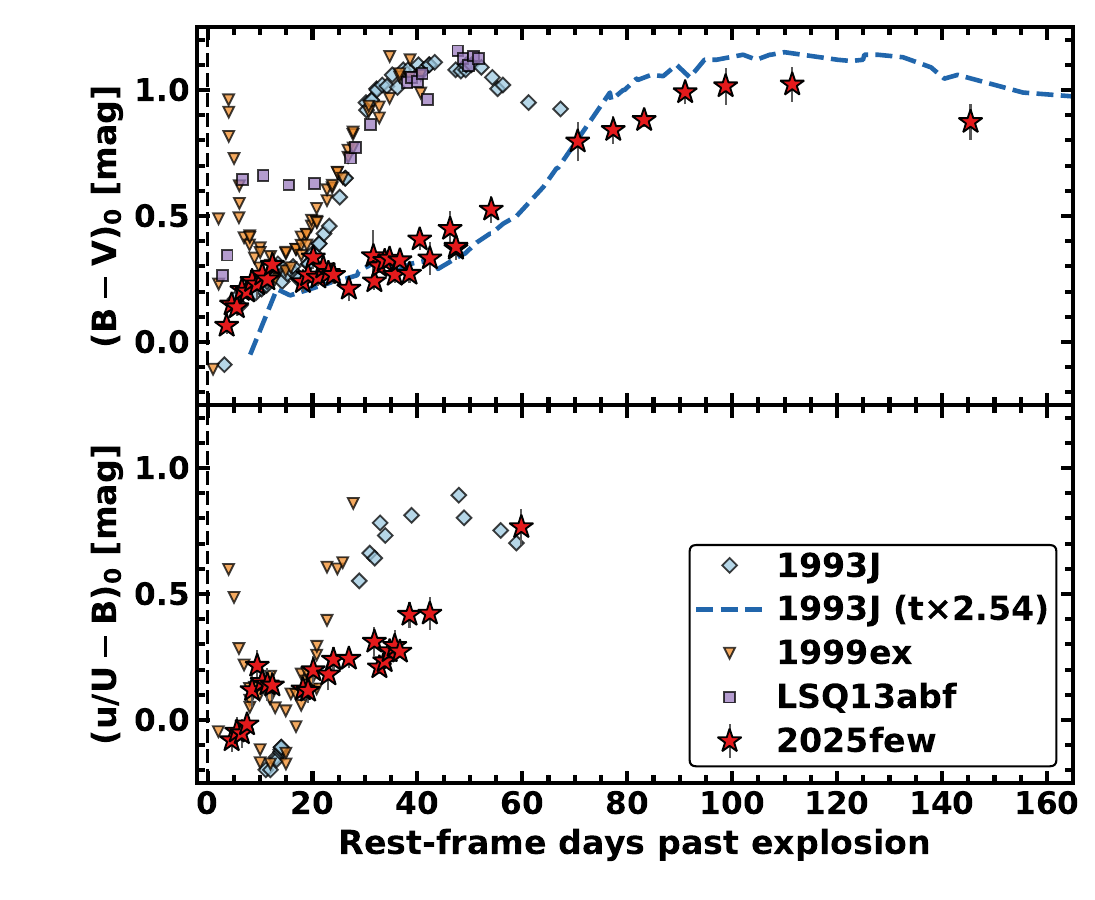}
\caption{Extinction-corrected $(B-V)_0$ (top) and $(u-B)_0$ (bottom) color evolution of SN~2025few compared with the Type~IIb SN~1993J and the Type~Ib SNe~1999ex and LSQ13abf, all of which exhibited a post-shock breakout cooling tail. 
The dashed curve in the upper panel shows the SN~1993J $(B-V)_0$ evolution after stretching its post-explosion time axis by a factor of 2.54 and applying a $+0.04$~mag color offset.}
\label{fig:colors}
\end{figure}

We next turn to Fig.~\ref{fig:colors} which shows the extinction-corrected $(u-B)_0$ and $(B-V)_0$ broad-band color evolution of SN~2025few compared with several SE SNe exhibiting early post-shock-breakout cooling emission, including the Type~IIb SN~1993J \citep{Richmond1994,Richmond1996} and the Type~Ib SNe~1999ex \citep{Stritzinger2002} and LSQ13abf (S2020). Colors were computed by linearly interpolating one band to the epoch of the other, requiring the nearest observation in the interpolated band to be within 1.5 rest-frame days. For SN~1993J, we use the homogeneous, contemporaneous La Palma $U$ and $B$ measurements of \citet{Richmond1994}. 
The timescale over which SN~2025few evolves away from the initial cooling phase is broadly comparable to the transition from shock-cooling emission to radioactive-decay-powered emission inferred for this comparison sample.

During the first $\sim$10 days, SN~2025few exhibits $(B-V)_0 \approx 0.0$--$0.1$ mag, comparable to SN~1993J and the early-excess SNe\,IIb presented by \citet[][their Fig.~17]{Ayala2025}. Moreover, its early reddening is considerably slower than that of  SNe~1999ex and LSQ13abf and more closely resembles the gradual color evolution of SN~1993J. Such behavior is consistent with a prolonged shock-cooling phase produced by an extended envelope or nearby CSM rather than a compact progenitor configuration \citep[e.g.,][]{Chevalier2010,Ayala2025}. This interpretation is supported by the flash-ionization features in the earliest spectrum of SN~2025few \citep{Desai2025}, which indicate ionized material close to the progenitor. Beyond $\sim$20 days the color evolution diverges from all comparison objects. While SNe~1993J, 1999ex, and LSQ13abf continue to redden, reaching $(B-V)_0 \approx 1$ mag around +40 days, SN~2025few remains systematically bluer by $\gtrsim 0.5$\,mag. This persistent blue $(B-V)_0$ color indicates that the optical continuum remains  hotter than in the comparison objects and suggests the presence of an additional source of blue continuum emission.

The evolution of $(u-B)_0$ is more complex. While SN~2025few initially follows the overall reddening trend of the comparison sample, it does so much more gradually. Around $\sim$60 days its $(u-B)_0$ color becomes comparable to that of SN~1993J as the latter evolves back toward the blue. Thereafter, the color evolution of the two events again diverges, with SN~1993J continuing to become bluer while SN~2025few evolves only slowly. The different behavior of $(u-B)_0$ and $(B-V)_0$ suggests that the persistent blue optical colors of SN~2025few cannot be explained solely by a simple temperature difference and may instead reflect changes in the SED, such as  an additional continuum component.

To estimate the host-galaxy reddening, we compare the color evolution of SN~2025few, corrected for Galactic extinction, with the intrinsic color-curve templates of Type~Ib SNe presented by \citet{Stritzinger2018b}. For each color, we compute the weighted mean of the differences between the observed and intrinsic colors over the first 20~days following $V$-band maximum. This yields color excesses of $E(B-V)=-0.10\pm0.15$, $E(V-r)=+0.06\pm0.05$, and $E(V-i)=+0.13\pm0.16$~mag. These estimates are consistent with little to no host-galaxy reddening, and we therefore apply no correction for host-galaxy extinction.

SN~2025few also reddens more slowly than is typical of SNe\,Ib. While its colors closely match the templates during the first few days following maximum, by $+10$~days SN~2025few is $0.37$~mag bluer in $(B-V)$ than the template. This slower color evolution, also evident in the comparison with SN~1993J (Fig.~\ref{fig:colors}), accounts for the negative mean $E(B-V)$ derived above.

\begin{figure*}[!t]
\centering 
 \sidecaption
\includegraphics[width=0.6\linewidth]{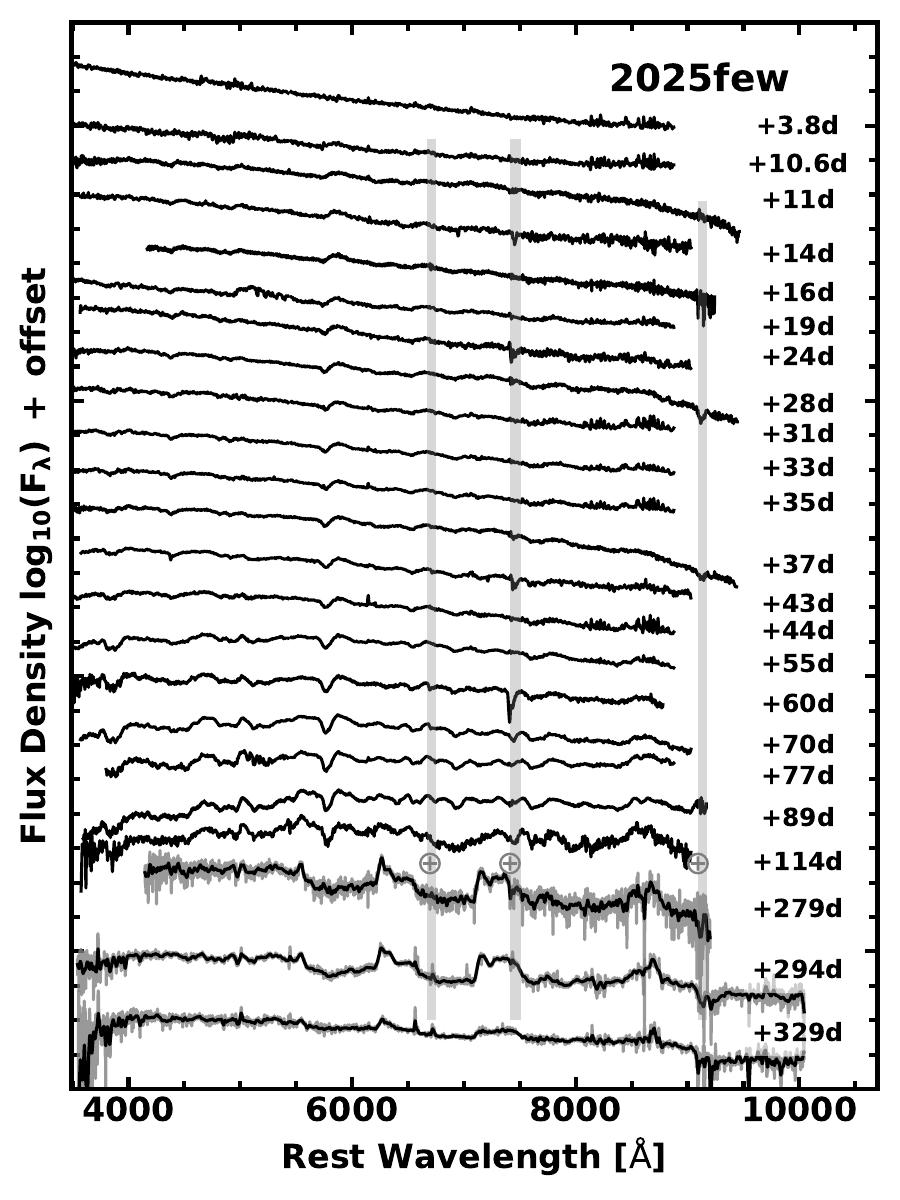}
\caption{Selected  optical spectra of SN~2025few  extending over 300 days post explosion. Regions affected by telluric absorption are shaded in gray and labeled with Earth symbols.} 
\label{fig:optspec}
\end{figure*}

\subsection{Polarimetric evolution}
\label{sec:pol}

The broad-band polarimetric evolution of SN~2025few is shown in
Fig.~\ref{fig:pol}. The ISP was estimated from six field stars measured in the
same images, giving $q_{ISP}=-0.299\pm0.153\%$ and
$u_{ISP}=+0.357\pm0.153\%$, equivalent to $P_{ISP}=0.47\%$ at a
position angle of $65\degr$. The field-star scatter is consistent with the
individual uncertainties, indicating a single foreground ISP. The adopted ISP
and field-star measurements are shown in panel (c). All SN
polarizations quoted below are intrinsic, obtained by subtracting the ISP in
the Stokes plane, $q=q_{obs}-q_{ISP}$ and $u=u_{obs}-u_{ISP}$, with the ISP
uncertainty added in quadrature to $q$ and $u$ and propagated into $P$ and the
polarization angle (PA). The ISP and the SN are nearly antiparallel in the
$q$--$u$ plane at the first epoch, so this subtraction raises the observed
polarization rather than lowering it, from $P_{obs}=1.63\%$ to $1.99\%$ in
$V$ and from $1.23\%$ to $1.47\%$ in $R$. These are the ISP-subtracted moduli, before correction for bias. The modulus is then corrected for its positive bias with
the asymptotic estimator $P=\sqrt{P_{obs}^{2}-\sigma_{P}^{2}}$, set to zero
where $P_{obs}<\sigma_{P}$ \citep[see][for a comparison of
estimators]{Montier2015}. Near maximum, SN~2025few shows strong polarization,
with debiased values of $P_{V}=1.96\pm0.34\%$ and $P_{R}=1.43\pm0.33\%$ in
the $V$ and $R$ bands, respectively, that is the estimator above applied to the ISP-subtracted moduli quoted above. It subsequently declines to
$P\simeq0.2$--$0.8\%$ at $+65$ and $+91$~days, although these measurements are
of low significance once the ISP uncertainty is included. The decline from the
first epoch is significant at only $2.4$--$2.6\sigma$. At $+119$~days, the
$R$-band polarization rises again to $P_{R}=1.76\pm0.55\%$, while the
$V$-band measurement remains poorly constrained. This rise rests on a single epoch and is of marginal significance, $2.2\sigma$ above the weighted mean of the two preceding epochs and $2.5\sigma$ above the $+91$-day measurement alone, while the contemporaneous $V$-band value, $P_{V}=0.67\pm0.66\%$, is consistent with zero. A genuine late increase would be expected if the photosphere receded into aspherical inner ejecta, but a single broad-band point cannot establish it, nor can the change be attributed to the continuum rather than to the polarization of the lines falling within the $R$ bandpass, among them the [\ion{O}{i}] $\lambda\lambda6300,6364$ emission that emerges between these two epochs. It is therefore not interpreted further.
The PA varies with both time and wavelength. At $+42$~days the $V$- and
$R$-band angles differ by $42.8\pm8.1$~degrees, and at $+119$~days by
$78\pm20$~degrees. The corresponding motion in the $q$--$u$ plane is
inconsistent with a single fixed axisymmetric scattering geometry. As the $V$ and $R$ measurements are broad-band, some of the difference may arise from line contributions rather than distinct scattering geometries.

\begin{figure}
\centering
\includegraphics[width=0.8\linewidth]{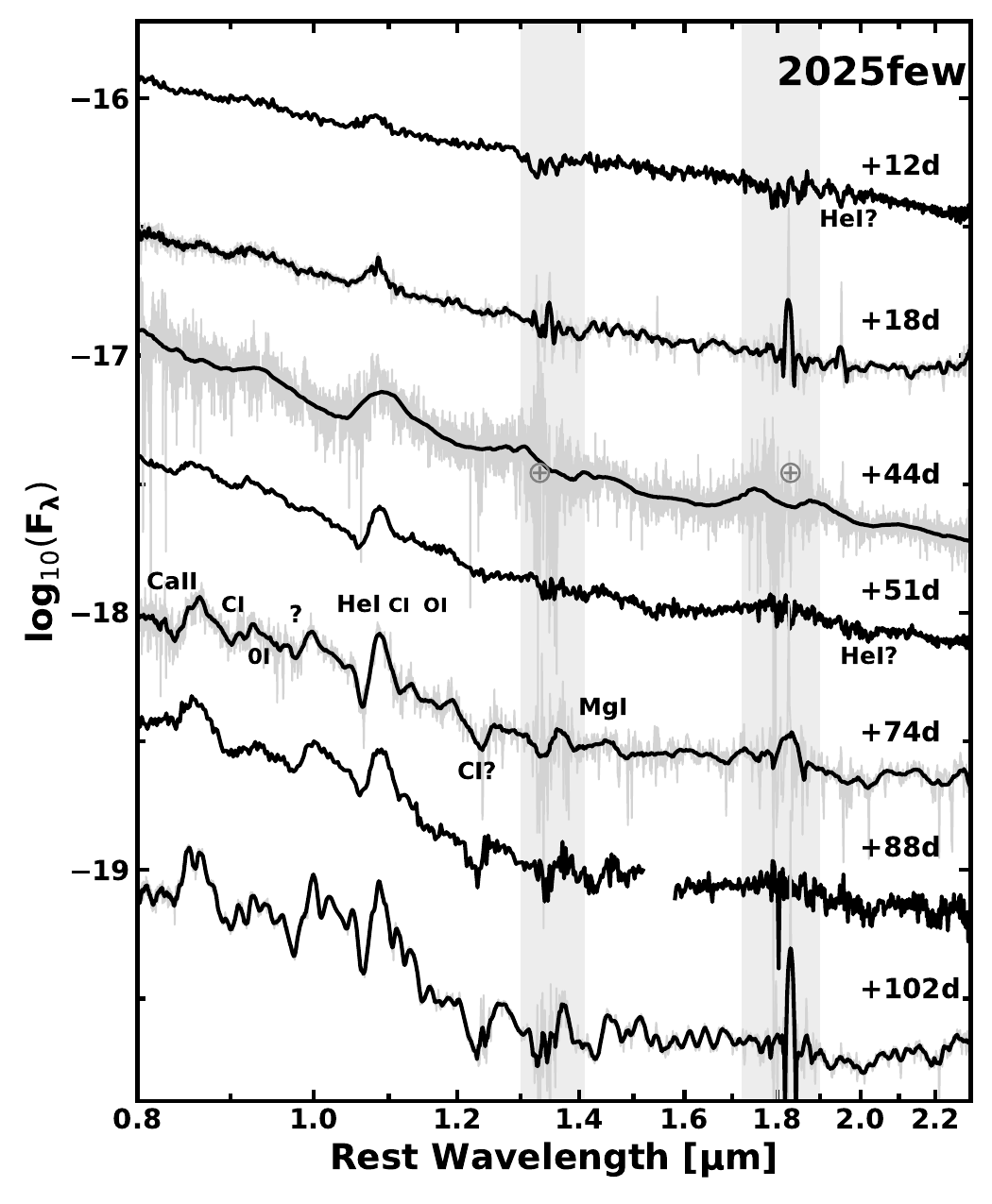}
\vspace{0.3em}

\includegraphics[width=0.8\linewidth]{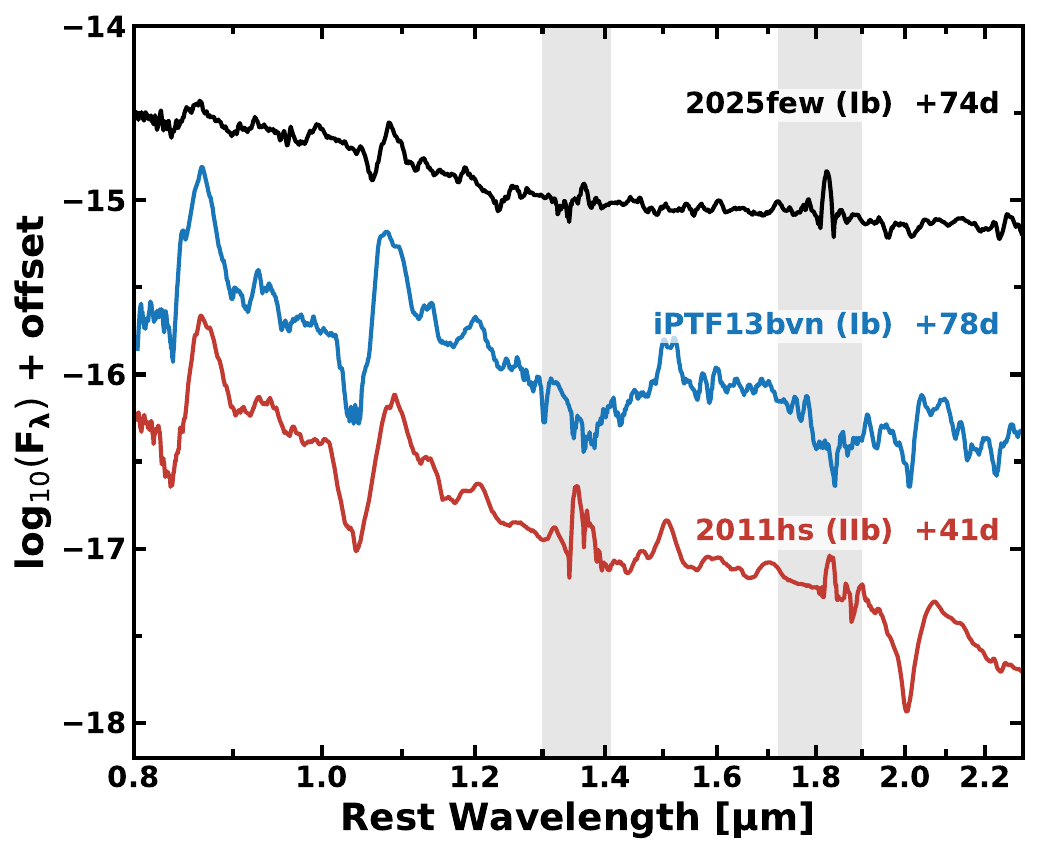}
\caption{\textit{Top:} Near-infrared spectral sequence of SN~2025few
from $+12$ to $+102$~days. \textit{Bottom:}
comparison of SN~2025few at $+74$~days with the Type~Ib iPTF13bvn at
$+78$~days and the Type~IIb SN~2011hs at $+41$~days; references are given in Sect.~\ref{sec:earlyspectra}.}
\label{fig:nirspec}
\end{figure}

The polarization of SN~2025few is high compared with most SE SNe measured to date. The Type~Ib iPTF13bvn shows an intrinsic continuum polarization of only $0.2$--$0.4\%$, corresponding to photospheric asphericities of order $10\%$, or at most $0.7\%$ for an alternative ISP estimate \citep{Reilly2016}. The peculiar SN~2005bf shows continuum polarization near $0.45\%$, with stronger line polarization \citep{Maund2007bf}. A closer analogue is the Type~IIb SN~1993J, with $P\simeq1$--$2\%$, reproduced by simple oblate models with an axial ratio near 0.6 \citep[e.g.,][]{Wang2008,Maund2007}. The first-epoch polarization of SN~2025few lies in this regime.

Broad-band polarimetry alone cannot uniquely determine the ejecta geometry. Polarization at the $1$--$2\%$ level is consistent with substantial asphericity, but the inferred shape depends on viewing angle, line opacity, and ISP, while the wavelength-dependent position angle argues against a single axisymmetric scattering surface. The data do support  aspherical ejecta but do not provide a unique axial ratio.

\subsection{Spectroscopy}

Figures~\ref{fig:optspec} and \ref{fig:nirspec} present the optical and NIR spectral time-series  of SN~2025few, respectively. In the following, the evolution of the spectra extending from the earliest flash-ionization phase through the photospheric and nebular phases is examined.

\subsubsection{Flash-ionization and photospheric spectroscopy}\label{sec:earlyspectra}

\begin{figure}[!t]
\includegraphics[width=0.9\linewidth]{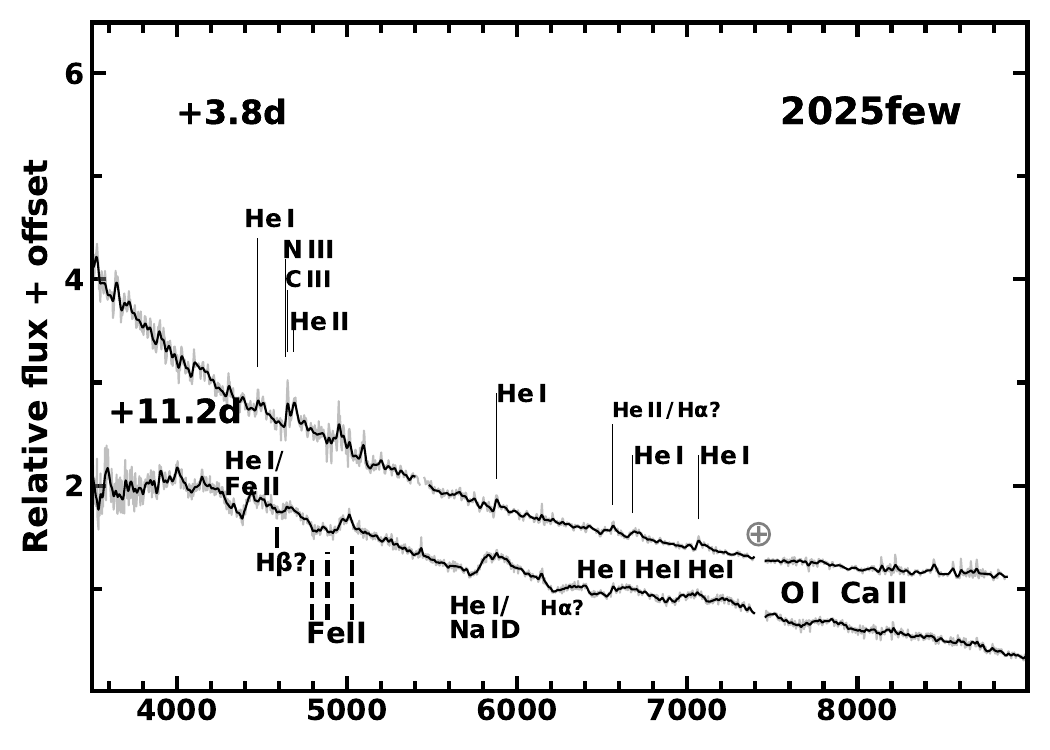}\\
\includegraphics[width=0.9\linewidth]{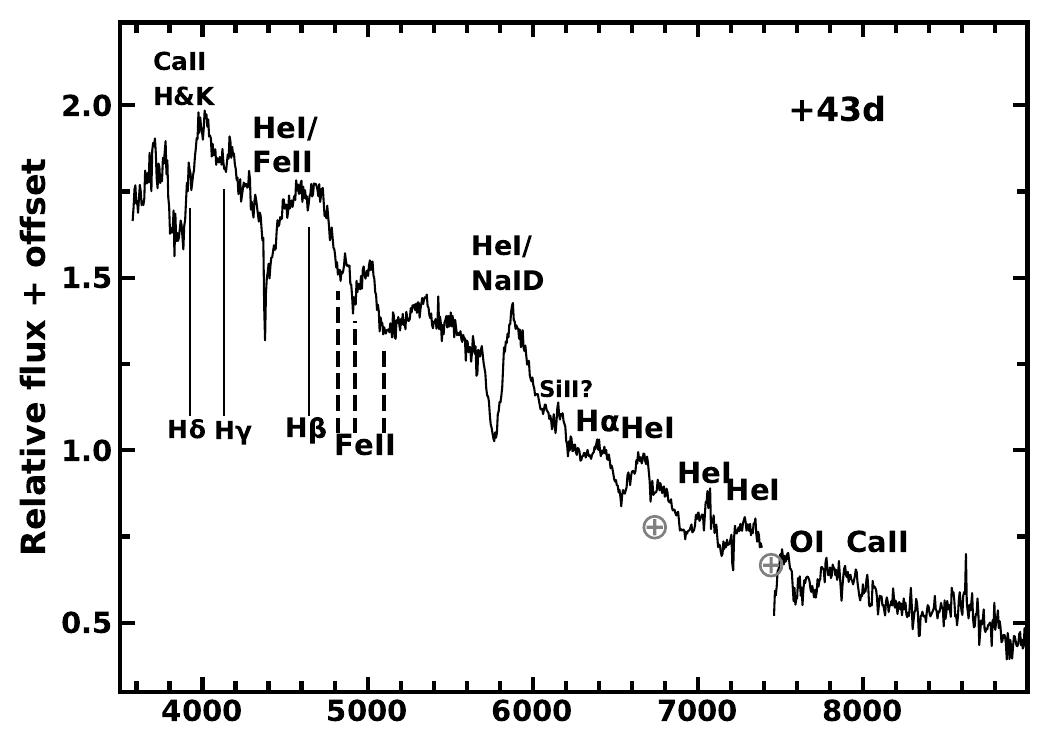}\\
\includegraphics[width=0.9\linewidth]{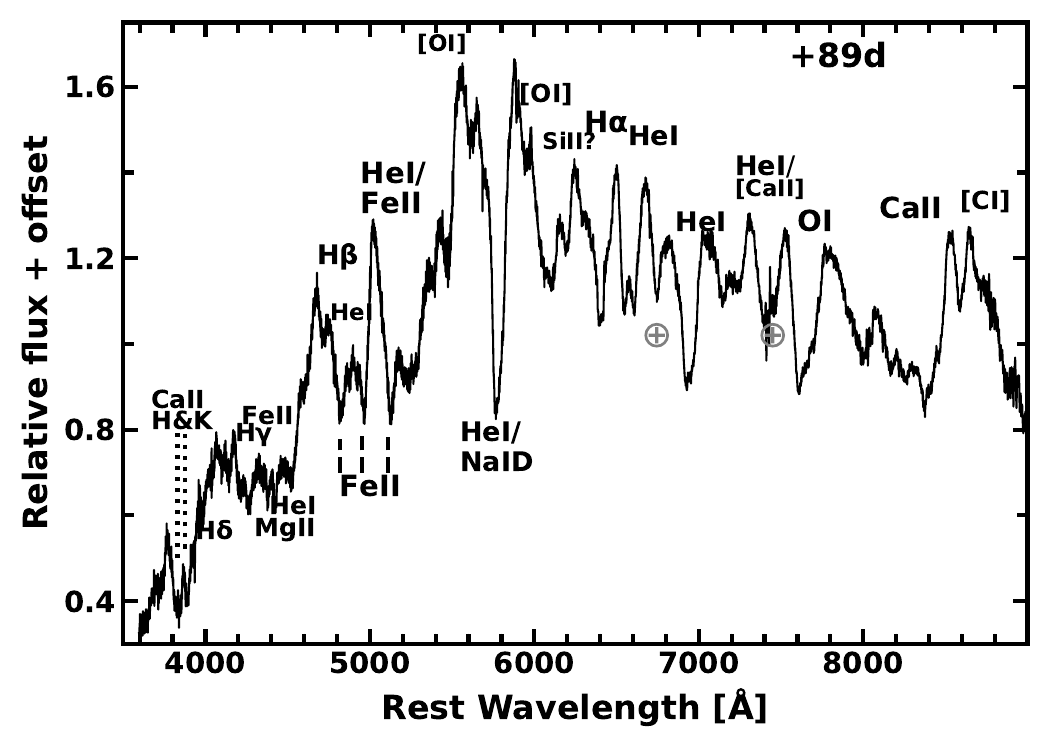}
\caption{Line identifications in spectra of SN~2025few obtained at (top) +3.8 and +11.2 days,  at (middle)  +43 days and at (bottom) +89 days. Spectra are median-normalized and vertically offset.  In the top panel the black curves are Gaussian-smoothed versions of the gray data.}
\label{fig:lineIDs}
\end{figure}

Figure~\ref{fig:lineIDs} highlights representative optical spectra spanning the flash-ionization and photospheric phases together with the principal line identifications discussed below.
The earliest optical spectrum, obtained at $+3.8$ days, has a blue continuum and weak emission in the classical ``Wolf--Rayet bump'' region, including the blended \ion{N}{iii} $\lambda\lambda4634,4641$/\ion{C}{iii} $\lambda4650$ complex and the more distinct \ion{He}{ii} $\lambda4686$ feature. 
Features associated with \ion{Ca}{ii} are also present, while no Balmer feature is detected at this epoch. Weak emission excesses coincide with several expected \ion{He}{i} transitions, including $\lambda4471$, $\lambda5876$, $\lambda6678$, and possibly $\lambda7065$, as expected for recombination in recently ionized CSM. 
A faint feature near 6560~\AA{} (peak $\simeq6564$~\AA{}) may be either H$\alpha$ or \ion{He}{ii} $\lambda6560$; the two lie only $\simeq3$~\AA{} apart, unresolved at the spectral resolution of these data, and the peak position does not discriminate between them. The presence of \ion{He}{ii} $\lambda4686$ implies some contribution from \ion{He}{ii} $\lambda6560$ in the earliest spectrum, while the high-ionization features disappear at later epochs.

After fitting and subtracting the local continuum and simultaneously fitting the two emission components 
of the  \ion{N}{iii} and \ion{C}{iii} blend and the \ion{He}{ii} feature over the range 4560--4790~\AA, we obtained fluxes of $(5.95\pm0.96)\times10^{-16}$ and $(9.70\pm2.18)\times10^{-16}$~erg~s$^{-1}$~cm$^{-2}$, corresponding to formal significances of $6.2\sigma$ and $4.4\sigma$. At 112.7~Mpc their luminosities are $(0.90\pm0.15)\times10^{39}$ and $(1.47\pm0.33)\times10^{39}$~erg~s$^{-1}$, with a blend-to-\ion{He}{ii} flux ratio of $0.61\pm0.17$. The \ion{He}{ii} profile has an observed FWHM of $27.1\pm7.1$~\AA. Adopting an instrumental FWHM resolution of 5~\AA, consistent with the nominal $R\sim1000$ of the SNIFS blue channel, gives a deconvolved FWHM of $26.6\pm7.2$~\AA, or $1700\pm460$~km~s$^{-1}$. This should not be interpreted directly as the wind speed because electron scattering, radiative acceleration, and velocity structure can broaden flash-ionized emission. The width of the \ion{N}{iii}/\ion{C}{iii} blend is therefore not interpreted kinematically. Such transient high-ionization emission is characteristic of nearby material ionized by the shock-breakout and early SN radiation field \citep{GalYam2014,Kochanek2019}. If the disappearance reflects the shock overtaking radially confined material, velocities of $10{,}000$--$25{,}000$~km~s$^{-1}$ imply $R_{CSM}\lesssim(1.0$--$2.5)\times10^{15}$~cm. Recombination, light-travel-time effects, and declining ionization make this estimate model dependent \citep{Kochanek2019,Dessart2025,Dessart2026}.

\begin{figure}[!th]
\includegraphics[width=0.9\linewidth]{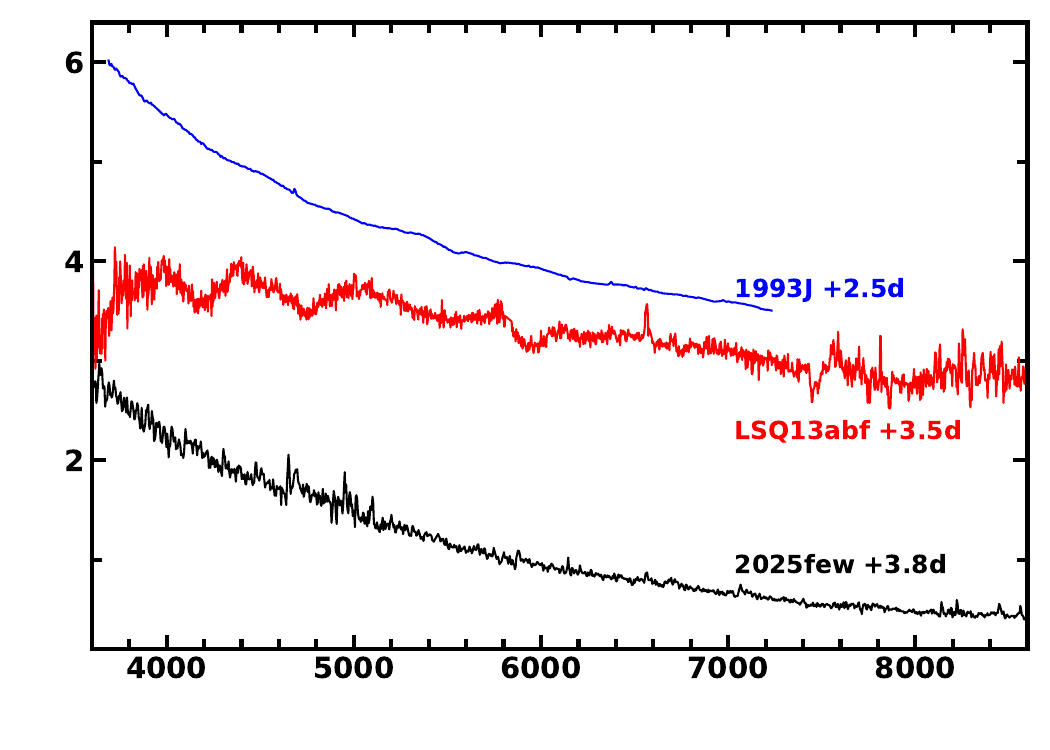}\\
\includegraphics[width=0.9\linewidth]{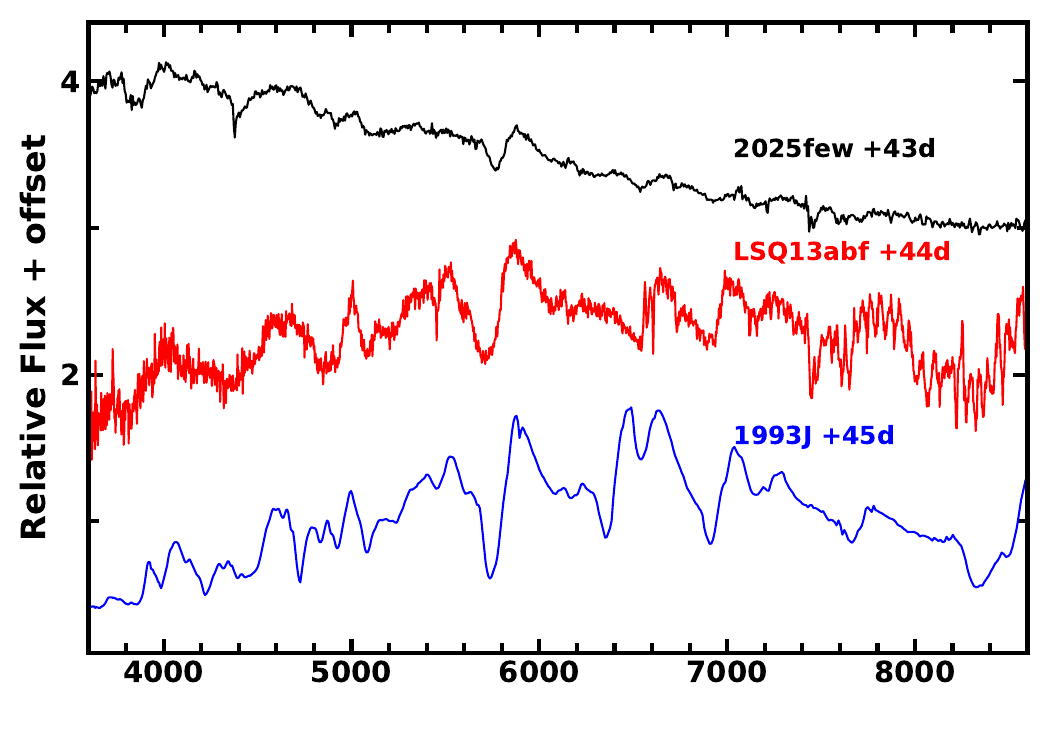}
\includegraphics[width=0.9\linewidth]{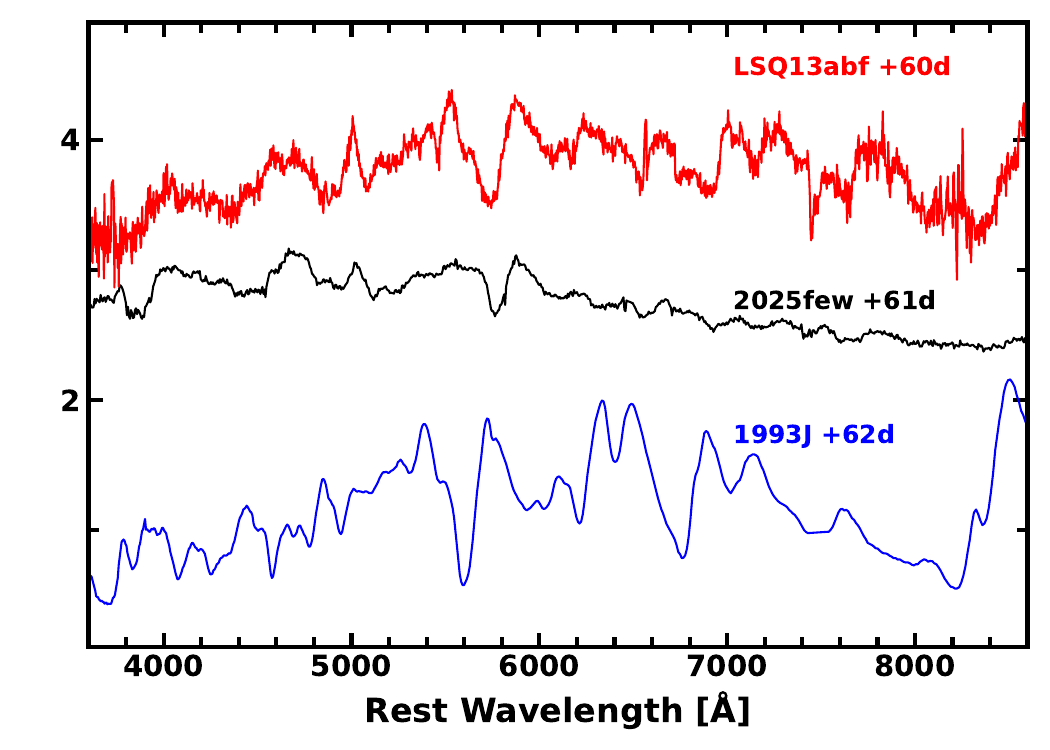}
\caption{Comparison of SN~2025few with spectra of SN~1993J and LSQ13abf at similar post-explosion epochs. Spectra obtained within a few days  (top), six weeks (middle), and  two months after explosion (bottom) are shown.}
\label{fig:speccomp}
\end{figure}

For comparison, the CMFGEN \citep{Hillier1998} grids of \citet{Boian2019,Boian2020} span solar, CNO-processed, and He-rich compositions at approximate phases of +1.0, +1.8, and +3.7~days. After degrading the 100 public spectra to 5~\AA\ FWHM and applying the same two-component measurement over the same wavelength range, 42 models yielded acceptable fits. Two reproduce the observed ratio within $1\sigma$, both He-rich and both with $\dot{M}=3\times10^{-3}\,M_{\odot}\,{\rm yr^{-1}}$, $R_{in}=8.6\times10^{13}$~cm, and $v_w=150$~km~s$^{-1}$. The closer in ratio has $L=1.5\times10^{9}\,L_{\odot}$ and $T_{eff}=32{,}100$~K and gives 0.69, but its \ion{He}{ii} FWHM is only 9.3~\AA. The other has $L=3.9\times10^{8}\,L_{\odot}$ and $T_{eff}=22{,}700$~K and gives 0.77 with a \ion{He}{ii} FWHM of 29.5~\AA, consistent with the $27.1\pm7.1$~\AA\ measured here. The grid is sparsely sampled near the observed ratio, with no model falling between 0.30 and 0.69, and at $2\sigma$ the matching models span all three compositions, so the ratio does not by itself establish He enrichment or constrain $\dot{M}$. In the H-rich CSM morphology sequence of \citet{Dessart2026}, the simultaneous \ion{N}{iii}/\ion{C}{iii} and \ion{He}{ii} emission places SN~2025few in the low-to-moderate ionization regime.

By $+11$ days,  P\,Cygni features attributed to 
\ion{He}{i}/\ion{Na}{i} $\lambda5876$, \ion{He}{i} $\lambda6678$,
and \ion{He}{i} $\lambda7065$  emerge. The epoch at which the \ion{He}{i} features emerge is not localized by the present data. Only one spectrum precedes them, at $+3.8$~days, and at that epoch the spectrum is a smooth blue continuum carrying only the weak Wolf--Rayet bump emission described above, with correspondingly low flux and contrast in the red where \ion{He}{i} $\lambda6678$ and $\lambda\,7065$ fall. It therefore neither detects nor usefully excludes weak photospheric \ion{He}{i}, unlike the spectrum obtained within 4~days of explosion for LSQ13abf (S2020). The next optical spectrum was obtained at $+11$~days, so the emergence is bracketed only between these two epochs. A window of this width does not distinguish outwardly mixed $^{56}$Ni, which would excite He early, from the delayed emergence expected for an extended and diluted envelope \citep{Dessart2018}, and we therefore draw no inference on $^{56}$Ni mixing from the \ion{He}{i} timing. These strengthen as the spectra
evolve, while absorption features associated with   \ion{Fe}{ii} multiplet 42, \ion{O}{i} $\lambda$7773 and the \ion{Ca}{ii} NIR triplet also become
prominent. Beyond the initial flash-ionized phase, none of the optical spectra show the persistent \ion{He}{} emission features ubiquitous among SNe\,Ibn \citep[e.g.,][]{Pastorello2008}. The later \ion{He}{} features instead exhibit broad P\,Cygni profiles associated with the SN ejecta (Fig.~\ref{fig:lineIDs}). From maximum light onward, the spectra of SN~2025few broadly resemble those of the comparison objects shown in Fig.~\ref{fig:speccomp}, although an excess continuum is apparent.

\begin{figure}[!t]
\includegraphics[width=\linewidth]{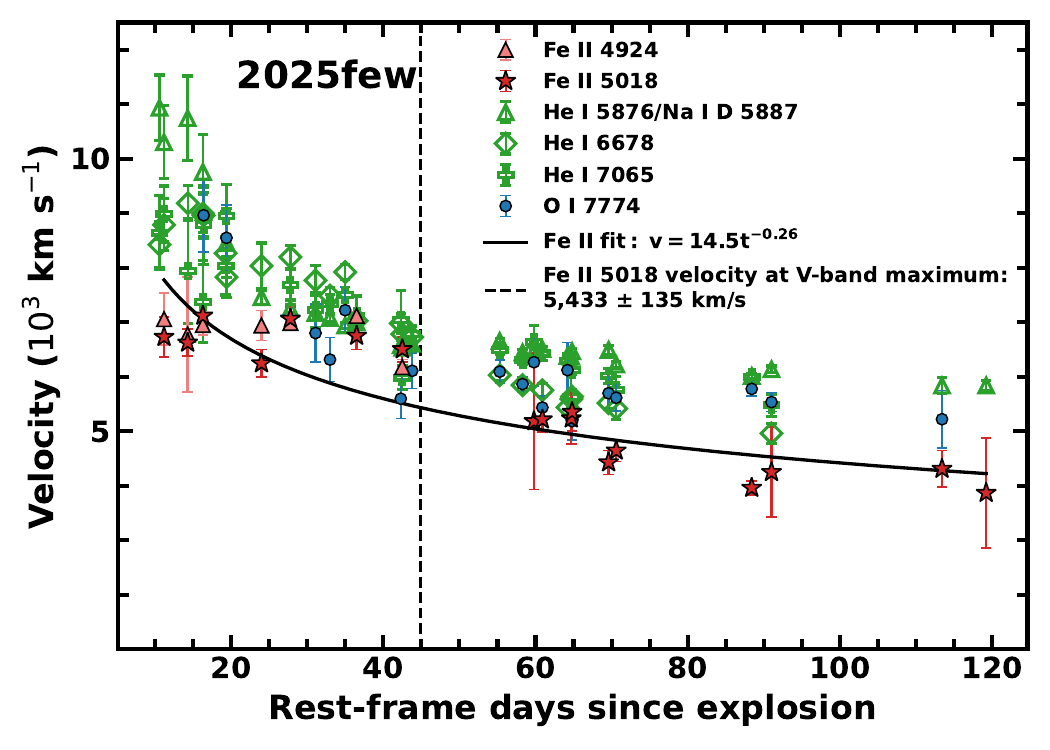}
\caption{Evolution of the positive absorption-blueshift magnitude,
$-v_{abs}$, measured from the fitted absorption minima of
\ion{Fe}{ii} $\lambda\lambda4924,5018$, the \ion{He}{i}
$\lambda5876$/\ion{Na}{i}~D blend (using an effective reference
wavelength of 5887~\AA{}), \ion{He}{i} $\lambda\lambda6678,7065$, and
\ion{O}{i} $\lambda7774$. Error bars show the formal Gaussian-fit
uncertainties and do not include the separately adopted
500\,km~s$^{-1}$ systematic uncertainty.}
\label{fig:Linevelocities}
\end{figure}

Both comparison objects share an early cooling phase, allowing for a more direct assessment of the role of the progenitor's outer layers. The spectra are qualitatively similar to those of SN~1993J at comparable phases, but lack the strong Balmer features that dominate the pre-maximum spectra of SNe\,IIb. The absence of prominent H features throughout the photospheric phase supports a SN\,Ib classification, which we  further tested using the principal component analysis framework of \citet{Holmbo2023}. In both projections (Fig.~\ref{fig:PCA}), SN~2025few lies within the SN\,Ib locus.

\begin{figure*}[!ht]
\centering
\includegraphics[width=0.9\linewidth]{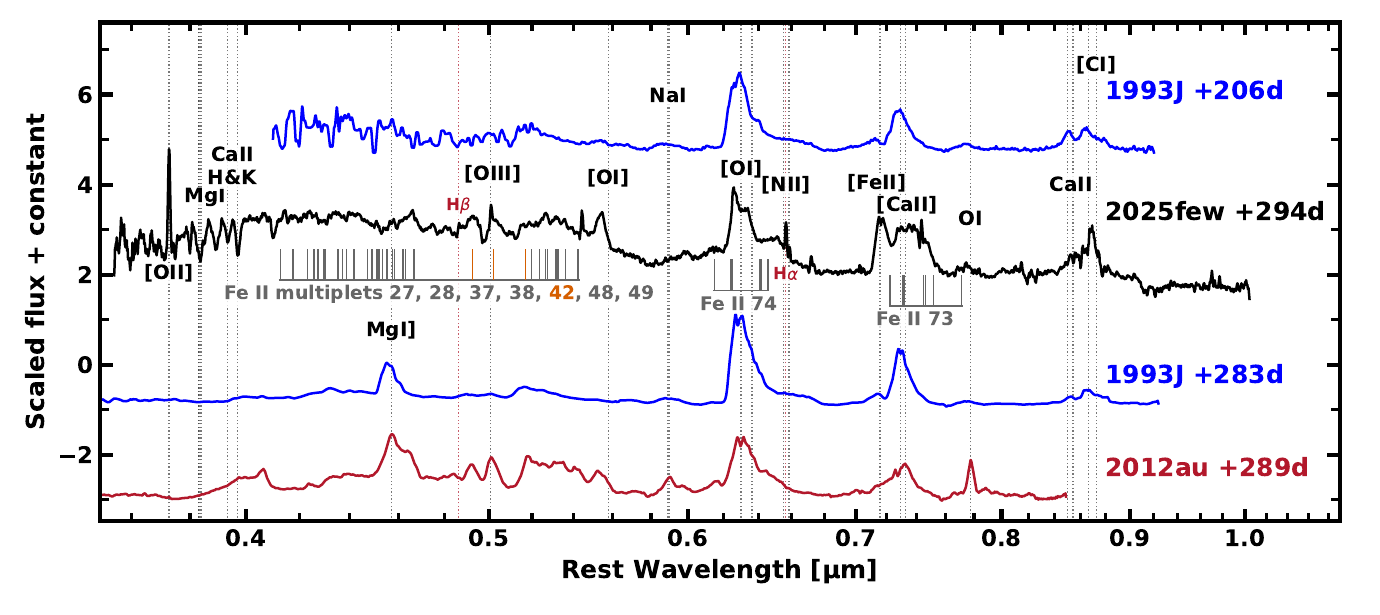}
\caption{GTC spectrum of SN~2025few at $+294$~days after explosion, compared
with SN~1993J at $+206$ and $+283$~days and SN~2012au at $+289$~days;
references are given in Sect.~\ref{sec:nebular_spectroscopy}. The spectra are
scaled and offset for clarity. Line identifications are marked, and the combs
below the SN~2025few spectrum mark \ion{Fe}{ii} multiplets 27, 28, 37, 38, 42,
48, 49, 73 and 74.}
\label{fig:neb_spectrum}
\end{figure*}
We next turn to the expansion velocity evolution inferred from the absorption minima of key spectral features. Absorption velocities, $-v_{abs}$, were measured for \ion{Fe}{ii} $\lambda4924$, \ion{Fe}{ii} $\lambda5018$, the \ion{He}{i} $\lambda5876$/\ion{Na}{i}~D blend (using an effective reference wavelength of 5887~\AA{}), \ion{He}{i} $\lambda6678$, \ion{He}{i} $\lambda7065$, and \ion{O}{i} $\lambda7774$. For each feature, a local pseudo-continuum was defined and the absorption component was fit with a Gaussian profile in the continuum-normalized spectrum. A systematic uncertainty of $500~{\rm km~s^{-1}}$ was adopted to account for the effects of continuum placement and line blending. The resulting velocity evolution is shown in Fig.~\ref{fig:Linevelocities}; the plotted error bars reflect only the formal uncertainties from the Gaussian fits.

The \ion{Fe}{ii} velocities show a gradual decline with phase.
\ion{Fe}{ii} $\lambda5018$ is adopted as the reference \ion{Fe}{ii}
velocity indicator, as this feature is measured over the widest phase
range and gives the smoothest evolution. The measured
$-v_{abs}(\ion{Fe}{ii}~\lambda5018)$ decreases from
$\simeq 6700-7100$ km~s$^{-1}$ at phases of
11--16 days to
$\simeq 3900-4300$ km~s$^{-1}$ by 90--120 days.
Fitting a power law of the form $v(t)=A t^{\alpha}$, where $t$ is the
rest-frame phase since explosion, gives
$v_{\ion{Fe}{ii}~5018}=1.45\times10^{4}t^{-0.26}~{\rm km~s^{-1}}$.
Evaluating this relation at the time of $V$-band maximum gives
$-v_{abs}(\ion{Fe}{ii}~\lambda5018;V_{max})
=5430\pm140~{\rm(stat.)}\pm500~{\rm(sys.)}~{\rm km~s^{-1}}$.
 The \ion{Fe}{ii}
$\lambda4924$ measurements are broadly consistent with
\ion{Fe}{ii} $\lambda5018$ at early phases.

The He-associated features are systematically faster than \ion{Fe}{ii} at
early times. Between 10 and 25 days, the \ion{He}{i}/\ion{Na}{i}
$\lambda5876$/D blend (measured relative to 5887~\AA{}), \ion{He}{i}
$\lambda6678$, and \ion{He}{i} $\lambda7065$
velocities cluster around
$\simeq 8400-9800$ km~s$^{-1}$, while the
\ion{Fe}{ii} velocities are closer to
$\simeq 6700-7000$ km~s$^{-1}$. The three
\ion{He}{i} diagnostics generally follow the same declining trend,
reaching $\simeq 5600-6500$ km~s$^{-1}$ by
55--75 days. At these phases the \ion{He}{i} velocities become comparable
to, though still typically slightly higher than,
\ion{Fe}{ii} $\lambda5018$.
The \ion{O}{i} $\lambda7774$ velocities follow a similar overall
decline. At early phases they are comparable to the \ion{He}{i}
velocities, while at later epochs they settle near
$\simeq 5200-5500$ km~s$^{-1}$.

\subsubsection{Near-infrared spectroscopy}

The NIR sequence from $+11.7$ to $+101.7$~days is shown in
the top panel of Fig.~\ref{fig:nirspec}. These data  exhibit a persistent,
broad absorption near $1~\mu$m that is consistent with a substantial
contribution from \ion{He}{i} $\lambda1.0830~\mu$m, although this complex
may also contain \ion{C}{i} $\lambda1.0693~\mu$m, and \ion{Mg}{ii}
$\lambda1.0927~\mu$m. The \ion{Ca}{ii} NIR triplet and
\ion{O}{i} $\lambda0.9264~\mu$m are also apparent, with additional weaker
features plausibly associated with \ion{C}{i} and \ion{Mg}{i}. No
convincing H features are identified in the NIR sequence. The bottom panel compares the SN~2025few FIRE spectrum at
$+74$~days with FIRE spectra of the Type~Ib iPTF13bvn at
$+78$~days \citep{Fremling2016,Shahbandeh2022} and the Type~IIb SN~2011hs at $+41$~days \citep{Bufano2014MNRAS.439.1807B,Shahbandeh2022}.

The absorption near the expected blueshifted
position of \ion{He}{i} $\lambda2.0581~\mu$m is substantially weaker and
less distinct in SN~2025few than in either comparison object. The weak or indistinct \ion{He}{i} $\lambda2.0581~\mu$m feature is consistent with the comparatively subdued optical \ion{He}{i} lines in SN~2025few relative to the comparison SNe. Together, these properties suggest generally weaker \ion{He}{i} line formation rather than an absence of He; the Type~Ib classification remains supported by the multiple \ion{He}{i} features identified in the optical spectra.

\subsubsection{Late-phase nebular spectroscopy}\label{sec:nebular_spectroscopy}

The late-time spectrum obtained at $+294$~days is shown in
Fig.~\ref{fig:neb_spectrum}, together with spectra of the Type~IIb
SN~1993J at $+206$~days \citep{Barbon1995} and $+283$~days
\citep[unpublished WHT/ISIS spectrum obtained by Meikle et al., presented
by][]{Jerkstrand2015}, and the Type~Ib SN~2012au at $+289$~days
\citep{Milisavljevic2013}. The spectrum of SN~2025few shows the principal
late-time features of an SE SN. At the blue end, features coincide with
[\ion{O}{ii}] $\lambda3727$, the \ion{Mg}{i}
$\lambda\lambda3829,3832,3838$ triplet, and \ion{Ca}{ii} H\&K, followed by
\ion{Mg}{i}] $\lambda4571$. Across the crowded 4100--5450~\AA{} region,
numerous permitted \ion{Fe}{ii} transitions from multiplets 27, 28, 37, 38,
42, 48, and 49 overlap the wavelengths of H$\beta$ and
[\ion{O}{iii}] $\lambda5007$, so their relative contributions to the
blended profiles are not unique. Redward of this region, the principal
features are [\ion{O}{i}] $\lambda5577$, \ion{Na}{i}~D,
the broad [\ion{O}{i}] $\lambda\lambda6300,6364$ complex, the blended
[\ion{N}{ii}] $\lambda\lambda6548,6583$/H$\alpha$ region,
[\ion{Fe}{ii}] $\lambda7155$, [\ion{Ca}{ii}]
$\lambda\lambda7291,7324$, \ion{O}{i} $\lambda7774$, the \ion{Ca}{ii}
near-infrared triplet, and a likely contribution from [\ion{C}{i}]
$\lambda8727$. 
The features at the H$\alpha$ and
H$\beta$ wavelengths are weak and may arise from unresolved host-galaxy gas
along the line of sight. We therefore do not interpret them as evidence for
hydrogen in the SN ejecta. The permitted \ion{Fe}{ii}
multiplet comb is included as a visual identification aid: its individual
teeth mark the expected transition wavelengths but do not imply that every
line is detected or separately resolved.

Inspection of the spectrum reveals narrower structure on the blue side of
several broad emission complexes. A velocity-space comparison of the nebular spectra shows a recurrent blueshifted component in both
[\ion{O}{i}] $\lambda5577$ and [\ion{O}{i}] $\lambda\lambda6300,6364$ at
approximately $-1600$ to $-2100$~km~s$^{-1}$; it is present in the IMACS
$+279$-day, the GTC $+294$-day, and the GTC R1000B $+327$-day spectra, whereas the noisier $+329$-day R1000R spectrum provides no independent constraint. For the $+294$-day GTC spectrum, a Gaussian fit places the
[\ion{O}{i}] $\lambda5577$ component at $-1940^{+50}_{-50}$~km~s$^{-1}$, with $\mathrm{FWHM}=2240^{+120}_{-90}$~km~s$^{-1}$. A simultaneous fit to the [\ion{O}{i}] $\lambda\lambda6300,6364$ complex gives a blueshifted component at $-2060^{+80}_{-70}$~km~s$^{-1}$, with $\mathrm{FWHM}=1790^{+160}_{-180}$~km~s$^{-1}$.
The quoted uncertainties are $1\sigma$-equivalent intervals estimated by residual bootstrap. The structure is one-sided. In the $+294$-day spectrum the residual flux integrated over $-2900$ to $-1300$~km~s$^{-1}$ is detected at high significance, whereas that over the mirror interval $+1300$ to $+2900$~km~s$^{-1}$ is consistent with zero. This corresponds to $3\sigma$ lower limits on the blue-to-red flux ratio of $\gtrsim8$ for
[\ion{O}{i}] $\lambda\lambda6300,6364$ and $\gtrsim7$ for $\lambda5577$,
where for the doublet the broad component and the $\lambda6364$ member of the blueshifted component have been subtracted. The same one-sidedness is found at $+279$~days ($\gtrsim8$ and $\gtrsim5$, respectively) and, with lower significance, at $+327$~days ($\gtrsim4$ and $\gtrsim2$).
The recurrence of the blueshifted [\ion{O}{i}] structure may trace a
kinematically distinct or asymmetric oxygen-emitting component. A comparable offset of $\approx1500$--2000~km~s$^{-1}$ was reported for SN~2005bf at $\approx270$--310~days, where [\ion{O}{i}] $\lambda\lambda6300,6364$ has a double-peaked profile \citep{Maeda2007}. In SN~2005bf, however, the shift affects the entire profile of [\ion{O}{i}] $\lambda\lambda6300,6364$ and is also present in [\ion{Ca}{ii}] $\lambda\lambda7291,7324$ and [\ion{Fe}{ii}] $\lambda7155$, while [\ion{O}{i}] $\lambda5577$ is weak \citep{Maeda2007}.  In comparison,  the offset emission in SN~2025few is a narrower component superposed on a broad [\ion{O}{i}] profile near the rest wavelength, and [\ion{Ca}{ii}] $\lambda\lambda7291,7324$ and [\ion{Fe}{ii}] $\lambda7155$ show no obvious offset relative to the one-zone nebular model (Sect.~\ref{sec:neb_model}; Fig.~\ref{fig:neb_models}).

\begin{figure*}[!th]
   \centering
\includegraphics[width=0.9\linewidth]{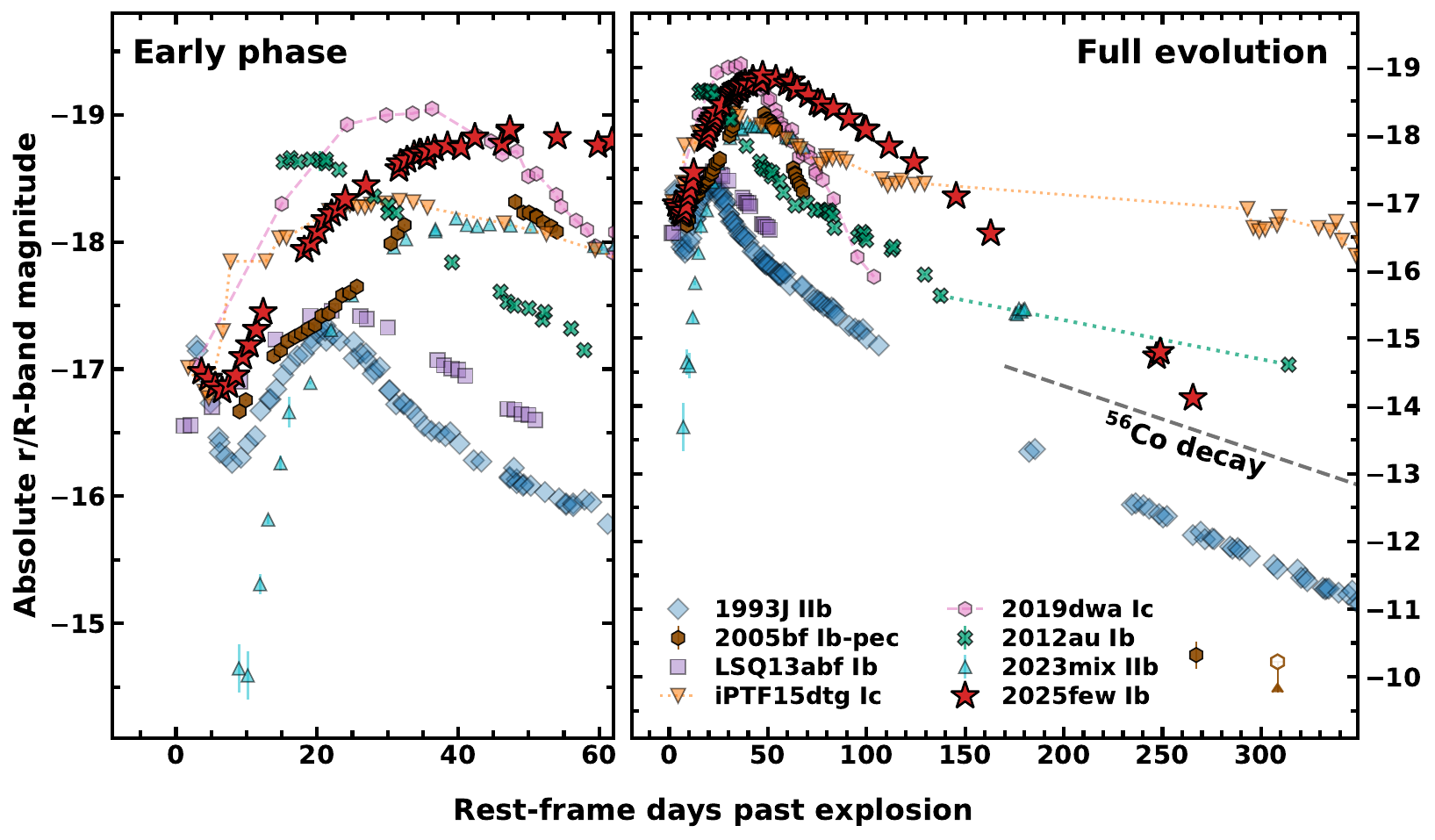}
    \caption{Absolute $r/R$-band light curves of SN~2025few compared with SE SNe with an early cooling phase (SNe\,IIb 1993J and 2023mix, SN\,Ib LSQ13abf); and slowly evolving SE SNe modelled with, or proposed to host, a magnetar (SNe\,Ib 2005bf and 2012au, SNe\,Ic iPTF15dtg and 2019dwa). \textit{Left:} first 60 days; \textit{right:} full evolution. References are given in Sect.~\ref{sec:lccomp}.}
   \label{fig:LCcomp}
\end{figure*}

A narrow peak coincident with [\ion{O}{iii}] $\lambda5007$ remains within
approximately $100$~km~s$^{-1}$ of the systemic velocity and is likely
dominated by unresolved host-galaxy ionized gas. The broader structure
around it has a P\,Cygni-like appearance that is not expected from
[\ion{O}{iii}] alone. Permitted \ion{Fe}{ii}
multiplet~42 overlaps this wavelength region, and comparison of the
$\lambda\lambda4924,5018,5169$ profiles in velocity space reveals shared
structure consistent with an underlying \ion{Fe}{ii} contribution, although
the components cannot be uniquely deblended.

The comparison spectra in Fig.~\ref{fig:neb_spectrum} place these properties in context. At an essentially contemporaneous phase, SN~2025few retains a stronger pseudo-continuum and more blended line structure than SN~1993J at $+283$~days, and its overall morphology more closely resembles the $+206$-day spectrum, consistent with the slower photometric and color
evolution of SN~2025few. SN~2012au shows a more structured
4000--5600~\AA{} Fe-group plateau and stronger late-time features, although
both objects exhibit enhanced blue-region emission.

A striking difference lies in the relative strength of the iron and
calcium features near 7200~\AA{}. [\ion{Fe}{ii}] $\lambda7155$, blended
with $\lambda7172$, is comparable to or stronger than the adjacent
[\ion{Ca}{ii}] $\lambda\lambda7291,7324$ doublet in SN~2025few, whereas
in every comparison object it forms only a weak shoulder. Integrated over
fixed rest-frame windows after subtraction of a local pseudo-continuum,
its flux relative to [\ion{Ca}{ii}] is $\simeq0.8$ at $+294$~days and
$\simeq0.9$ at $+327$~days, against $\simeq0.2$ for SN~2012au at
$+289$~days, $\simeq0.1$ for SN~1993J at $+206$ and $+283$~days, and
$\lesssim0.05$ for the Type~IIb SNe~2008ax at $+282$~days
\citep{Milisavljevic2010} and 2011dh at $+292$~days \citep{Ergon2015}.
SN~2025few therefore shows the strongest iron emission relative to
calcium in this sample, with SN~2012au the closest analogue.

\section{Discussion}

\subsection{Photometric context and bolometric modelling}

\subsubsection{Comparison with other stripped-envelope supernovae}\label{sec:lccomp}

In Fig.~\ref{fig:LCcomp}, the absolute $r/R$-band light curve of SN~2025few is compared with two groups of objects. The first comprises SE SNe with a post-SBO cooling phase: the SNe\,IIb 1993J \citep{Richmond1994,Richmond1996} and 2023mix \citep{Ayala2025}, and the SN\,Ib LSQ13abf (S2020). The second includes slowly evolving SE SNe proposed to host a magnetar, that is, the SNe\,Ib 2005bf \citep{Anupama2005,Tominaga2005,Folatelli2006,Maeda2007} and 2012au \citep{Pandey2021,Milisavljevic2018,Dessart2024}, and the SNe\,Ic iPTF15dtg \citep{Taddia2016,Taddia2019} and 2019dwa \citep{Prentice2021}.

This comparison highlights that SN~2025few combines two usually distinct properties: an early cooling signature and a broad, luminous main peak. Its early decline is qualitatively similar to the first peak of SN~1993J, but with much lower contrast: SN~1993J faded by nearly 2~mag in $U$ and about 1~mag in $R$ over the first $\sim10$~days \citep{Richmond1994,Richmond1996}, whereas SN~2025few declines by only 0.52~mag in $u$ and 0.15~mag in $r$. The Type~Ib SNe~1999ex (Fig.~\ref{fig:colors}) and LSQ13abf are closer spectroscopic analogues, although their cooling signatures are more strongly concentrated in the blue. SN~1999ex faded by $\sim1.1$\,mag in $U$ but only $\sim0.34$\,mag in $B$, with little decline in $V$ \citep{Stritzinger2002}, while LSQ13abf declined by $\sim0.35$~mag in $B$ without a comparably strong $V$-band turnover (S2020). SN~2025few therefore shows a lower-contrast but more clearly multiband cooling tail, while remaining spectroscopically closer to the Type~Ib comparison objects.

The main peak of SN~2025few is substantially brighter and broader than those of SN~1993J and LSQ13abf, reaching $M_r\simeq-18.9$\,mag after a rise of roughly 50\,days in the red optical bands. SN~2012au reaches a similar peak luminosity but turns over and declines earlier, while SN~2005bf reaches a comparable main peak before fading much more rapidly and becoming extremely faint at nebular phases \citep{Maeda2007}. The evolution of SN~2025few is closer to the slowly evolving SNe\,Ic iPTF15dtg and 2019dwa.
Taken together, the weak multiband cooling tail, slow luminous rise, and broad post-maximum evolution distinguish SN~2025few from both ordinary Type~Ib evolution and a simple SN~1993J-like shock-cooling event.

This photometric context motivates the modelling strategy below. The early multiband decline indicates a cooling component associated with shock-heated extended material or nearby circumstellar gas, motivating an analytic shock-cooling fit to the first week of the bolometric evolution. The broad luminous main peak can in principle be powered by a large radioactive yield, so we first consider a pure $^{56}$Ni-powered Arnett model. However, the  slow evolution and high luminosity also motivate hybrid models in which radioactive heating is supplemented either by a central engine or by CSI.

\begin{figure}[!t]
   \centering
\includegraphics[width=0.95\linewidth]{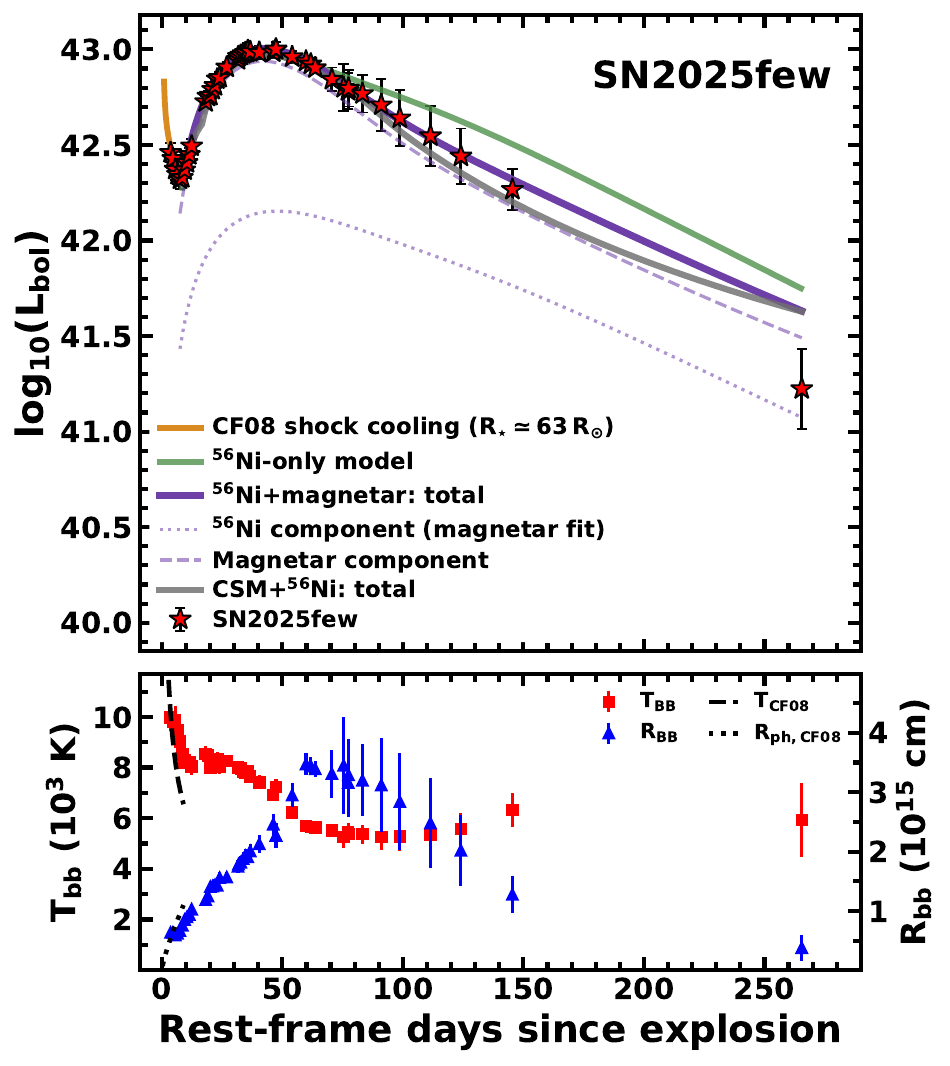}
    \caption{\textit{Top}: Bolometric light curve of SN~2025few.  
    The early orange curve is the post-shock-breakout cooling model of \citet{Chevalier2008ApJ...683L.135C}, evaluated at the posterior median of the MCMC fit described in Sect.~\ref{sec:cooling} ($R_{*}=63\,R_{\odot}$, $t_{exp}=60755.1$~MJD). The post-shock \texttt{redback} fits include a $^{56}$Ni-only Arnett model, a combined $^{56}$Ni+magnetar model, and a finite-shell CSM+$^{56}$Ni model. \textit{Bottom}: blackbody temperature  and radius  evolution. The dashed and dotted  curves are the color temperature $T_{e}$ and photospheric radius $r_{ph}$ of the same cooling model. The model reproduces $L_{BB}$ within the measurement uncertainties but under-predicts $R_{BB}$ over the first week, a model limitation discussed in Appendix~\ref{app:cooling_diagnostics}, \textit{Fit quality and radius mismatch}.}
   \label{fig:bolometric}
\end{figure}
\subsubsection{pseudo-Bolometric light curve}
\label{sec:bolometric}

We construct the pseudo-bolometric light curve of SN~2025few using the Python package \texttt{superbol} \citep{Nicholl2018}. The extinction-corrected $uBgVri$ photometry is converted to flux density and interpolated onto common epochs, using the $g$ band as the reference light curve. At epochs where a given band is missing, \texttt{superbol} estimates the corresponding flux through interpolation or constant-color extrapolation relative to the reference band. 
At each epoch, an SED is assembled from the interpolated photometry and fit with a blackbody function. The observed optical flux is integrated and supplemented by the blackbody extrapolation to estimate the UVOIR luminosity, using the adopted distance to the host galaxy. The same fits provide estimates of the blackbody temperature, $T_{BB}$, and radius, $R_{BB}$, whose evolution is shown together with the bolometric light curve in Fig.~\ref{fig:bolometric}. The uncertainties include the propagated photometric and interpolation errors through the bolometric construction. The  bolometric light curve rises slowly to a broad maximum at $\approx$\,48\,days, reaching $\log_{10}(L_{bol}/{\rm erg~s^{-1}})=43.00$, or $L_{bol}\simeq1.0\times10^{43}$~erg~s$^{-1}$. Integrating the observed bolometric luminosity over time gives a total radiated energy of $\simeq7.9\times10^{49}$~erg. This luminosity and  rise time place SN~2025few among the more luminous and slowly evolving SE events. 

\subsubsection{Post-shock-breakout cooling model fitting}
\label{sec:cooling}

The early light curve resolves a distinct component that rises from the first detection to a maximum near MJD~60758.5 ($\simeq+3.9$~days) and declines to a local minimum near MJD~60762 ($\simeq+7.3$~days) before the radioactively powered rise (Fig.~\ref{fig:early_sbo}). We model this component as post-SBO cooling emission adopting the analytic cooling model of \citet[][hereafter CF08]{Chevalier2008ApJ...683L.135C}, in the form applied by S2020 to the SNe\,Ib 1999ex, 2008D, LSQ13abf and iPTF13bvn.  The model specifies the bolometric luminosity, photospheric radius and effective temperature as
\begin{align}
r_{ph} &= 3.0\times10^{14}\,E_{51}^{0.39} M_{ej}^{-0.28} (F_{1}/1.35)^{0.78}\, t_{d}^{0.78}~{\rm cm},\\
L_{c}  &= 3.3\times10^{42}\,E_{51}^{0.91} M_{ej}^{-0.74} R_{12} (F_{1}/1.35)^{-0.17}\, t_{d}^{-0.34}~{\rm erg\,s^{-1}},\\
T_{e}  &= 1.4\times10^{4}\,E_{51}^{0.03} M_{ej}^{-0.04} R_{12}^{0.25} (F_{1}/1.35)^{-0.43}\, t_{d}^{-0.48}~{\rm K},
\end{align}
where $E_{51}$ is the explosion energy in units of $10^{51}$~erg, $M_{ej}$ the ejecta mass in $M_{\odot}$, $R_{12}=R_*/(10^{12}\,\mathrm{cm})$ the scaled progenitor radius, $t_{d}$ the rest-frame age in days, and $F_{1}=1.35$ the reference shocked-gas velocity factor. Following S2020, the energy is not independent: $E_{51}=M_{ej}(E/M)$, with $E_{K}/M_{ej}=(3/10)v^{2}$ fixed by the \ion{Fe}{ii} $\lambda5018$ velocity (Sect.~\ref{sec:earlyspectra}). 
We note that $R_{12}$ enters $L_{c}$ linearly,
$T_{e}$ only as $R_{12}^{0.25}$, and $r_{ph}$
not at all, so the cooling luminosity provides the strongest sensitivity to $R_{*}$.

The published analyses fit these relations to $L_{BB}$,
$T_{BB}$ and $R_{BB}$ simultaneously, using unweighted
least squares on quantities rescaled by fixed factors.
We construct instead a Bayesian version, with a Gaussian
likelihood in logarithmic space using the measured uncertainty
on each observable. We include additional fractional scatter
parameters $s_L$, $s_T$, and $s_R$ for luminosity, temperature,
and photospheric radius, respectively. These describe dispersion
around the model predictions beyond that accounted for by the
measured uncertainties. The explosion epoch is sampled under
a prior rather than held fixed.
Posteriors are obtained with \texttt{emcee}
\citep{ForemanMackey2013}.
Uncertainty in $t_{\rm exp}$ is important because it shifts the elapsed times entering the model. Since $R_{12}\propto L\,t^{0.34}$, the $\pm2.0$~day uncertainty on the reference explosion epoch alone maps to $R_{*}=28$--$92\,R_{\odot}$ and dominates the error budget.

Applying the same analysis to the first five bolometric epochs of SN~2025few, that is all epochs preceding the local minimum, gives
$R_{*} = 63^{+9}_{-8}\,R_{\odot} = 4.4^{+0.6}_{-0.5}\times10^{12}~{\rm cm}$
with $t_{exp}=60755.1^{+0.4}_{-0.5}$~MJD, consistent with the independently determined explosion epoch. 
Posterior distributions are shown in Fig.~\ref{fig:cooling_corner}.
The adopted priors and constraints for this model and all
the others considered below are summarized in
Table~\ref{tab:redback_postshock_fit}. The result is robust to the number of epochs used, with fits to two, three, or four epochs changing $R_{*}$ by at most $12\%$. Refitting the four objects from S2020 with the same MCMC recovers all but SN~1999ex within $\simeq15\%$ of the published radii (Appendix~\ref{app:cooling_validation}). As demonstrated by Fig.~\ref{fig:cooling_comparison}, SN~2025few has the largest inferred radius in this comparison, roughly twice the radius of LSQ13abf and is a factor 17–30 larger than SNe~1999ex and iPTF13bvn. This follows directly from the luminosity of its cooling emission, $2.9\times10^{42}$~erg~s$^{-1}$ at $+3.6$~days, about twice that of LSQ13abf at a comparable phase and an order of magnitude above SN~1999ex. 

The CF08 fit to SN~2025few requires additional fractional
scatter with median values of $s_L=1.2\%$ in luminosity, $s_T=13\%$ in
temperature, and $s_R=24\%$ in photospheric radius. The luminosity term
is poorly determined, with a 68\% interval of $0.2$--$8\%$, whereas the
temperature and radius terms ($8$--$21\%$ and $16$--$36\%$) are significantly
non-zero.
The larger discrepancies therefore concern the photospheric
evolution. Although $r_{ph}$ does not enter the cooling
luminosity $L_{c}$ explicitly, the observables are fitted
simultaneously, so this alone does not establish that the
inferred $R_*$ is unaffected by the mismatch.
The quoted uncertainty therefore does not include possible
systematic errors associated with this model mismatch (Appendix~\ref{app:cooling_diagnostics}).

We also fit the extended-envelope model of
\citet{Piro2021ApJ...909..209P}, which characterizes
the extended material by its outer radius $R_e$, mass
$M_e$, and shock-deposited energy $E_e$, the latter
being an independent parameter (Appendix~\ref{app:piro}).
For the adopted outer density index $n=10$, the early
cooling luminosity scales as
$L\propto R_eE_e^{7/8}M_e^{-5/8}$.
This combination is constrained to $\simeq8\%$, whereas
$R_e$ and $E_e$ are strongly anticorrelated
($\rho=-0.85$ in logarithmic space), with respective
fractional uncertainties of $\simeq28\%$ and $\simeq24\%$.
The fit yields $t_{exp}=60752.5^{+0.7}_{-0.6}$~MJD
and reproduces the observed early maximum in the ATLAS
$c$ band to within 0.2~days. The inferred
$R_e=343^{+103}_{-88}\,R_\odot$ exceeds the CF08
estimate by a factor of $\simeq5$, illustrating the
model dependence of the inferred radius.
For a broader comparison with shock-cooling events,
SN~2025few lies toward the extended end of the SN\,IIb
envelope distribution compiled by \citet{Zhao2026aico},
although such comparisons are subject to the
model dependencies.

\citet{Wasserman2026} show that the optical cooling
luminosity scales only as $R_e^{1/4}$, while the
cooling timescale is independent of $R_e$.
This weak dependence also limits our analysis, since
approximately one-third to one-half of the early
bolometric flux emerges shortward of the $u$ band,
where we rely on a BB extrapolation
(Sect.~\ref{sec:bolometric}). The inferred radius
therefore remains sensitive to the assumed SED, expansion velocity and
shock-deposited energy.

A further uncertainty concerns the origin of the
shock-heated material. Shock cooling of an extended
stellar envelope and of confined CSM surrounding a
compact progenitor can produce similar early light
curves. \citet{Chiba2025} reproduce the early peaks
of several SE~SNe with
$M_{CSM}\simeq0.01$--$0.2\,M_\odot$ distributed
within $R_{CSM}\simeq(1$--$4)\times10^3\,R_\odot$.
A comparable configuration for SN~2025few is consistent
with the upper limit on the radial extent of the CSM
inferred from the disappearance of the flash-ionization
features (Sect.~\ref{sec:earlyspectra}).

Such configurations require substantial mass-loss rates
of $0.5$--$3\,M_\odot$~yr$^{-1}$, well above those
of steady Wolf--Rayet winds. For an outflow velocity
of $1000$~km~s$^{-1}$, the material would have been
expelled only $\simeq8$--35~days before explosion.
Both confined CSM and an extended envelope remain viable
explanations for the early peak of SN~2025few and may
contribute successively to the cooling emission
\citep{Haynie2025}. We therefore interpret
$R_*\simeq63\,R_\odot$ as the extent of the emitting
material within the CF08 framework. The stellar radius
itself remains uncertain.

 \subsubsection{$^{56}$Ni-powered Arnett model fits}
 \label{sec:Nionly}

The remaining models are fitted with \texttt{redback} \citep{Sarin2024}, an open-source Bayesian inference package for electromagnetic transients that couples a library of analytic and semi-analytic transient models to the \texttt{bilby} framework \citep{Ashton2019} and  the \textsc{dynesty} sampler \citep{Speagle2020}.

We begin with the analytical \citet{Arnett1982} model which is fit to the data beginning at +8~day  to  isolate the radioactive component.
The \citeauthor{Arnett1982} model assumes that the luminosity is powered by  the radioactive $^{56}$Ni decay chain, with energy deposition governed by photon diffusion through homologous expanding ejecta. The fitted parameters are $M_{ej}$, $f_{Ni}$, $v_{ej}$,
and $t_{exp}$, with the  $^{56}$Ni mass  ($M_{Ni}$) derived as
$M_{Ni}=f_{Ni}M_{ej}$.
The optical opacity is fixed to $\kappa = 0.07$~cm$^2$~g$^{-1}$, the constant mean opacity adopted for SE SNe by \citet{Taddia2018}, which keeps our ejecta masses on the same scale as theirs; the gamma-ray opacity is fixed to  $\kappa_\gamma = 0.03$~cm$^2$~g$^{-1}$, the Compton value $0.06\,Y_e$~cm$^2$~g$^{-1}$ \citep{Swartz1995} for the $Y_e=0.5$ of helium-, carbon- and oxygen-dominated ejecta, as adopted by \citet{Taddia2018}, and the temperature floor to $T_{floor}=4000$~K. These values are adopted in all the subsequent light-curve models, except where stated otherwise. Motivated by the \ion{Fe}{ii} velocity evolution (see Sect.~\ref{sec:earlyspectra}), we impose a velocity-informed truncated Gaussian prior centered on $v_{ej}=5430$~km~s$^{-1}$ with $\sigma=1000$~km~s$^{-1}$, truncated to $3000<v_{ej}<9000$~km~s$^{-1}$. The broader prior reflects that the diffusion-model velocity is an effective ejecta scale rather than a direct line-velocity measurement. This scale is independently corroborated by the blackbody radius: between $+45$ and $+63$~days $R_{BB}/t$ is constant at $6200$--$6700$~km~s$^{-1}$, peaking at $R_{BB}=3.5\times10^{15}$~cm at $+60$~days, so around maximum the photosphere sits at a nearly fixed velocity coordinate coincident with the fitted $v_{ej}$. The explosion epoch follows a Gaussian prior centered on MJD~\texp\ with $\sigma=2.0$~days, truncated to $\pm2.0$~days; this prior is adopted for the hybrid-model fits below.

 The model is fit in log-luminosity space, accounting for observational uncertainties in the pseudo-bolometric light curve.
The resulting posterior distributions imply an  $M_{ej}\simeq9.5\,M_\odot$, a  $M_{Ni}\simeq0.88\,M_\odot$, and  $v_{ej}\simeq6500$~km~s$^{-1}$ (Fig.~\ref{fig:arnett_corner}). The inferred  $f_{Ni}$ value is $\simeq0.09$. The fitted explosion epoch, MJD~ $60755.5\pm0.3$, lies  $\simeq1.0$~days \emph{later} than the adopted reference value, so it remains comfortably bracketed by the ATLAS limits. The post-shock-breakout cooling fit of Sect.~\ref{sec:cooling} independently prefers a similar shift, $t_{exp}=60755.1^{+0.4}_{-0.5}$~MJD, and the two agree to well within their uncertainties despite constraining different parts of the light curve. The best-fit model is plotted in Fig.~\ref{fig:bolometric}.
The inferred $M_{Ni}$ exceeds the $0.4\,M_{\odot}$ cap adopted for the hybrid models below, and the time-weighted energy balance provides a complementary check on this mass. We therefore retain the pure radioactive model only as a limiting case. Although very energetic explosions of massive stars have been proposed to synthesize $M_{Ni}\gtrsim1\,M_{\odot}$ \citep{Umeda2008,Moriya2010,Yoshida2014}, these calculations generally concern more strongly stripped SN\,Ic progenitors and require hypernova-like energies, making them poor analogues of the He-rich SN~2025few. For neutrino-driven explosions of mass-losing He stars, \citet{Ertl2020} and \citet{Woosley2021} instead find maximum $^{56}$Ni yields of only $\simeq0.14$--$0.15\,M_{\odot}$, corresponding to peak bolometric luminosities of $\lesssim10^{42.5}$--$10^{42.6}$~erg~s$^{-1}$ and $M_R\simeq-18$ mag. The $\simeq0.9\,M_{\odot}$ required by the $^{56}$Ni-only fit is therefore about six times larger than predicted by these models.

This discrepancy is not unique to SN~2025few. \citet{Sollerman2022} show that normal SE~SNe routinely exceed the \citet{Ertl2020} luminosity limit, suggesting either shortcomings in current explosion models or an additional power source. SN~2025few is a pronounced case, with a peak $\log_{10}(L_{\rm bol}/{\rm erg~s^{-1}})=43.00$, $\simeq0.4$~dex above this limit, and $M_r=-18.9$~mag, almost a magnitude brighter than the brightest model of \citet{Woosley2021}.

 Appendix~\ref{app:katz} provides a complementary check using the time-weighted energy conservation relation of \citet{Katz2013}, independent of the diffusion prescription. Radioactive powering alone requires $M_{Ni}\gtrsim0.76\,M_\odot$ even for complete $\gamma$-ray trapping, consistent with our $0.88\,M_\odot$ fit. Conversely, for $M_{Ni}\leq0.30\,M_\odot$, as suggested by the nebular model that assigns the blue continuum to a non-radioactive source (Sect.~\ref{sec:neb_model}), non-radioactive sources must account for at least about 57\% of the time-weighted luminosity through +145.4 days. The shock-heated extended envelope cannot supply this deficit on its own, motivating the additional power sources explored below.

\subsubsection{Combined $^{56}$Ni and CSI model}
\label{sec:csm}

The bolometric light curve of SN\,2025few is modeled with a combined
$^{56}$Ni and CSI model using the
\texttt{static\_powerlaw\_csm\_bpl\_nickel\_bolometric} model implemented in
the \texttt{redback\_csm} module \citep{Sarin2026}. The model describes
interaction between broken-power-law SN ejecta and a finite, static CSM
shell, with forward and reverse shocks converting ejecta kinetic energy
into radiation \citep{Chevalier1982,Chevalier1994,Chatzopoulos2012,Chatzopoulos2013}.
The shell is bounded by $R_{in}$ and $R_{out}$ and has density
$\rho_{CSM}\propto r^{\eta}$. The ejecta follow a broken power law, with
$\rho_{ej}\propto r^{-\delta_{SN}}$ inside the break and
$\rho_{ej}\propto r^{-n_{SN}}$ outside it, so that $\eta$ describes the CSM, while $\delta_{SN}$ and $n_{SN}$ describe the ejecta.
The fitted parameters are $M_{ej}$, explosion energy $E_{K}$, $f_{Ni}$,
CSM mass $M_{CSM}$, interaction efficiency $\epsilon$, CSM density slope
$\eta$, the inner and outer ejecta density slopes $\delta_{SN}$ and
$n_{SN}$, and shell radii $R_{in}$ and $R_{out}$. The $^{56}$Ni mass is
derived as $M_{Ni}=f_{Ni}M_{ej}$. The opacities and temperature floor are as in Sect.~\ref{sec:Nionly}.

Among the recently expanded set of CSI models in \texttt{redback} explored
here, the finite-shell model is favored over the wind-like CSM
model by the nested-sampling evidence; ``wind-like'' refers only to the
adopted CSM density profile and not to the progenitor-stripping channel.
For the shell--wind comparison we used identical priors on all shared
parameters and the same sampler settings. Relative to the adopted shell fit
(Table~\ref{tab:redback_postshock_fit}), we widened the uniform prior on
$M_{ej}$ from $2.5$--$4.5$ to $2$--$15\,M_\odot$, and the log-uniform
priors on $E_K$ from $4$--$12$ to $0.5$--$12$ in units of $10^{51}$~erg
and on $f_{Ni}$ from $0.035$--$0.095$ to $0.005$--$0.095$.
We retained the $0.4\,M_\odot$ upper limit on $M_{Ni}$ in both models.

With $t_{exp}$ fixed at MJD~$\texp$, the shell and wind models give
$\ln Z=67.4\pm0.2$ and $-191.3\pm0.2$, respectively, with rms residuals
of $0.06$ and $0.19$~dex. Allowing $t_{exp}$ to vary gives
$\ln Z=67.5\pm0.2$ for the shell and $-138.9\pm0.2$ for the wind.
The wind posterior for $t_{exp}$ concentrates near the upper prior bound of MJD~60756.5.
Its median is MJD~60756.476, and $43\%$ of the samples fall later than the epoch of the first ATLAS nightly stack at MJD~60756.480.
In both tests the wind solution approaches the upper bounds on $M_{ej}$ and $M_{Ni}$.

For the adopted finite-shell fit and the comparison with the magnetar model,
we use the narrower priors in Table~\ref{tab:redback_postshock_fit} and allow
$t_{exp}$ to vary. The nickel-mass limit prevents the fit from compensating for
weak interaction with an implausibly large radioactive contribution. The fit gives
 $M_{ej}\simeq4.0\,M_\odot$,  $M_{Ni}\simeq0.28\,M_\odot$ (Fig.~\ref{fig:csm_ni_corner}),
 $M_{CSM}\simeq2.2\,M_\odot$, and  $E_{K}\simeq5.4\times10^{51}$~erg, with inner and outer ejecta density
slopes  $\delta_{SN}\simeq1.2$ and  $n_{SN}\simeq9.3$. The corresponding
nested-sampling evidence is  $\ln Z\simeq69.9$, and the model reproduces
the bolometric light curve with an rms residual of $0.073$~dex.
The shell extends from $6.3\times10^{15}$ to $5.1\times10^{16}$~cm
with a density slope of $\eta\simeq-3.9$. The shell mass, outer radius, and density slope are not
constrained by the light curve, with posteriors closely reproducing the
adopted priors (Table~\ref{tab:redback_postshock_fit}). Its inner radius
exceeds the limit inferred for the flash-ionized material, suggesting that,
if physical, the shell represents a distinct, more extended CSM component.
This model is shown in Fig.~\ref{fig:bolometric}.

Although the finite-shell model reproduces much of the observed bolometric evolution, it overpredicts the latest luminosity measurement by $0.40$~dex. The $^{56}$Ni+magnetar model overpredicts it by a similar $0.41$~dex, so this epoch does not discriminate between them, and excluding it leaves their log-evidence difference unchanged (Appendix~\ref{app:priorsens}). The observations also lack several signatures commonly associated with
strong CSI. The light curve is smooth, showing none of the expected bumps,
rebrightenings, or abrupt changes in decline rate,
and the post-flash spectroscopic sequence shows no
persistent narrow or intermediate-width \ion{He}{i} emission characteristic
of SNe\,Ibn \citep{Hosseinzadeh2017,Dessart2022,Wang2024nxt}. These
observational arguments disfavor strong, sustained CSI, although more modest interaction cannot be excluded.

A further difficulty is the ejecta velocity implied by the fit. The
combination  $E_{K}\simeq5.4\times10^{51}$~erg and
 $M_{ej}\simeq4.0\,M_\odot$ gives a characteristic ejecta velocity
 $\sqrt{2E_{K}/M_{ej}}\simeq12\,000$~km~s$^{-1}$, with a
$1\sigma$ range of  $\simeq\ 10\,500-14\,200$~km~s$^{-1}$, well above the measured \ion{Fe}{ii} $\lambda5018$ velocities of
$\simeq6700$--$7100$~km~s$^{-1}$ at $+11$ to $+16$~days and
$5430$~km~s$^{-1}$ at $V$-band maximum (Sect.~\ref{sec:earlyspectra}). An independent estimate follows from the blackbody radius itself, which grows linearly between $+12$ and $+60$~days (Fig.~\ref{fig:bolometric}). A weighted straight-line fit over that interval gives an expansion velocity of $\simeq4950\pm220$~km~s$^{-1}$, varying between $\simeq4500$ and $\simeq5000$~km~s$^{-1}$ depending on the fitted range. This is consistent with the line velocities and a factor of  $\simeq2.4$ below the value required by the finite-shell solution, so the discrepancy does not rest on a single diagnostic. The high velocity is required for the ejecta to reach the fitted inner shell radius near maximum light. At  $12\,000$~km~s$^{-1}$, the ejecta would reach the shell after $\simeq60$~days, whereas at the observed velocities, the shell would not be reached until $\simeq125$--$145$~days, well after the light-curve peak that CSI is intended to power. The explosion energy required to achieve the higher velocity would be characteristic of a hypernova-like event rather than a typical neutrino-driven core-collapse explosion. The adopted mass and energy priors exclude the measured velocities by construction.
With the broader priors used for the shell--wind comparison and $t_{exp}$ free,
the shell fit gives $11\,200^{+1600}_{-1300}$~km~s$^{-1}$.
None of the 3615 posterior samples falls below $7100$~km~s$^{-1}$.
In a separate test with lower bounds of $5\times10^{14}$ and $2\times10^{15}$~cm on $R_{in}$ and $R_{out}$, respectively, we obtained $10\,300^{+1800}_{-1400}$~km~s$^{-1}$, with no sample below $7100$~km~s$^{-1}$.

Because the model assumes a finite shell with a steep density profile rather than a steady wind, direct comparison with published Ibn mass-loss rates is not straightforward. Determining whether such a shell could power the light curve without producing detectable interaction lines would require a self-consistent spectroscopic interaction calculation. By the time of the $+279$ to $+329$~day spectra, the ejecta would have reached
the inner edge of the shell four to nine months earlier. Interaction with
a shell of $M_{CSM}\simeq2.2\,M_{\odot}$ would be expected to produce narrow
or intermediate-width emission lines, which we do not detect. The blue pseudo-continuum that the nebular spectra do show could in principle come from shock-heated gas, but it is unaccompanied by those line signatures and we attribute it to the central engine (Sect.~\ref{sec:neb_model}). The finite-shell fit should therefore be regarded as a viable phenomenological description of the light curve rather than evidence that CSI occurred.

\subsubsection{Combined $^{56}$Ni and magnetar model}
\label{sec:magnetar}

As another alternative  the bolometric light curve of SN~2025few is fit using  \texttt{redback} with  a combined $^{56}$Ni+magnetar model, in which dipole spin-down provides an additional central-engine power source that diffuses through the same ejecta \citep{Kasen2010}. The opacities are as in Sect.~\ref{sec:Nionly}, with a neutron-star mass of $1.4\,M_\odot$ and a magnetic obliquity of $\theta_{PB}=\pi/4$.
The same velocity-informed prior as in the Arnett only fit is adopted, centered on the \ion{Fe}{ii}-based velocity estimate but broadened to reflect that the diffusion-model velocity represents an effective ejecta scale rather than a direct photospheric-line measurement. A hard prior of $M_{Ni} \leq0.4\,M_{\odot}$ is imposed. This limit was imposed because such a yield is already beyond the  upper end expected from conventional neutrino-driven core-collapse explosions, for which producing the large $^{56}$Ni masses inferred for some SE SNe remains challenging \citep{Anderson2019,Meza2020}.

The combined model gives  $M_{ej}\simeq11\,M_\odot$, a  $M_{Ni}\simeq0.15\,M_\odot$, a $v_{ej}$ of  $\simeq5900$~km~s$^{-1}$, an initial spin period of  $\simeq14$~ms, and a dipole magnetic field of $\simeq3.2\times10^{14}$~G (Fig.~\ref{fig:magnetar_ni_corner}).  The sensitivity tests of Appendix~\ref{app:priorsens} yield $B_p=3.0$--$3.6\times10^{14}$~G, while $P_0$ remains close to 14~ms and $M_{Ni}$ is essentially unchanged. The fitted explosion epoch, MJD~$60753.9^{+0.7}_{-0.7}$, is $\simeq0.6$~days earlier than the adopted reference value and $\simeq1.6$~days earlier than in the $^{56}$Ni-only fit, but well within the common prior range.

The light curve constrains $M_{Ni}$ only weakly, since the
magnetar supplies a substantial fraction of the luminosity
around and after maximum light, allowing changes in radioactive
heating to be compensated by the engine parameters.
To assess the influence of the adopted $0.4\,M_\odot$ upper bound
on the $M_{Ni}$ prior, we repeated the fit with
$M_{Ni}<1.2\,M_\odot$, allowing $f_{Ni}$ up to $0.12$.
The inferred $M_{Ni}$ is essentially unchanged,
with a posterior median of $0.15\,M_\odot$, and the Bayesian
evidence does not improve (Appendix~\ref{app:priorsens}).
The profile likelihood gives an upper limit of
$M_{Ni}\lesssim0.34\,M_\odot$, 
consistent with the $0.28\,M_\odot$ from the
continuum-subtracted nebular spectrum
(Sect.~\ref{sec:neb_model}).

For the adopted priors, the Bayesian evidence strongly
favors the $^{56}$Ni+magnetar model over the purely
radioactive model ($\Delta\ln Z\simeq14.6$).
This preference persists when the $\gamma$-ray opacity is varied by a factor of three, owing to the dominant contribution of magnetar spin-down to the late-time luminosity. That test draws on a separate suite of fits with $\kappa_{\gamma}=0.010$ and $0.027$~cm$^{2}$~g$^{-1}$ and with $\kappa_{\gamma}$ free; the adopted radioactive and hybrid fits use $\kappa_{\gamma}=0.03$~cm$^{2}$~g$^{-1}$. The preference over the finite-shell CSI model is weaker ($\Delta\ln Z\simeq1.9$) and depends on the adopted priors. Excluding the isolated final bolometric measurement at MJD~61027 leaves it essentially unchanged ($\Delta\ln Z\simeq1.9$), while widening the spin-period prior reduces it to $\simeq0.5$ without reversing the ranking and has little effect on the inferred spin period (Appendix~\ref{app:priorsens}).
The preference for magnetar powering over the finite-shell
CSI model therefore rests more securely on the kinematic
and spectroscopic arguments of Sect.~\ref{sec:implications}
than on the Bayesian evidence alone.

In the median model, the magnetar component dominates over the $^{56}$Ni component through much of the post-peak evolution, while the $^{56}$Ni contribution remains non-negligible and helps support the broad maximum (Fig.~\ref{fig:bolometric}). These engine parameters are compared with published magnetar fits in Sect.~\ref{sec:implications}.

\begin{figure}
\centering
\includegraphics[width=0.99\linewidth]{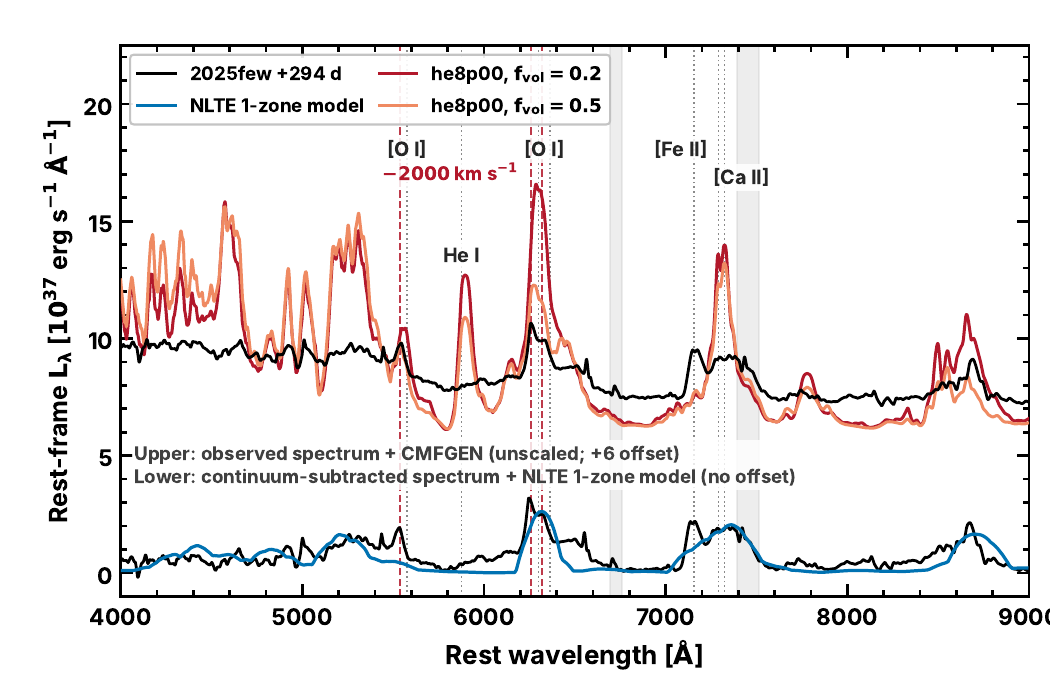}
\caption{Comparison of the $+294$-day GTC spectrum of SN~2025few with nebular models. \textit{Upper group:} the Galactic-extinction-corrected spectrum, not continuum-subtracted, and the unscaled $+322$-day magnetar-powered CMFGEN \texttt{he8p00} models of \citet{Dessart2024} with $P_{inj}=2\times10^{41}$~erg~s$^{-1}$ and $f_{vol}=0.2$ and 0.5, in absolute luminosity at the distance of SN~2025few; the group is offset by $6\times10^{37}$~erg~s$^{-1}$\,\AA$^{-1}$. \textit{Lower group:} the continuum-subtracted spectrum and the one-zone NLTE model of Sect.~\ref{sec:neb_model}, without offset. 
Dashed red lines mark the blueshifted $-2000$~km~s$^{-1}$ component of [\ion{O}{i}] $\lambda5577$ and $\lambda\lambda6300,6364$ discussed in Sect.~\ref{sec:nebular_spectroscopy}. Gray bands mark telluric regions.}
\label{fig:neb_models}
\end{figure}

As a spectral test of this interpretation, Fig.~\ref{fig:neb_models}
compares the Galactic-extinction-corrected $+294$-day GTC spectrum with the
$+322$-day magnetar-powered CMFGEN \texttt{he8p00} models of
\citet{Dessart2024}. We show the two models with
$P_{inj}=2\times10^{41}$~erg~s$^{-1}$ and volume-filling factors
$f_{vol}=0.2$ and 0.5 (the fraction of the volume occupied by emitting gas, so that a smaller value implies denser clumps at the same mass), the closest absolute-power matches among the six
available clumped $+322$-day models, in absolute luminosity at the distance of
SN~2025few and without rescaling. The $f_{vol}=0.2$ model has the smallest
wavelength-by-wavelength log residual and the $f_{vol}=0.5$ model the
closest integrated 4000--9000~\AA{} luminosity; both agree with the observed luminosity to within about 20\%.
The models are shown without rescaling because the absolute level is itself
the comparison. $P_{inj}$ is the quantity being tested, so a free multiplier
would make every model in the grid match equally well. Rescaling to the
[\ion{O}{i}] $\lambda\lambda6300,6364$ luminosity would in any case worsen the agreement, raising the five-window log residual from $0.23$ to $0.33$~dex for $f_{vol}=0.2$ and from $0.25$ to $0.29$~dex for $f_{vol}=0.5$, and the single multiplier that minimizes that residual is $0.98$ and $1.09$, so the unscaled curves already lie at the optimal normalization.

The total luminosities agree, but their distribution does not. In absolute flux the models overproduce the 4000--5500~\AA{} region, [\ion{O}{i}]~$\lambda\lambda6300,6364$ and the 7150--7450~\AA{} [\ion{Ca}{ii}] region (observed-to-model flux ratios of 0.68, 0.57 and 0.71 for $f_{vol}=0.2$; 0.60, 0.79 and 0.77 for $f_{vol}=0.5$) and underproduce the 6600--7150~\AA{} region and \ion{O}{i}~$\lambda7774$ (ratios of 2.4 and 1.4 for $f_{vol}=0.2$; 2.9 and 1.4 for $f_{vol}=0.5$). The $f_{vol}=0.5$ model is closer for [\ion{O}{i}] and [\ion{Ca}{ii}]. The weak Fe-group emission redward of [\ion{O}{i}] is consistent with the unusually strong [\ion{Fe}{ii}]~$\lambda7155$ measured in Sect.~\ref{sec:nebular_spectroscopy}. In the models, the flux below 5500~\AA{} comes mainly from a blend of numerous \ion{Fe}{ii} lines, because sustained central deposition at these injection powers maintains a higher temperature and ionization state than radioactive decay alone.

The comparison is therefore consistent with a magnetar-powered model in total power but not in the distribution of the emission, and it is not a tailored fit. The \texttt{he8p00} model has $M_{ej}=3.95\,M_\odot$ and $M_{Ni}=0.0546\,M_\odot$, unlike the light-curve solution, and its epoch is 28~days later than our spectrum. Its constant prescribed deposition also cannot be mapped directly onto the fitted spin period and magnetic field. The same model family broadly reproduces the $+289$-day spectrum of the Type~Ib SN~2012au with moderate clumping and $P_{inj}=1$--$2\times10^{41}$~erg~s$^{-1}$ \citep{Dessart2024}.

\subsection{Nebular-phase spectral modelling}
\label{sec:neb_model}

We model the continuum-subtracted $+294$\,days spectrum using the
one-dimensional, one-zone non-LTE nebular code described by
\citet{Mazzali2001,Mazzali2010}. The ejecta are represented by a
homologously expanding sphere with uniform density and composition inside
an adopted outer velocity. The propagation and deposition of $\gamma$-rays
and positrons produced from the decay of 
$^{56}$Ni are followed with a Monte Carlo scheme. The deposited energy
heats the gas, and the temperature, ionization state, and level populations
are obtained by balancing heating against cooling through nebular line
emission. The principal adjusted quantities are the outer velocity, the
$M_{Ni}$, and the abundances of the contributing elements.

The model fitted to the continuum-subtracted $+294$ days spectrum is
shown in the lower part of Fig.~\ref{fig:neb_models}. It contains
approximately $1.5\,M_\odot$ of emitting material dominated by oxygen and
carbon. This mass refers only to the material enclosed within the adopted
one-zone boundary and is not a measurement of the total $M_{ej}$. The
model requires $M_{Ni} = 0.28\,M_\odot$, comparable to the values
inferred from the hybrid light-curve models. However, the inferred $M_{Ni}$ depends on the treatment of the underlying blue emission: assigning
the full unsubtracted flux to radioactive heating would require of order
$M_{Ni} \sim 0.7\,M_\odot$. The same excess is visible photometrically. After reaching a minimum of $\simeq5250$~K near $+91$~days, the $T_{BB}$ rises again to $\simeq6320$~K by $+146$~days while the $R_{BB}$  contracts from $3.1\times10^{15}$ to $1.3\times10^{15}$~cm (Fig.~\ref{fig:bolometric}). A weighted linear fit over that interval gives $18.2\pm4.2$~K~day$^{-1}$, a $4.3\sigma$ trend. A source that reheats the ejecta as they expand and dilute is difficult to reconcile with radioactive decay alone, and we interpret this photometric reheating and the blue pseudo-continuum of the nebular spectra as the same phenomenon.
The calculation reproduces the broad [\ion{O}{i}]
$\lambda\lambda6300,6364$ feature, but predicts only weak
[\ion{O}{i}] $\lambda5577$ emission. This difference is physically
plausible because the upper level of the $\lambda5577$ transition lies
above the metastable level that forms the upper level of the
$\lambda\lambda6300,6364$ transitions. Collisional production of
$\lambda5577$ is therefore more demanding, while recombination cascades can
make an important contribution whose strength is sensitive to the density,
temperature, and ionization structure. These conditions are necessarily
simplified in a homogeneous one-zone calculation. The model also fails to
reproduce the narrower blueshifted structure seen in both oxygen features.
In the $+294$ days spectrum, the fitted FWHM values are approximately
$2240$~km~s$^{-1}$ for [\ion{O}{i}] $\lambda5577$ and
$1790$~km~s$^{-1}$ for the blueshifted [\ion{O}{i}]
$\lambda\lambda6300,6364$ component. Their similar velocity offsets, but
not identical widths, suggest an asymmetric, clumpy, or kinematically
distinct emitting component that is not represented by the one-zone
geometry. The absence of a significant redshifted counterpart (for the
isolated [\ion{O}{i}] $\lambda5577$ line, a blue-to-red residual flux ratio
$\gtrsim7$ at $+294$~days; Sect.~\ref{sec:nebular_spectroscopy}) further disfavors an expanding
shell swept up by a pulsar-wind nebula, which would give a symmetric,
flat-topped profile with blue and red components of comparable strength;
independently, the fitted  $P_{0}\simeq14$~ms lies well above the
$\lesssim3$~ms required for a wind bubble to break out through ejecta of
the inferred $E_K$ \citep{Blondin2017}.

For SN~2005bf, one interpretation proposed by \citet{Maeda2007} is a unipolar blob of $\approx0.1$--$0.4\,M_\odot$, containing $\approx0.02$--$0.06\,M_\odot$ of $^{56}$Ni and moving at $\gtrsim2000$~km~s$^{-1}$, which they linked to a neutron-star kick in the magnetar scenario. A similar off-centre, oxygen-rich component could account for the narrow blueshifted [\ion{O}{i}] emission in SN~2025few that the one-zone model does not reproduce.

\subsection{Progenitor and power-source implications}
\label{sec:implications}

The observational constraints indicate that SN~2025few arose from a He-rich progenitor surrounded by compact CSM. The early cooling emission requires a progenitor radius of $\approx63\,R_\odot$, the largest radius inferred for a Type~Ib event analyzed with the same formalism, subject to the model dependence discussed in Sect.~\ref{sec:cooling}. The transient \ion{N}{iii}/\ion{C}{iii} and \ion{He}{ii} emission independently reveals ionized material within $\simeq(1.0$--$2.5)\times10^{15}$~cm. Later, the broad-band polarization and blueshifted [\ion{O}{i}] features are consistent with aspherical ejecta.

Taken together, the observations favor an additional power source over radioactivity alone. A purely radioactive origin requires $\simeq0.9\,M_\odot$ of $^{56}$Ni (Sect.~\ref{sec:Nionly}), consistent with the complementary time-weighted energy-budget check. The finite-shell CSM+$^{56}$Ni model fits the light curve with a lower $M_{ej}$, but lacks the CSI signatures characteristic of SNe\,Ibn, and requires  $E_{K}\simeq5.4\times10^{51}$~erg, corresponding to a characteristic ejecta velocity of  $\simeq12\,000$~km~s$^{-1}$, approximately twice the measured \ion{Fe}{ii} velocities (Sect.~\ref{sec:csm}). Only the $^{56}$Ni+magnetar model is consistent with the light-curve energetics, the absence of CSI signatures, and the $0.28\,M_\odot$ of $^{56}$Ni required by the nebular model of the continuum-subtracted spectrum (Sect.~\ref{sec:neb_model}), in which the blue continuum is attributed to a non-radioactive source.  The engine largely removes the $^{56}$Ni discrepancy. The hybrid solution lies above the $\simeq0.14\,M_{\odot}$ ceiling of neutrino-driven He-star models with only $53\%$ posterior probability, its median exceeding that ceiling by a factor of $\simeq1.06$ rather than the factor of six required without an engine (Sect.~\ref{sec:Nionly}). 

Fig.~\ref{fig:magnetar_BP} compares these engine parameters with published
magnetar fits. SN~2025few lies among the slowly rotating ($P_0\approx10$--20~ms) magnetars with $B_p\sim10^{14}$--$10^{15}$~G inferred for other SE~SNe with broad, luminous light curves, including the He-rich SNe~2012au \citep{Pandey2021} and 2005bf \citep{Maeda2007} and the SN\,Ic iPTF15dtg ($P_0=19$~ms, $B_p=1.6\times10^{14}$~G; \citealt{Taddia2019}). By contrast, every SN\,Ic-BL in the sample of \citet{Zhu2026}, including 11 GRB-SNe, requires $B_p>10^{15}$~G, with initial periods spanning $\approx0.7$--8~ms, and SLSNe\,I cluster at $P_0\approx2.4$~ms and $B_p\approx10^{14}$~G \citep{Nicholl2017}. With $E_{rot}\propto P_0^{-2}$, the engine of SN~2025few carries $\sim$50 times less rotational energy ($\approx10^{50}$~erg) than these millisecond magnetars. This comparison is indicative only as the inferred parameters depend strongly on the model, code, and priors (for SN~1998bw, $P_0$ differs by a factor of $\sim$13 between \citealt{Zhu2026} and \citealt{Kumar2025}), and our $P_0$ posterior lies in the upper part of its 8--18~ms prior range. Because several comparison objects lie at or beyond that upper bound, we repeated the fit with the spin-period prior widened to $P_{0}\sim U(1,50)$~ms, spanning the millisecond regime and the slowest
published SE~SN fits. The spin period remains consistent, $P_{0}=13.9^{+1.2}_{-0.7}$~ms, and the median $B_p$ is unchanged within its uncertainty at $3.1\times10^{14}$~G (Appendix~\ref{app:priorsens}).  For the adopted fit, and a moment of inertia of $1.3\times10^{45}$~g~cm$^{2}$, these imply $E_{rot}\simeq1.3\times10^{50}$~erg, of which $\simeq90\%$ is released by the last epoch. For the adopted fit, integrating the \texttt{redback} spin-down luminosity gives a released fraction $2t/(t_p+2t)$, with $t_p=59$~days. The model radiates $7.95\times10^{49}$~erg between $+8.5$ and $+265.5$~days, against the observed $7.80\times10^{49}$~erg over the same interval, and assigns $6.43\times10^{49}$~erg to the engine and $1.52\times10^{49}$~erg to the decay chain. The engine therefore converts $\simeq49\%$ of its rotational energy into radiation, with expansion losses reducing the energy available for radiation. The spin-down parameter $t_p$ varies as $P_{0}^{2}/B_{p}^{2}$ and so inherits the $B_{p}$ range of Appendix~\ref{app:priorsens}, spanning $\simeq45$--$67$~days across $B_{p}=3.0$--$3.6\times10^{14}$~G, against a diffusion time of $\simeq42$~days, $\tau_{d}=[2\kappa M_{ej}/(\beta c\,v_{ej})]^{1/2}$ with $\beta=13.7$ \citep{Arnett1982} at the fitted parameters. The engine therefore deposits its energy on roughly the timescale over which the ejecta become transparent, which is why about half of it is radiated. The $^{56}$Ni channel radiates $\simeq77\%$ of the decay energy released over the same interval, a larger fraction than the engine achieves, because at the adopted $\gamma$-ray opacity the decay products remain well trapped to the latest epochs.

\section{Conclusion}

SN~2025few was detected by ATLAS only $1.9$\,days after the estimated explosion epoch, enabling the rise and decline of the initial cooling peak to be resolved. This component reached maximum at $\simeq+3.9$\,days and declined to a local minimum at $\simeq+7.3$\,days, before the light curves began a much slower $\simeq50$\,day rise to $M_r=-18.9$\,mag. The resulting double-peaked morphology therefore combines a short-lived post-shock-breakout cooling phase with an unusually broad and luminous main peak. An analytic cooling model implies a progenitor radius of $R_{*}\simeq63^{+9}_{-8}\,R_\odot$, the largest inferred for a Type~Ib SN using this formalism. The uncertainty in the explosion epoch introduces an additional systematic uncertainty of roughly $\pm30\,R_{\odot}$ (Sect.~\ref{sec:cooling}). Fitting the same photometry with the extended-envelope model of \citet{Piro2021ApJ...909..209P} yields a substantially larger radius of $R_{e}\simeq340\,R_{\odot}$. However, the early light curve primarily constrains the combination $R_eE_e^{7/8}M_e^{-5/8}$, highlighting the model dependence of the inferred radius.
The $+3.8$\,day spectrum contains transient \ion{N}{iii}/\ion{C}{iii} and \ion{He}{ii} emission with luminosities of $\simeq0.9\times10^{39}$ and $\simeq1.5\times10^{39}$~erg~s$^{-1}$ and a flux ratio of $0.61\pm0.17$. Their disappearance by $+11$~days constrains the emitting material to $R_{CSM}\lesssim(1.0$--$2.5)\times10^{15}$~cm  ($\simeq(1.4$--$3.6)\times10^4\,R_\odot$) if it was overtaken by the ejecta.

The emergence of multiple optical P\,Cygni \ion{He}{i} features, together with the fact that no convincing H features are identified in the optical and NIR spectral sequences, establishes the SN\,Ib classification. Broad-band polarization reaching $\simeq1.9\%$ is consistent with substantial ejecta asphericity. At $+294$~days, the spectrum retains a stronger pseudo-continuum and more blended structure than SN~1993J at the essentially contemporaneous epoch of $+283$~days, and more closely resembles SN~1993J at early phases, consistent with the slower evolution of SN~2025few.

Of the analytic descriptions of the bolometric light curve considered,  the combined $^{56}$Ni+magnetar model is preferred, which implies  $M_{ej}\simeq11\,M_\odot$ and $M_{Ni}$ constrained by the light curve only to $\lesssim0.34\,M_\odot$. A radioactive-only origin would require $M_{Ni}\simeq0.9\,M_\odot$, consistent with the time-weighted energy budget and far above the yields of He-star explosion models.
A finite-shell CSI+$^{56}$Ni model provides an alternative, with  $M_{ej}\simeq4.0\,M_\odot$, $M_{Ni}\simeq0.28\,M_\odot$, and $M_{CSM}\simeq2.2\,M_{\odot}$; its inferred radial extent is larger than that of the flash-ionized material and would therefore represent a distinct CSM component. 
Across the nebular sequence, both [\ion{O}{i}] $\lambda5577$ and
blue-side structure in [\ion{O}{i}] $\lambda\lambda6300,6364$ recur at
blueshifted velocities of approximately $-1600$ to $-2100$~km~s$^{-1}$.
A one-zone non-LTE calculation of an emitting region consisting of
$\approx 1.5\,M_\odot$ of oxygen- and
carbon-dominated material and $0.28\,M_\odot$ of $^{56}$Ni reproduces the broad [\ion{O}{i}] $\lambda\lambda6300,6364$ complex, but does not account for the narrower blue component. This $^{56}$Ni mass is conditional on assigning the underlying blue emission to a non-radioactive source; attributing the full unsubtracted flux to radioactive heating would instead require $M_{Ni}\simeq0.7\,M_{\odot}$ (Sect.~\ref{sec:neb_model}).

Turning to the engine interpretation, the hybrid $^{56}$Ni+magnetar fit to
the bolometric light curve yields  $P_0\approx14$~ms and
 $B_p\approx3\times10^{14}$~G. These values place SN~2025few among the slowly rotating, $B_p\sim10^{14}$--$10^{15}$~G magnetars inferred for other luminous SE~SNe, including the He-rich SNe~2005bf and 2012au, and the SN\,Ic iPTF15dtg, whereas SNe\,Ic-BL all require $B_p>10^{15}$~G (Fig.~\ref{fig:magnetar_BP}). Among these objects, SN~2012au provides a particularly relevant late-time engine-powered analogue. Pulsar-wind-nebula photoionization models reproduce its nebular oxygen emission, while compact, stationary radio rebrightening beginning at approximately 6.7~yr further strengthens the engine interpretation \citep{Milisavljevic2018,OmandJerkstrand2023,Wiston2026,Lazda2026}. 
Continued monitoring of SN~2025few for evolution in the relative strengths of [\ion{O}{i}], [\ion{O}{ii}], and [\ion{O}{iii}], and for delayed radio
emission, can therefore test this analogy.

More generally, pulsar-wind nebulae are potential sites of high-energy particle acceleration \citep{Murase2015,Ohira2018,Fang2019}. Such systems may produce TeV gamma rays and high-energy neutrinos, with the gamma-ray emission potentially extending toward PeV energies if particles are accelerated to multi-PeV energies and internal attenuation is sufficiently weak \citep{Fang2019,Murase2019}. Luminous, slowly evolving SE SNe showing evidence for sustained central deposition  may therefore constitute a useful target class for observations with the Cherenkov Telescope Array Observatory  \citep{CTAO2019}.

\section*{Data availability}

The spectra presented in this work are publicly available through the WISeREP repository \citep{Ofer2012} and can be downloaded from \url{https://www.wiserep.org/object/2025few}. Broadband photometry of SN~2025few is available in electronic form at the CDS via anonymous ftp to cdsarc.u-strasbg.fr (130.79.128.5) or via \url{http://cdsweb.u-strasbg.fr/cgi-bin/qcat?J/A+A/}.

\begin{acknowledgements}

We thank the referee for a constructive report, and A.~Gal-Yam and D.~Kushnir for
their comments on the first version of the manuscript
posted on arXiv.

The Aarhus SN group is funded by the Independent Research Fund Denmark (IRFD, grant number  10.46540/2032-00022B). 
R.C. is supported by the Grants-in-Aid for Scientific Research of the Japan Society for the Promotion of Science (JP26KJ1231).
L.G. has financial support from MCIN and AEI 10.13039/501100011033 under projects PID2023-151307NB-I00, CEX2020-001058-M, and by the MaX-CSIC Excellence Award MaX4-SOMMA-ICE.
C.P.G. acknowledges financial support from grant RYC2024-050959-I, funded by MICIU/AEI/10.13039/501100011033 and FSE+, and from grants PID2025-172154NA-I00 and PID2023-151307NB-I00, funded by MICIU/AEI/10.13039/501100011033, FSE+, ERDF, and the EU. Additional support was provided by CSIC through PIE 20215AT016, the María de Maeztu Unit of Excellence programme (CEX2020-001058-M), and the MaX-CSIC Excellence Award (MaX4-SOMMA-ICE).

Y.-Z. Cai acknowledges support from the National Natural Science Foundation of China (No. 12303054), the Yunnan Fundamental Research Projects (Nos. 202401AU070063 and 202501AS070078), the National Key Research and Development Program of China (No. 2024YFA1611603), the International Centre of SNe (ICESUN), Yunnan Key Laboratory of Supernova Research (No. 202505AV340004), and the SOXS project (PI S. Campana).

P.C. acknowledges support from the Secretary of Universities and Research, Government of Catalonia, through the EU Horizon 2020 Marie Sk\l{}odowska-Curie and Beatriu de Pin\'os programme (2024 BP 00125), and from the Consejo Superior de Investigaciones Cient\'ificas (CSIC) through the Unidad de Excelencia Mar\'ia de Maeztu programme (CEX2020-001058-M), financed by MCIN/AEI/10.13039/501100011033, and the MaX-CSIC Excellence Award MaX4-SOMMA-ICE.
J.T.H. acknowledges support from NASA through the NASA Hubble Fellowship grant HST-HF2-51577.001-A, awarded by STScI. STScI is operated by the Association of Universities for Research in Astronomy, Incorporated, under NASA contract NAS5-26555.
T.K. acknowledges support from the Research Council of Finland project 360274.

H.K. was funded by the Research Council of Finland projects 358691 and 358692.

 Parts of this research were supported by the Australian Research Council Centre of Excellence for Gravitational Wave Discovery (OzGrav), through project number CE230100016.
 
T.E.M.B. is funded by Horizon Europe ERC grant no. 101125877.

SJS acknowledges funding from STFC Grants ST/Y001605/1, ST/X001253/1, a Royal Society Research Professorship and the Hintze Family Charitable Foundation. 

NOT observations were obtained under program IDs 70-503, 71-011, and 72-503. 
 Based on observations made with the Gran Telescopio Canarias (GTC), installed at the Spanish Observatorio del Roque de los Muchachos of the Instituto de Astrof\'isica de Canarias on the island of La Palma, under programmes GTC2D-25B and GTC2A-26A.
Based on observations collected at ESO as part of ePESSTO+ (PI: Inserra); ESO program ID 112.25JQ.

Based in part on observations obtained with the ANU 2.3-m telescope under programs 2510111 and 2510113, with recent  automation enhancements supported by the Centre for Gravitational Astrophysics and the ANU Research School of Astronomy \& Astrophysics via Australian Research Council grant LE230100063. The Lens proposal system is maintained by the AAO Research Data \& Software team as part of the Data Central Science Platform. 
We acknowledge the Gamilaraay people as the traditional custodians of the land on which the telescope stands and pay our respects to Elders past and present.

 ATLAS is primarily funded through NASA grants NN12AR55G, 80NSSC18K0284, and 80NSSC18K1575. The ATLAS science products are provided by the University of Hawaii, QUB, STScI, SAAO  and Millennium Institute of Astrophysics in Chile,  the Instituto de Astrofísica de Canarias, and the University of Oxford. 

\end{acknowledgements}

\bibliographystyle{aa}
\bibliography{bibtex.bib}

\clearpage 

\begin{appendix}
\nolinenumbers

\section{Supplementary observational material}
\subsection{Observations and data reduction}
\label{app:obs}

\paragraph{Imaging and polarimetry.}

Broad-band imaging of SN~2025few was obtained as part of our follow-up campaign using a combination of dedicated follow-up observations and public survey data. These include ATLAS and ZTF forced photometry, multi-band imaging obtained with the 1-m Henrietta Swope telescope and the 0.8-m Joan Oró Telescope (TJO) as part of the Precision Observations of Infant Supernova Explosions (POISE; \citealt{Burns2021})\footnote{\url{https://poise.obs.carnegiescience.edu/}.} program, and the 2.56-m Nordic Optical Telescope (NOT; \citealt{Djupvik2010}) and Asiago 67/92-cm Schmidt Telescope as part of the NOT Un-biased Transient Survey 2 (NUTS2).\footnote{\url{https://nuts.sn.ie/}.}
The optical imaging was reduced using instrument-specific pipelines. Swope data were processed with the \textit{Carnegie Supernova Project} (CSP) reduction pipeline, NOT imaging was reduced with the \texttt{ALFOSCGUI} pipeline developed by E. Cappellaro, while the TJO and Asiago imaging were reduced using standard bias subtraction, flat-field correction, and astrometric calibration procedures. 
The dedicated follow-up campaign yielded 270 optical measurements in the $uBgVri$ bands spanning phases from approximately +4 to +266 days (Table~\ref{tab:photometry2025few}). 

\begin{table}[!b]
\compacttablefoot
\setlength{\tabcolsep}{3pt}
\centering
\caption{Log of imaging polarimetry observations of SN~2025few.}
\label{tab:pol_log}
\tiny
\begin{tabular}{lcccc}
\toprule
Date & MJD & Telescope & Instrument & Filters \\
\midrule
2025 May 03.0 & 60798.0 & NOT & ALFOSC & $V,R$ \\
2025 May 26.0 & 60821.0 & NOT & ALFOSC & $V,R$ \\
2025 Jun 22.0 & 60848.0 & NOT & ALFOSC & $V,R$ \\
2025 Jul 20.9 & 60876.9 & NOT & ALFOSC & $V,R$ \\
\bottomrule
\end{tabular}
\end{table}

In addition, we incorporated 102 one-day stacked ATLAS forced-photometry measurements in the $c$ and $o$ bands, the majority obtained in the $o$ band, using the public ATLAS Fallingstar forced-photometry service \citep{Tonry2018,Shingles2021}. We also incorporated 28 ZTF forced-photometry measurements in the $g$ and $r$ bands. These were obtained through the ZTF Forced Photometry Service and processed following the standard workflow, including the recommended baseline corrections \citep[see][]{Masci2023}; only measurements with a signal-to-noise ratio greater than three were retained.

NUTS2 also obtained near-infrared (NIR) imaging with NOT (+ NOTCam; \citealt{Abbott2000}), consisting of four epochs in the $J$ band, three in the $H$ band, and four in the $K$ band between +86 and +312 days. These data were reduced using standard \texttt{IRAF} routines.
Host-galaxy template subtraction was performed on all of our science images using the \texttt{ImageMatch}.\footnote{\url{https://code.obs.carnegiescience.edu/Algorithms/imagematch}.} software. Optical template images were obtained with the Swope telescope in February 2026, while a small number of late-time optical images employed templates constructed from archival Pan-STARRS1 imaging \citep{Chambers2016}. NIR host-galaxy template images were constructed from archival Wide Field Camera (WFCAM) imaging obtained with the 3.8-m United Kingdom Infrared Telescope (UKIRT) \citep{Casali2007,Lawrence2007}.

Photometry of SN~2025few was computed from the host-subtracted images using a custom photometric reduction pipeline based on  \texttt{photutils} functions contained within the \texttt{Astropy} ecosystem \citep{Bradley2025,2018AJ....156..123A}.\footnote{\url{https://github.com/SNflows/flows}.} The SN brightness was measured following effective point-spread function (PSF) fitting \citep{Anderson2000}, and calibrated with photometric zeropoints determined independently for each observing night using sequence stars with catalog magnitudes from the ATLAS REFCAT2 catalog \citep{Tonry2018b}  for $gri$ and for the NIR
$JHK$, and from APASS \citep{Henden2018} for $B$ and $V$, with the $u$-band values superseded by
SDSS \citep{Abdurrouf2022} where available. The $ugri$ photometry is therefore on the AB system,
$BV$ on the Johnson--Cousins (Vega) system, and $JHK$ on the 2MASS (Vega)
system. The resulting optical and NIR photometry is available electronically through the Strasbourg astronomical Data Centre (CDS).

In addition to the broad-band imaging of SN~2025few,  polarimetry imaging was obtained at four epochs with the NOT (+ ALFOSC) in the $V$ and $R$ bands. These observations span phases from near maximum light to approximately +120 days. A summary of these observations is listed in Table~\ref{tab:pol_log}.

\begin{figure}[!t]
\centering
\includegraphics[width=\linewidth]{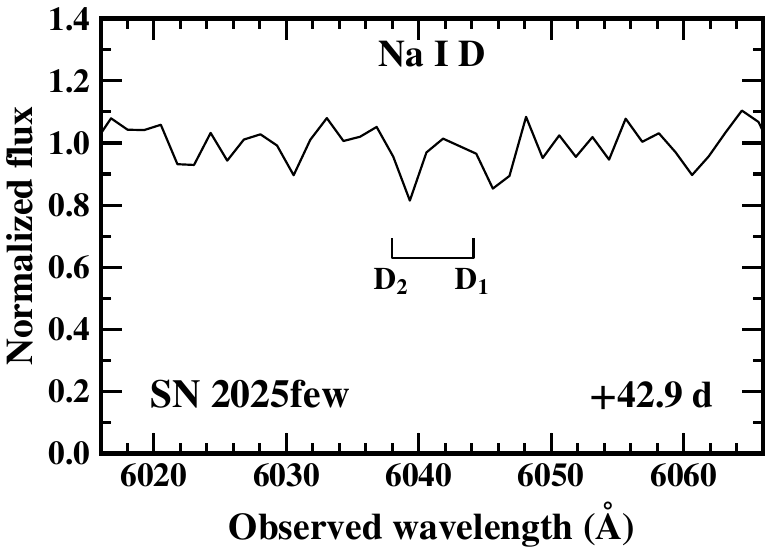}
\caption{Continuum-normalized WiFeS spectrum of SN~2025few at $+42.9$~days after explosion. The ends of the bracket mark the expected wavelengths of the \ion{Na}{i}\,D$_2$ and D$_1$ lines at the host redshift ($z=0.025137$). Neither line is securely detected. Direct integration across the doublet gives a $3\sigma$ upper limit of $1.15$~\AA\ on the combined equivalent width.}
\label{fig:NaID}
\end{figure}

\paragraph{Spectroscopy.} 
A total of \opticalspectra\ optical and \nirspectra\ NIR spectroscopic epochs of SN~2025few are presented. The journal of spectroscopic observations is given in Table~\ref{tab:specjor} and is also available at the CDS. The optical spectra span phases from $+3.8$ to $+329$ days, while the NIR spectroscopy covers phases from $+12$ to $+102$ days. 
The majority of the optical spectroscopy was obtained as part of the POISE and NUTS programs. Observations were carried out using multiple facilities, including the UH88 telescope (+ SNIFS; \citealt{Lantz2004}), the NOT (+ ALFOSC), the Magellan Baade telescope (+ IMACS; \citealt{Dressler2011}), the ANU 2.3-m telescope at Siding Spring Observatory (+ WiFeS; \citealt{Dopita2007,Dopita2010}), the W. M. Keck Observatory (+ LRIS; \citealt{Oke1995}), and the Gran Telescopio Canarias (+ OSIRIS; \citealt{Cepa2000}). In addition, seven epochs of spectroscopy were taken  with the ESO NTT (+ EFOSC2; \citealt{Buzzoni1984}) via the ePESSTO+ collaboration  \citep{Smartt2015}.
We retrieved two optical spectra from WISeREP \citep{Ofer2012}, one obtained with the Kast double spectrograph on the Lick Shane telescope at $+19.3$~days \citep{Miller1993} and the other with NOT (+ ALFOSC) at $+70.7$~days. We obtained the $+3.8$~day classification spectrum with UH88 (+ SNIFS) and reported it to the Transient Name Server.
The optical spectra were calibrated to contemporaneous or interpolated broadband photometry. For the final two nebular spectra, where contemporaneous photometry was unavailable, the absolute flux scale was established by extrapolating the bolometric light curve (see below).


\begin{table}[!t]
\compacttablefoot
\setlength{\tabcolsep}{3pt}
\centering
\caption{Photometric properties of SN\,2025few from GP peak fits.}\label{tab:phot_prop2025few}
\tiny
\rowcolors{2}{gray!15}{white}
\begin{tabular}{ccccc}
    \toprule
    \toprule
Filter  & Peak Time &  $m_{max}$  & $M_{max}$\tablefootmark{a} & $t_{rise}$\tablefootmark{b} \\
  & (MJD) &  (mag) & (mag)  & (days)\\
  \midrule
$u$ & $60789.25\pm 1.05$ & $17.29 \pm 0.01$ & $-18.05 \pm 0.09$ & $33.84 \pm 2.20$\\
$B$ & $60798.80\pm 1.58$ & $16.98 \pm 0.02$ & $-18.35 \pm 0.08$ & $43.14 \pm 2.48$\\
$g$ & $60798.40\pm 0.83$ & $16.64 \pm 0.01$ & $-18.67 \pm 0.07$ & $42.75 \pm 2.11$\\
$V$ & $60800.65\pm 1.58$ & $16.62 \pm 0.01$ & $-18.69 \pm 0.06$ & $44.94 \pm 2.48$\\
$r$ & $60805.70\pm 0.65$ & $16.43 \pm 0.01$ & $-18.87 \pm 0.06$ & $49.85 \pm 2.05$\\
$i$ & $60810.05\pm 1.65$ & $16.41 \pm 0.02$ & $-18.88 \pm 0.05$ & $54.09 \pm 2.52$\\
  \bottomrule
\end{tabular}
\tablefoot{\\
\tablefoottext{a}{Absolute magnitudes are corrected for Galactic reddening using $E(B-V)_{gal}=0.018$ mag. The quoted uncertainties add in quadrature the apparent-magnitude uncertainty, the adopted distance modulus, and a $\sigma_{E(B-V)}=0.020$ mag.}
\tablefoottext{b}{Rest-frame days since $t_{exp,ref} =$ MJD \texp; the uncertainty is computed by propagating in quadrature the GP-derived uncertainty on the peak epoch, the 2.0-day uncertainty on the explosion epoch, and the redshift uncertainty, with all time terms converted to the rest frame.}}
\end{table}



NIR spectroscopy was obtained by POISE using the Magellan Baade telescope (+ FIRE; \citealt{Simcoe2013}) and the NASA Infrared Telescope Facility (IRTF, + SpeX; \citealt{Rayner2003}). The FIRE spectra were acquired in high-throughput prism mode using a $0\farcs6$ slit \citep{Hsiao2019}, then reduced, flux-calibrated, and corrected for telluric contamination following standard procedures using observations of an A0V star \citep{Cushing2004,Hsiao2019}. The IRTF observations were obtained as part of the Hawai'i Infrared Supernova Study (HISS) and processed following the acquisition and reduction procedures described by \citet{Medler2025HISS,Hoogendam2025pxl,Medler2025ixf,Hoogendam2025epr}.

\paragraph{Host reddening from \ion{Na}{i}\,D.}
Figure~\ref{fig:NaID} shows the WiFeS spectrum of SN~2025few at $+42.9$~days around the expected position of the host \ion{Na}{i}\,D doublet. The two WiFeS spectra are the highest-resolution data in our sample; of these, the earlier one at $+21.5$~days is too noisy to provide a useful constraint. We normalize the $+42.9$~day spectrum with a cubic pseudo-continuum fitted over $5960$--$6130$~\AA\ in the observed frame, excluding the regions within $9$~\AA\ of each expected line center. We integrate the absorption directly across both components ($6036.0$--$6046.1$~\AA). Adding three times the uncertainty estimated from the continuum scatter to the measured equivalent width gives an upper limit of $1.15$~\AA. This corresponds to nominal limits of $E(B-V)_{\rm host}<0.31$~mag using the calibration of \citet{Poznanski2012} and $<0.35$~mag using the $A_V$--$EW$ relation of \citet{Stritzinger2018b}. Given the large scatter in the empirical relations between \ion{Na}{i}\,D absorption and extinction \citep{Poznanski2011,Phillips2013}, we rely on the color evolution of SN~2025few (Sect.~\ref{sec:colors}), which is consistent with minimal host-galaxy reddening.

\begin{figure}[!t]
\centering
\includegraphics[width=\linewidth]{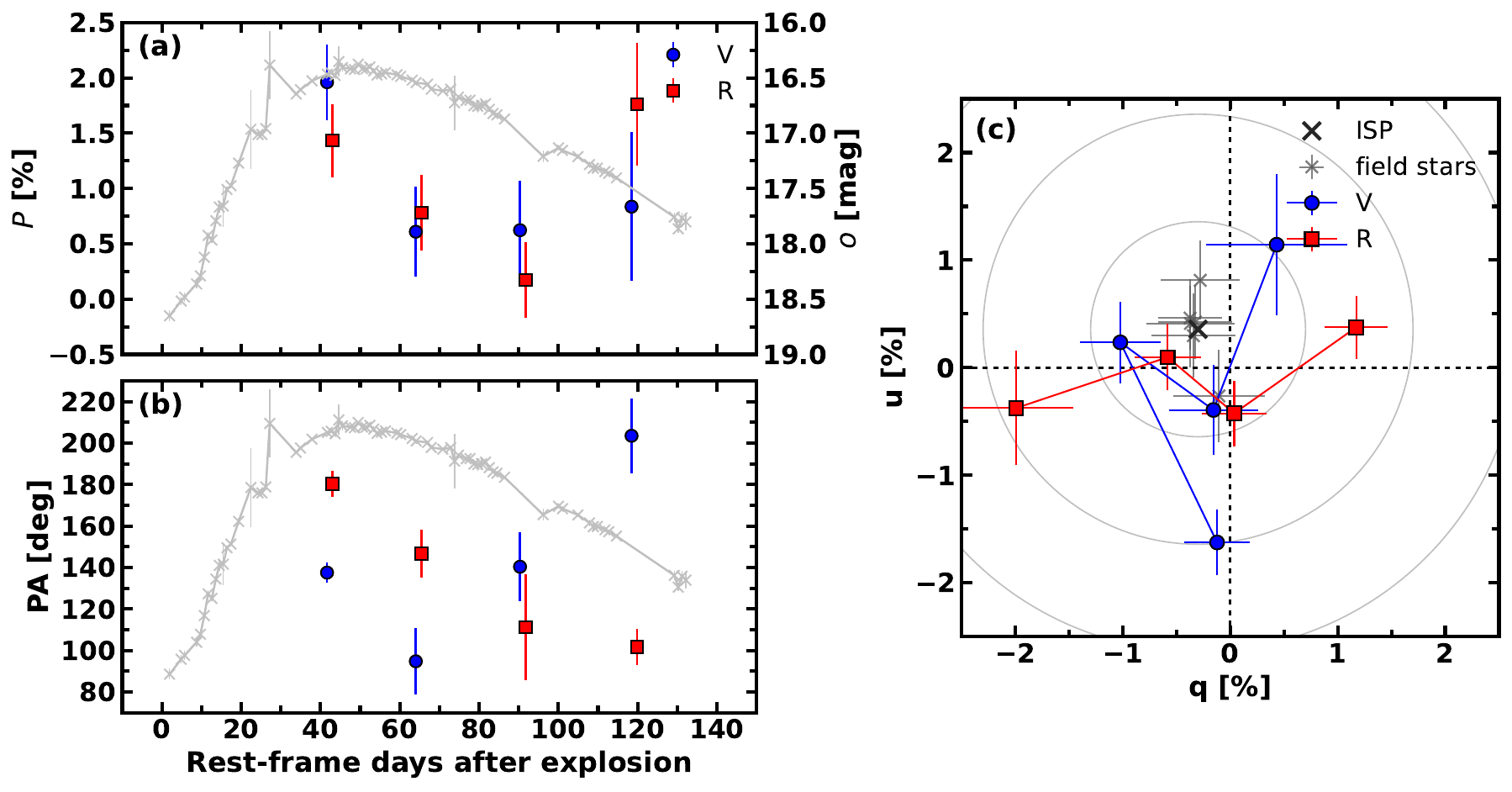}
\caption{Broad-band imaging polarimetry of SN~2025few. \textit{(a)}
Evolution of the degree of polarization in the $V$ and $R$ bands, shown
together with the ATLAS $o$-band light curve (in grey). \textit{(b)} Corresponding
evolution of the polarization angle. Phases in panels (a) and (b) are
rest-frame days after explosion; simultaneous $V$ and $R$ points are offset
by $\mp0.7$~days for legibility only. Since the position angle is defined
modulo $180\degr$, values below $70\degr$ are plotted shifted by
$+180\degr$ so that all four epochs fall within the panel; this affects the
$R$-band point at $+42$~days ($0.3\degr$) and the $V$-band point at
$+119$~days ($23.5\degr$). Uncertainties in both panels include the
contribution of the ISP (Sect.~\ref{sec:pol}), and $P$ is corrected
for bias with the asymptotic estimator \citep{Montier2015}. \textit{(c)} Stokes $q$--$u$ plane, showing the
\emph{uncorrected} measurements so that the ISP determination is visible:
blue circles and red squares are the $V$- and $R$-band values, gray crosses
the six field stars, and the heavy cross the adopted ISP at
$q=-0.299\%$, $u=+0.357\%$. Panels (a) and (b) show ISP-corrected
quantities, and the concentric gray circles are centred on the adopted
ISP so that the distance of each point from the heavy cross is the
ISP-subtracted $P$ plotted in panel (a).}
\label{fig:pol}
\end{figure}

\begin{figure*}[!htb]
\centering
\begin{minipage}[c]{0.74\textwidth}
\includegraphics[width=0.49\linewidth]{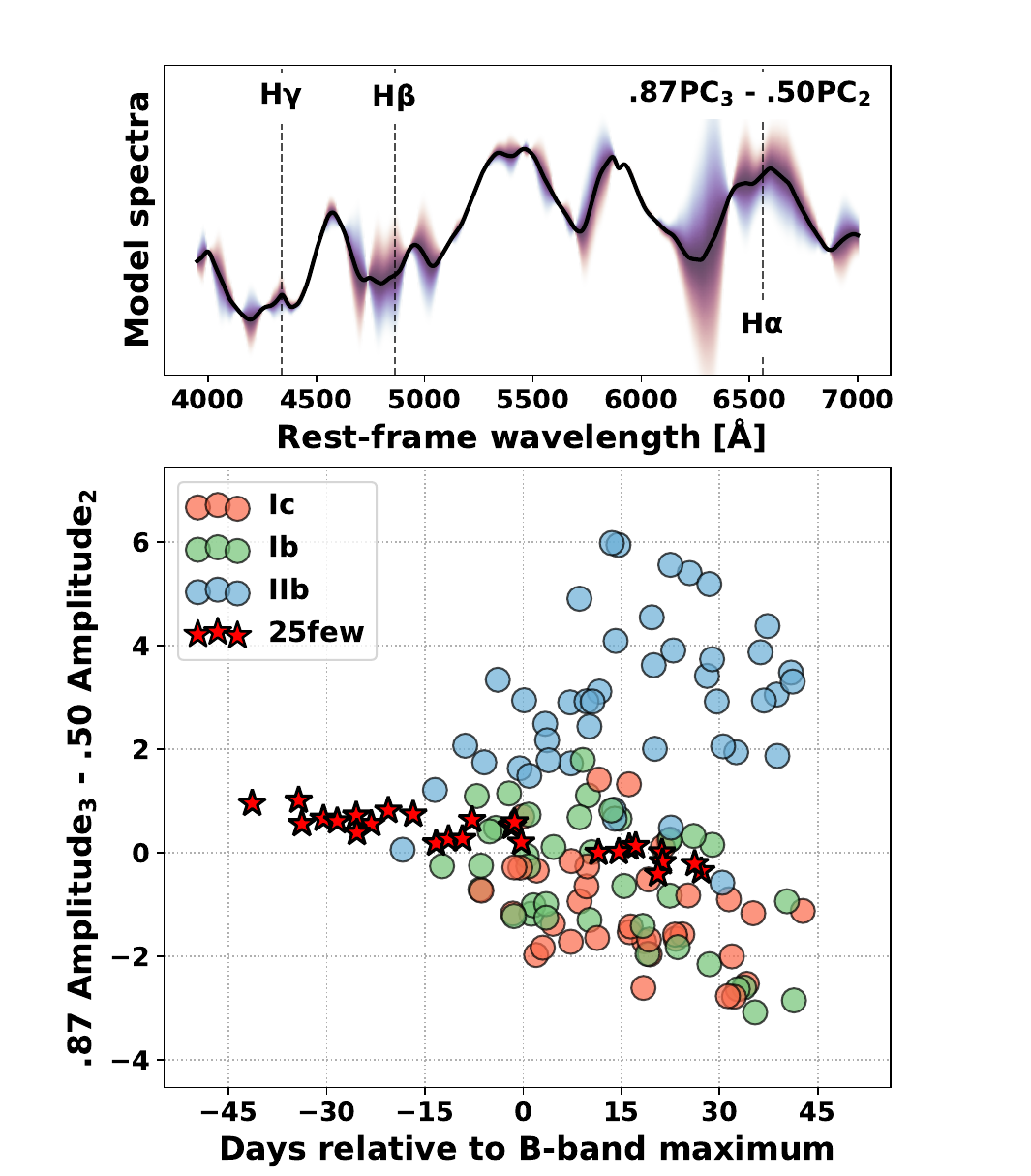}\hfill
\includegraphics[width=0.49\linewidth]{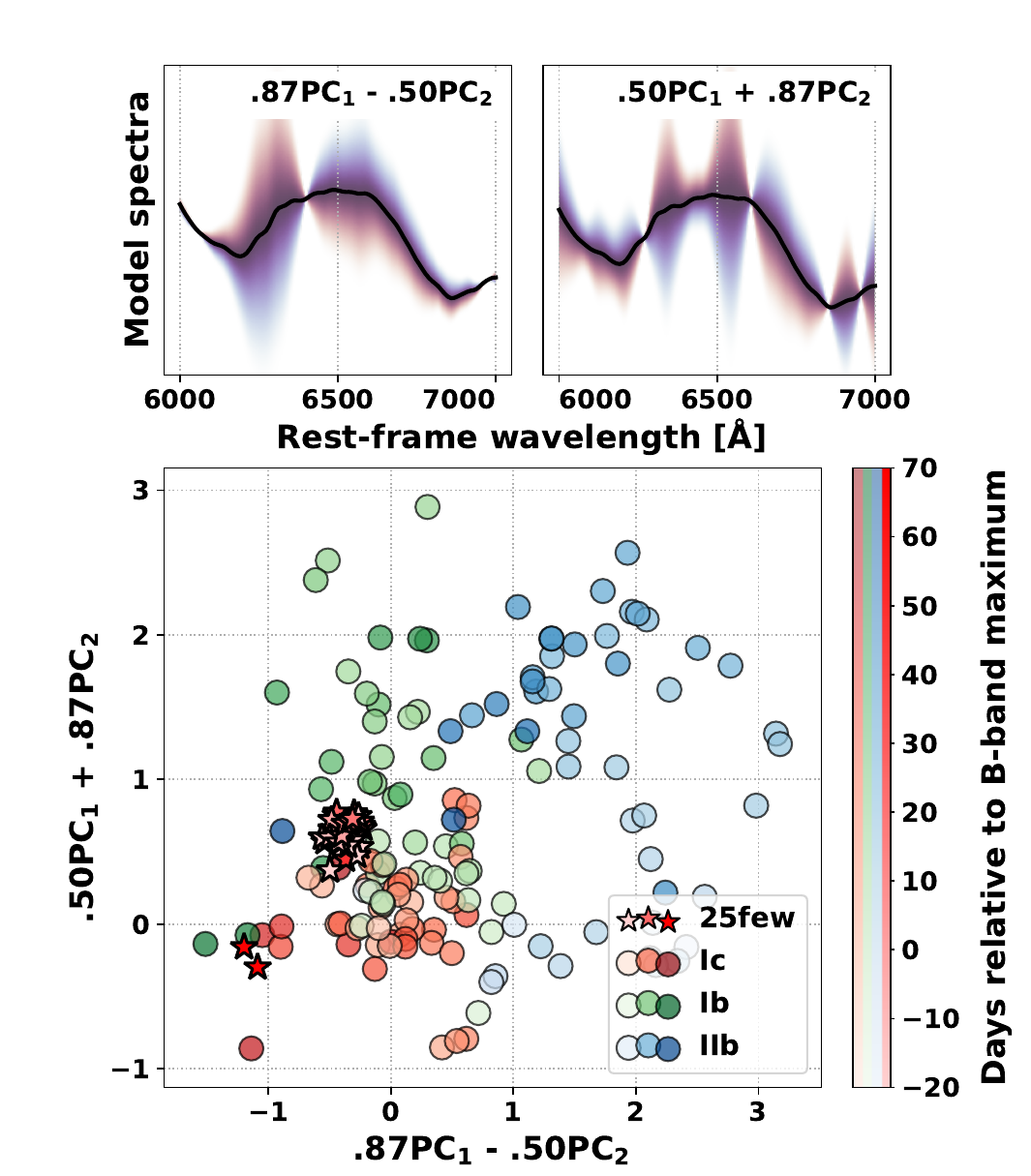}
\end{minipage}\hfill
\begin{minipage}[c]{0.24\textwidth}
\caption{Principal component analysis (PCA) of the spectroscopic time series of SN~2025few (red stars) compared to SE SNe   \citep{Holmbo2023}. For each PCA projection, the upper panel shows the mean spectrum together with variations corresponding to the principal components, where positive and negative amplitudes trace deviations along each component, while the lower panel shows the corresponding PCA amplitudes for individual spectra.
\textit{Left:} PCA projection defined over 3950--7000\,\AA, sensitive to Balmer features and separating SNe\,IIb from SNe\,Ib/c. The horizontal axis shows phase relative to $B$-band maximum.
\textit{Right:} PCA projection defined over 6000--7000\,\AA, centered on H$\alpha$ and \ion{He}{i}\,$\lambda6678$. The projections are linear combinations of the first two principal component amplitudes in a rotated coordinate system. SN~2025few occupies the SNe\,Ib locus with little evolution across epochs.}
\label{fig:PCA}
\end{minipage}
\end{figure*}

\FloatBarrier 
\section{Supplementary modeling material}

\subsection{Cooling and extended-envelope model tests}
\label{app:cooling_validation}

\paragraph{Validation against published fits.}
The CF08 relations used in Sect.~\ref{sec:cooling} were checked by reproducing the four objects analyzed by S2020. Using the same fitting procedure yields values of $R_*$ of $2.8$, $3.1$, $9.2$, and $28.0\,R_{\odot}$ for SNe~1999ex, iPTF13bvn, 2008D, and LSQ13abf, respectively, consistent with the published values. Our Bayesian implementation, which weights each measurement by its uncertainty, gives  $2.0^{+0.1}_{-0.1}$, $3.6^{+0.8}_{-0.3}$, $10.3^{+0.9}_{-0.7}$, and $31.2^{+3.0}_{-2.6}\,R_{\odot}$. SN~1999ex shows the largest difference because uncertainties in $T_{BB}$ are explicitly propagated in the Bayesian fit, reducing the strong temperature weighting of the original unweighted procedure. Figure~\ref{fig:cooling_comparison} shows the fitted models and data for all five objects.

\paragraph{Fit quality and radius mismatch.}
\label{app:cooling_diagnostics}

\begin{figure}[!tb]
\centering
\includegraphics[width=0.8\linewidth]{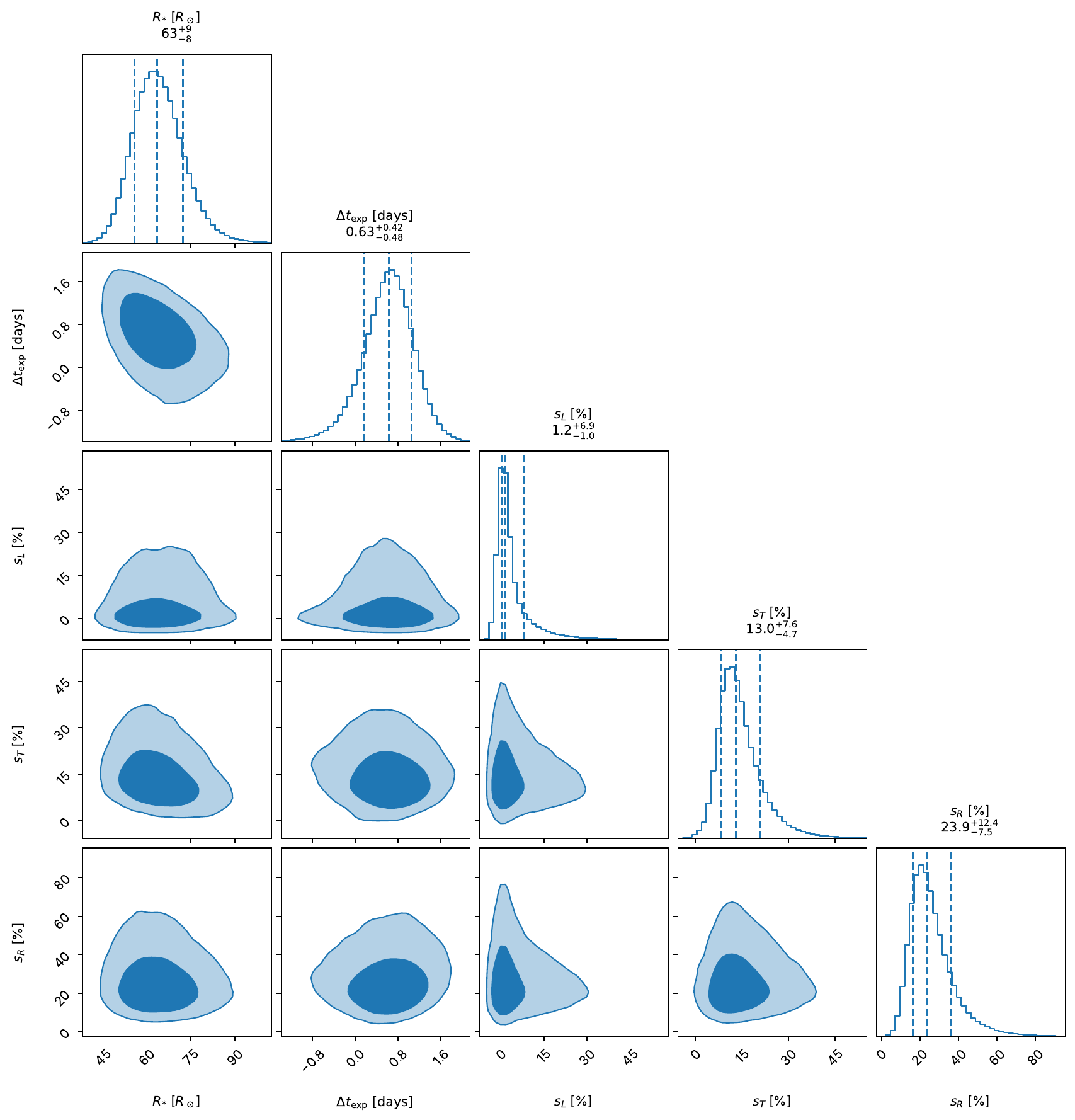}
\caption{Posterior distributions for the CF08  post-SBO cooling model fitted to the first five bolometric epochs of SN~2025few, sampled with \texttt{emcee}. Contours enclose the 68\% and 95\% credible regions. $R_{*}$ is the progenitor radius. The explosion epoch is
displayed as the observer-frame offset
$\Delta t_{exp}=t_{exp}-t_{exp,ref}$, in days; $s_{L}$, $s_{T}$ and $s_{R}$ are the fractional scatter terms for $L_{BB}$, $T_{BB}$ and $R_{BB}$. 
The anticorrelation between $R_{*}$ and $\Delta t_{exp}$ reflects the scaling $R_{*}\propto L\,t^{0.34}$, which makes the explosion epoch the dominant systematic. The small $s_{L}$ and large $s_{R}$ show that the model reproduces the cooling luminosity, which sets $R_{*}$, while failing to follow the photospheric radius (Sect.~\ref{sec:cooling}).}
\label{fig:cooling_corner}
\end{figure}

\begin{figure}[!tb]
\centering
\includegraphics[width=0.8\linewidth]{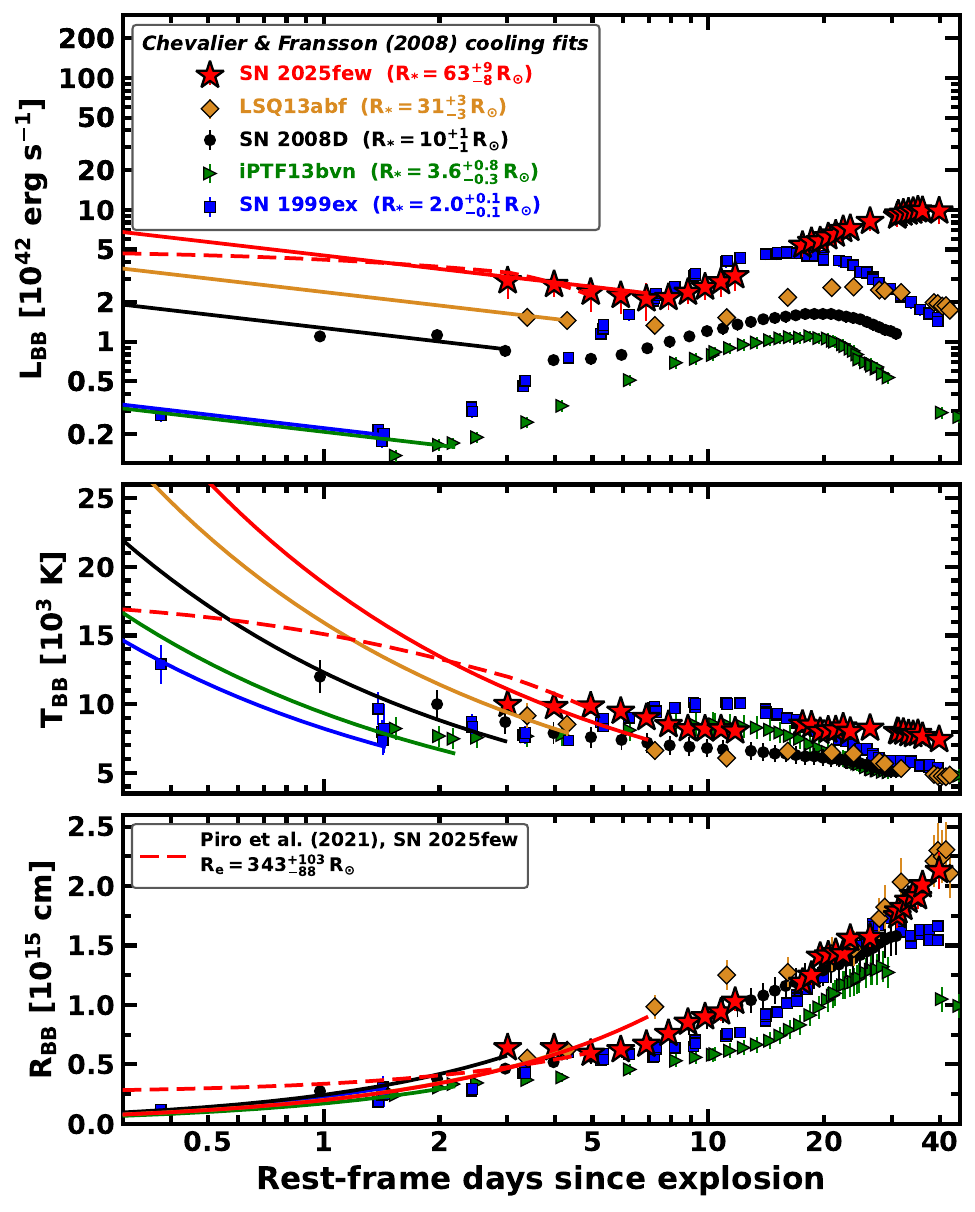}
\caption{Early $L_{BB}$, $T_{BB}$ and $R_{BB}$ (top to bottom) for SN~2025few and four comparison SNe\,Ib. Curves show the posterior-median \citet{Chevalier2008ApJ...683L.135C} models over the fitted epochs. The legend gives $R_*$.  The dashed red curve is the posterior median of the \citet{Piro2021ApJ...909..209P} extended-envelope fit to SN~2025few (Appendix~\ref{app:piro}), over the epochs that fit used. It was made to the ATLAS and Swope flux densities and carries its own explosion epoch, so here it is a prediction rather than a fit to the points shown. It reproduces $L_{BB}$ to $10\%$ and $R_{BB}$ to $17\%$, against $8\%$ and $19\%$ for the CF08 model.}
\label{fig:cooling_comparison}
\end{figure}

The fit to SN~2025few described in Sect.~\ref{sec:cooling} reproduces the cooling luminosity to $s_L = 1.2\%$ but requires $s_R = 24\%$ (and $s_T = 13\%$), against 1–5\% for the comparison sample. The larger $s_R$ reflects the observed $R_{BB}$, which stays nearly constant at early times whereas the model predicts $r_{ph} \propto t^{0.78}$.
Between $+3.6$ and $+7.5$~days,  $R_{BB}$ is constant to within $4\%$ and only begins to expand after $+7.6$~days, where $\mathrm{d}\ln R_{BB}/\mathrm{d}\ln t=+0.56$. Over the same interval $R_{BB}/t$ falls from $20\,400$ to $10\,300$~km~s$^{-1}$ and then stays constant for the following fortnight. The CF08  solution, in which $r_{ph}\propto t^{0.78}$, assumes a fully ionized, expanding photosphere and cannot reproduce a static radius, so the mismatch is a limitation of the model rather than a defect of the data or of the fit. This matters for the interpretation of the quoted uncertainty but not for the central value. Of the three relations, $r_{ph}$ does not depend on $R_{12}$, while $T_{e}$ depends only weakly on it through $R_{12}^{0.25}$. The radius is therefore set almost entirely by $L_{c}$, which the model reproduces within the measurement uncertainties. The same pattern of small $s_L$ and large $s_R$ is visible in the corner plot of Fig.~\ref{fig:cooling_corner}.

The fit samples $t_{exp}$ under the adopted Gaussian prior rather than fixing it. Since $R_{*}\propto L\,t^{0.34}$, the explosion epoch dominates the error budget on the progenitor radius, and holding $t_{exp}$ at $\texp\pm2.0$ instead gives $R_{*}=28$--$92\,R_{\odot}$, bracketing the quoted $63^{+9}_{-8}\,R_{\odot}$. The $R_{*}$ prior bounds are not binding, since the posterior lies more than a decade inside them.

\paragraph{Extended-envelope fits.}
\label{app:piro}

As an independent check on the progenitor radius we fitted the
extended-envelope model of \citet{Piro2021ApJ...909..209P}, which describes
the extended material with a two-zone
broken power-law density profile, treats the envelope energy $E_{e}$ as a free
parameter rather than deriving it from the core, and follows the emission over
a longer interval. We adopt $n=10$ and $\delta=1.1$,  and note that the model assumes $\kappa=0.2\,\mathrm{cm^{2}\,g^{-1}}$ internally, and use the implementation
in \texttt{redback} \citep[][version 1.22.0]{Sarin2024}.

We fit the ATLAS $o$/$c$ and Swope $uBgVri$ flux densities over the
cooling window directly, rather than the derived bolometric quantities, so that
no bolometric correction is assumed, the model supplies $T(t)$ itself, and the
MJD~60752.48 non-detection enters as a one-sided upper limit. Because the
$^{56}$Ni contribution grows rapidly across this interval, reaching  $11$, $20$,
$35$, $52$ and $72\%$ of $L_{BB}$ at the five epochs up to and including the local
minimum when the Arnett fit is extrapolated
backwards, we restrict the fit to epochs at which it is below $\simeq37\%$.
This gives $R_{e}=343^{+103}_{-88}\,R_{\odot}$, $M_{e}=0.31\,M_{\odot}$,
$E_{e}=1.05\times10^{50}$~erg and $t_{exp}=60752.5^{+0.7}_{-0.6}$~MJD, with a
fractional flux scatter of $6.7\%$. Restricting the fit further, to epochs
below $22\%$, or extending it over the full window, changes
$\log_{10}(R_{e}E_{e}/M_{e})$ by less than $0.08$~dex, within its uncertainty;
the explosion epoch is the quantity affected by the contamination, moving to
MJD~60751.8 when the $^{56}$Ni-dominated epochs are retained. A joint fit of
shock cooling and $^{56}$Ni over the full window returns
$t_{exp}=60753.0^{+0.5}_{-0.6}$~MJD and $M_{Ni}=0.80\,M_{\odot}$, consistent with the Arnett value.

Three features of this fit bear on $R_{e}$. First, $t_{exp}$ lies inside its prior rather than against a bound. Second, the model
reproduces the observed early maximum, peaking in ATLAS $c$ at
MJD~$60758.3^{+0.3}_{-0.3}$ against the observed MJD~$60758.5$, with a
predicted rest-frame rise time of $5.6\pm0.6$~days. Third, the data constrain the combination
$R_eE_e^{7/8}M_e^{-5/8}$ to $\simeq8\%$, while
$\log R_e$ and $\log E_e$ are strongly anticorrelated
($\rho=-0.85$), as discussed in Sect.~\ref{sec:cooling}. For the adopted fit, we evaluated the posterior median flux at each detection
through MJD~60760.22. The mean magnitude residuals (model minus observed)
are $+0.06$, $+0.07$, $+0.03$, and $-0.04$~mag in $u$, $g$, $c$, and $o$,
respectively. The largest mean offset occurs in $B$, where the model is
$0.15$~mag too bright. Across the first five bolometric epochs, the observed
$R_{BB}$ is nearly constant. A weighted fit in log space at the adopted
Piro explosion epoch gives a slope of $0.00\pm0.20$, compared with the predicted $t^{7/9}$ evolution; no
explosion epoch between MJD~60748 and 60757 removes this discrepancy. We therefore treat the fitted $M_e$ as model dependent.

The peak time provides an independent estimate of the extended-envelope mass. For the first cooling peak from extended material, \citet{Nakar2014} give
\begin{equation}
M_{ext}\approx 8\times10^{-3}\,E_{51}^{0.43}\,\kappa_{0.34}^{-0.87}
\left(\frac{M_{core}}{3\,M_\odot}\right)^{-0.3}
\left(\frac{t_{p}}{1\,{d}}\right)^{1.75}M_\odot ,
\end{equation}
where $t_{p}$ is the rest-frame explosion-to-peak time and $\kappa_{0.34}=\kappa/0.34\,{\rm cm^2\,g^{-1}}$. Adopting $\kappa=0.2\,{\rm cm^2\,g^{-1}}$,  $M_{core}=12\,M_\odot$,  $E_{51}=2.1$, and a peak at MJD~60758.5 gives $t_{p}=3.9$~days and $M_{ext}\simeq0.12\,M_\odot$. Propagating the uncertainties in explosion epoch, peak time, velocity, and core mass, together with the factor-of-two accuracy of the relation, gives $M_{ext}=0.11\,M_\odot$ with a 16--84\% range of $0.04$--$0.26\,M_\odot$. Alternative choices of opacity and explosion parameters shift the estimate by factors of order unity. The relation was calibrated for $M_{core}\simeq2$--$2.5\,M_\odot$ and $t_{p}\le3$~days, so its application here requires some extrapolation.  The explosion epoch dominates that range. The value above uses the adopted reference epoch; the shock-cooling fits of Sect.~\ref{sec:cooling} and Appendix~\ref{app:piro} place it between MJD~$60755.1$ and $60752.5$, giving $t_{p}=3.3$ to $5.8$~days and, since $M_{ext}\propto t_{p}^{1.75}$, $M_{ext}\simeq0.09$ to $0.25\,M_\odot$. The velocity-based form, using the measured \ion{Fe}{ii} $\lambda5018$ velocity of $\simeq6700$~km~s$^{-1}$ at $\approx5\,t_{p}$, gives a consistent value of $0.09\,M_\odot$. We therefore regard $M_{ext}\sim0.1\,M_\odot$ as an order-of-magnitude estimate.

\subsection{Prior sensitivity of the bolometric light-curve fits}
\label{app:priorsens}

The $^{56}$Ni-only, $^{56}$Ni+magnetar and finite-shell CSM fits of
Table~\ref{tab:redback_postshock_fit} were tested against the two prior choices
that most plausibly drive them.
Where the light curve constrains a parameter weakly, its posterior approaches
the prior; the last column of that table gives the ratio of the two widths.
Here we use the adopted priors of Table~\ref{tab:redback_postshock_fit}.
The broader priors used for the shell--wind comparison in Sect.~\ref{sec:csm} give $\ln Z=67.5\pm0.2$ for the shell with $t_{exp}$ free.
Holding $t_{exp}$ fixed at $\texp$ in the $^{56}$Ni+magnetar and
finite-shell CSM fits gives  $\ln Z=71.96\pm0.09$ and $70.00\pm0.15$, against $71.81\pm0.09$ and $69.89\pm0.16$ for the corresponding free-$t_{exp}$ fits, with
every other parameter shifting by less than its free-$t_{exp}$ uncertainty.
The nominal ranking is unchanged. For both hybrid models, the set of epochs entering the likelihood is selected once, at the reference epoch MJD~60754.5, and held fixed, rather than being recomputed at each sampled explosion time. Both models therefore use the same $39$ measurements in the adopted comparison, and the same $38$ in the fit excluding MJD~61027.141, so the evidences are compared within each data set.

Widening the spin-period prior of the $^{56}$Ni+magnetar model from $U(8,18)$ to $U(1,50)$~ms, with every other prior and all sampler settings unchanged,  returns $P_{0}=13.9^{+1.2}_{-0.7}$~ms against $14.0^{+1.4}_{-0.8}$~ms for the adopted run, together with $M_{ej}=11.2^{+2.8}_{-2.5}\,M_{\odot}$, $M_{Ni}=0.13^{+0.11}_{-0.07}\,M_{\odot}$ and $B_{p}=3.1^{+0.6}_{-0.5}\times10^{14}$~G, all within a fraction of their uncertainties of the adopted values. The $84$th percentile of $P_{0}$ lies at $15.0$~ms, far inside the widened bound, and the ratio of the posterior to the prior standard deviation, as listed in Table~\ref{tab:redback_postshock_fit}, falls from $0.41$ to $0.07$, so the spin period is set by the light curve rather than by the window. The evidence decreases, $\ln Z=70.41\pm0.10$ against $71.81\pm0.09$, as expected when the additional prior volume is not repaid by a better fit.

Dropping the final bolometric epoch at MJD~$61027$ and refitting both the $^{56}$Ni+magnetar and finite-shell CSM models with unchanged priors and sampler settings leaves their posteriors stable.  The magnetar fit returns $P_{0}=14.1^{+1.1}_{-0.7}$~ms, $B_{p}=3.0^{+0.7}_{-0.6}\times10^{14}$~G, $M_{ej}=10.3^{+2.9}_{-2.3}\,M_{\odot}$ and $M_{Ni}=0.15^{+0.10}_{-0.08}\,M_{\odot}$, against $14.0^{+1.4}_{-0.8}$~ms, $3.2^{+0.6}_{-0.5}\times10^{14}$~G, $11.5^{+2.9}_{-2.5}\,M_{\odot}$ and $0.15^{+0.12}_{-0.08}\,M_{\odot}$ for the full light curve. The finite shell returns $M_{ej,SN}=3.84^{+0.46}_{-0.67}\,M_{\odot}$, $M_{CSM}=2.19^{+0.94}_{-0.70}\,M_{\odot}$ and $M_{Ni}=0.26^{+0.06}_{-0.05}\,M_{\odot}$, against $3.99^{+0.37}_{-0.59}\,M_{\odot}$, $2.19^{+0.97}_{-0.76}\,M_{\odot}$ and $0.28^{+0.05}_{-0.06}\,M_{\odot}$. Every shift is a small fraction of the corresponding uncertainty. The log-evidence increases by a similar amount for both models, for the magnetar from $71.81\pm0.09$ to $73.47\pm0.09$ and for the finite shell from $69.89\pm0.16$ to $71.52\pm0.16$.

Relaxing the $^{56}$Ni cap in the $^{56}$Ni+magnetar model from
$M_{Ni}<0.4\,M_{\odot}$ to $M_{Ni}<1.2\,M_{\odot}$ returns  $M_{Ni}=0.15^{+0.11}_{-0.08}\,M_{\odot}$, with $P_{0}$ and $B_{p}$ unchanged within their uncertainties, and $\ln Z=70.74\pm0.10$ against $71.81\pm0.09$ for the capped fit. The quoted solution is therefore not driven by the cap. The $\sigma_{post}/\sigma_{prior}$ ratios for $f_{Ni}$ and $M_{Ni}$ fall from  $0.94$ and $0.91$ to $0.32$ and $0.29$ once the cap is relaxed, but this narrowing reflects a one-sided constraint rather than a measurement.  The profile likelihood, obtained by re-maximising the likelihood over all other parameters at each fixed $M_{Ni}$, is flat to $\Delta\chi^{2}<1$ over $M_{Ni}=0.04$--$0.15\,M_{\odot}$ and rises slowly above it, reaching $\Delta\chi^{2}=4$ at $0.34\,M_{\odot}$. The two profiles agree over the mass range relevant to the limit, because the likelihood maximum at each of these masses lies within both sets of allowed parameter bounds. The bolometric light curve therefore bounds the $^{56}$Ni mass of this model from above, $M_{Ni}\lesssim0.34\,M_{\odot}$ at $\Delta\chi^{2}=4$, without determining it (Sect.~\ref{sec:magnetar}).

 The inferred $B_{p}$ ranges from $3.0$ to
$3.6\times10^{14}$~G across the tests described above, $P_{0}$ remains within $13.9$--$14.1$~ms, and $M_{ej}$ and $M_{Ni}$
remain consistent within their respective uncertainties. Repeating
the adopted fit with twice as many live points gives $B_{p}=3.12^{+0.59}_{-0.51}\times10^{14}$~G and $\ln Z=71.86\pm0.06$, consistent with the adopted run. The spread across the prior variants is therefore comparable to the width quoted at the adopted priors in Table~\ref{tab:redback_postshock_fit}.

\subsection{A lower limit on $M_{Ni}$ for radioactive powering}
\label{app:katz}
\begingroup

How much $^{56}$Ni would be needed if radioactive decay alone
powered SN~2025few? We use the time-weighted luminosity integral
of \citet{Katz2013} to obtain a lower limit without specifying
how rapidly radiation diffuses out of the ejecta. The key
requirement is that the energy still stored in radiation cannot
be negative.

For homologously expanding, radiation-dominated ejecta, the
trapped radiation energy $E$ satisfies
\begin{equation}
\label{eq:katz_energy}
\frac{dE}{dt}=-\frac{E}{t}+Q_{\rm dep}+Q_{\rm eng}-L ,
\end{equation}
where $t$ is time since explosion, $L$ is the bolometric
luminosity, and $Q_{\rm dep}$ and $Q_{\rm eng}$ are the rates
of radioactive and additional energy deposition, respectively.
Multiplication by $t$ absorbs the adiabatic loss term into
$d(tE)/dt$. Defining $I_L(t)=\int_0^t t'L(t')\,dt'$ and
$I_Q(t)=\int_0^t t'Q_{\rm dep}(t')\,dt'$, we write
the time-weighted energy residual as
\begin{equation}
\label{eq:katz_IL_IQ}
I_Q(t)-I_L(t)\simeq tE(t)-[ET+QT_{\rm eng}(t)] .
\end{equation}
Here $ET=t_iE(t_i)$ describes the radiation present at the onset
of homologous expansion, whereas
$QT_{\rm eng}(t)=\int_{t_i}^t t'Q_{\rm eng}(t')\,dt'$
accounts for subsequent non-radioactive heating
\citep{Shussman2016,Nakar2016,Rodriguez2024}.
For comparison, \citet{Bose2021} report the aggregate non-radioactive excess as $ET$ for SN~2018gk.
We neglect the difference between $I_Q$ and $I_L$ accumulated
before $t_i$. Since $E(t)$, $ET$, and $QT_{\rm eng}(t)$ are non-negative,
\begin{equation}
\label{eq:katz_ETbound}
ET+QT_{\rm eng}(t)\geq I_L(t)-I_Q(t) .
\end{equation}
If $I_L>I_Q$, non-radioactive sources must supply at least
the difference. Otherwise, the lower limit is zero.

The dash-dotted green curve in Fig.~\ref{fig:katz_radioactive_test}
is fitted to the cumulative time-weighted luminosity $I_L$ at
four epochs between +98.7 and +145.4 days. These integrals are
correlated because each includes the same early light curve.
We therefore regard this fit as illustrative. The solid blue
curve, by contrast, fits the observed luminosities directly at
the same four epochs and illustrates why we retain $tE(t)$.
Across this interval, $Q_{\rm dep}\simeq L$,
so the residual remains nearly constant at about $5.7\times10^{55}$~erg~s. If radioactivity is
the only source, this residual equals $tE(t)$. In that case,
the nearly constant residual implies that the stored radiation
energy $E(t)$ decreases approximately as $1/t$ over this interval.
The fit allows zero additional heating but does not establish
its absence. Determining whether the residual subsequently
approaches zero would require more continuous bolometric
coverage extending to later epochs.

\citet{Rodriguez2024} use the opposite difference,
$LT_{\rm -nuc}=I_L-I_Q$, and estimate the non-radioactive
contribution when $tE(t)$ is negligible. Their approximate
criterion of $t\gtrsim4t_{\rm peak}$ corresponds to day~189
for SN~2025few ($t_{\rm peak}=47.3$~days). Our four points span
only $2.1$--$3.1\,t_{\rm peak}$. We exclude the isolated
day~265.5 measurement from the integral test because it would
require interpolation across a 120-day gap.

\paragraph{Radioactive powering alone.}
We integrate $tL(t)$ by the trapezoidal rule using the UVOIR
light curve of Sect.~\ref{sec:bolometric}. For the
$^{56}$Ni decay chain we assume local positron deposition and
a $\gamma$-ray deposition fraction
$1-\exp[-(t_{0\gamma}/t)^2]$ \citep{Jeffery1999}.
Let $I_{Q,1}$ denote the deposition integral for $1\,M_\odot$
of $^{56}$Ni at fixed escape time $t_{0\gamma}$. For radioactive
powering alone ($ET=QT_{\rm eng}=0$), $I_Q(t)\geq I_L(t)$.
Since deposition scales linearly with $M_{Ni}$,
\begin{equation}
\frac{M_{Ni}}{M_\odot}\geq\frac{I_L(t)}{I_{Q,1}(t)} .
\end{equation}
This inequality must hold at every observed epoch through
+145.4 days. The largest value of the ratio therefore sets the
minimum $^{56}$Ni mass required for radioactive powering alone.
Complete trapping maximizes deposition and gives the weakest
limit. 

At $+145.4$~days the inequality requires only $0.70\,M_\odot$, but the ratio peaks at $+98.7$~days, where the minimum rises to $0.76\,M_\odot$
Propagating the luminosity and distance uncertainties gives
an uncertainty of about $0.05\,M_\odot$ on this threshold.
Varying the explosion epoch among the fitted values shifts it
by less than $0.02\,M_\odot$.

The $0.88\,M_\odot$ solution of Sect.~\ref{sec:Nionly} passes
this test at its inferred $t_{0\gamma}\simeq208$~days.
Faster escape raises the minimum to $0.87$ and $0.93\,M_\odot$
for $t_{0\gamma}=114$ and 100~days, respectively.
The four tail luminosities alone constrain the escape time poorly.

\paragraph{Adopting the nebular $M_{Ni}$.}
Assigning the underlying blue continuum to a non-radioactive
source gives $M_{Ni}=0.28\,M_\odot$ for the line-emitting
component (Sect.~\ref{sec:neb_model}). At this mass, even
complete trapping supplies only about 40\% of
$I_L=3.8\times10^{56}$~erg~s by +145.4 days. The remaining
$\gtrsim2.3\times10^{56}$~erg~s must come from initial radiation
or subsequent heating. More generally, for $M_{Ni}\leq0.30\,M_\odot$, a round value just above the nebular estimate, the minimum non-radioactive fraction of $I_L$ at this epoch is $1-0.30/0.70\approx0.57$; at the hybrid fit's $0.34\,M_\odot$ upper limit (Appendix~\ref{app:priorsens}) it is $0.51$.

For the extended material in
Appendix~\ref{app:piro}, even retaining the adopted
$E_e=1.05\times10^{50}$~erg entirely as radiation at day~1
would supply only $9.1\times10^{54}$~erg~s, about 4\% of this
deficit at $0.28\,M_\odot$. If this material accounts for all
of $ET$, subsequent heating must supply at least about 55\%
of $I_L$ for $M_{Ni}\leq0.30\,M_\odot$.
The integral alone cannot distinguish between
circumstellar interaction and a central engine.

The size of the deficit depends on the continuum assignment.
Attributing the full nebular flux to radioactivity instead gives
of order $0.7\,M_\odot$, close to the complete-trapping minimum.
The 60\% lower limit is therefore conditional on the adopted
spectral decomposition.

\par\endgroup

\begin{figure}[!tb]
\centering
\includegraphics[width=0.8\linewidth]{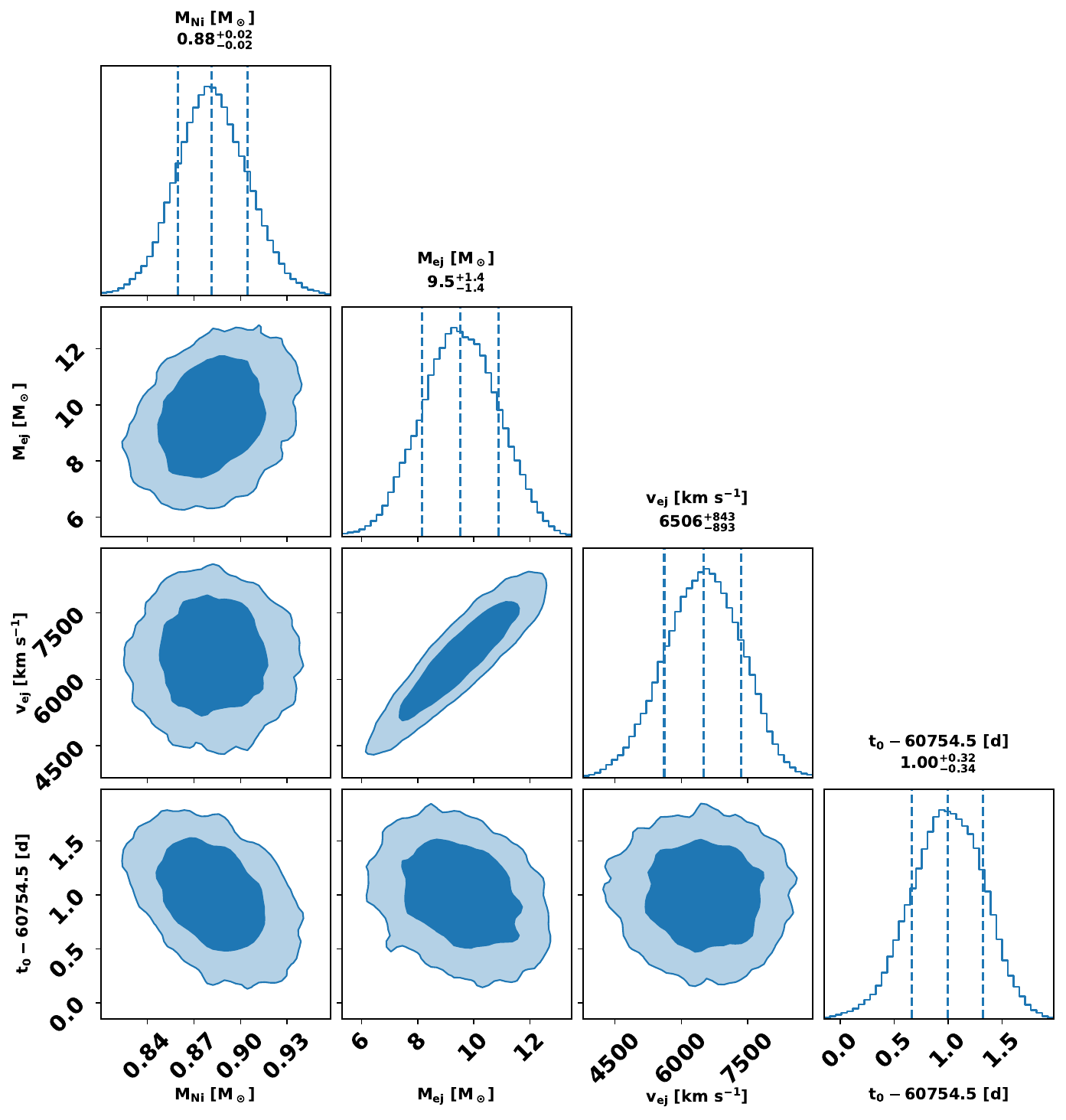}
\caption{Corner plot of the posterior distributions of the $^{56}$Ni-only Arnett model parameters computed within the \texttt{redback} framework for the bolometric light curve of SN~2025few. Contours enclose the 68\% and 95\% posterior credible regions.}
\label{fig:arnett_corner}
\end{figure}

\begin{figure}[!tb]
\centering
\includegraphics[width=\linewidth]{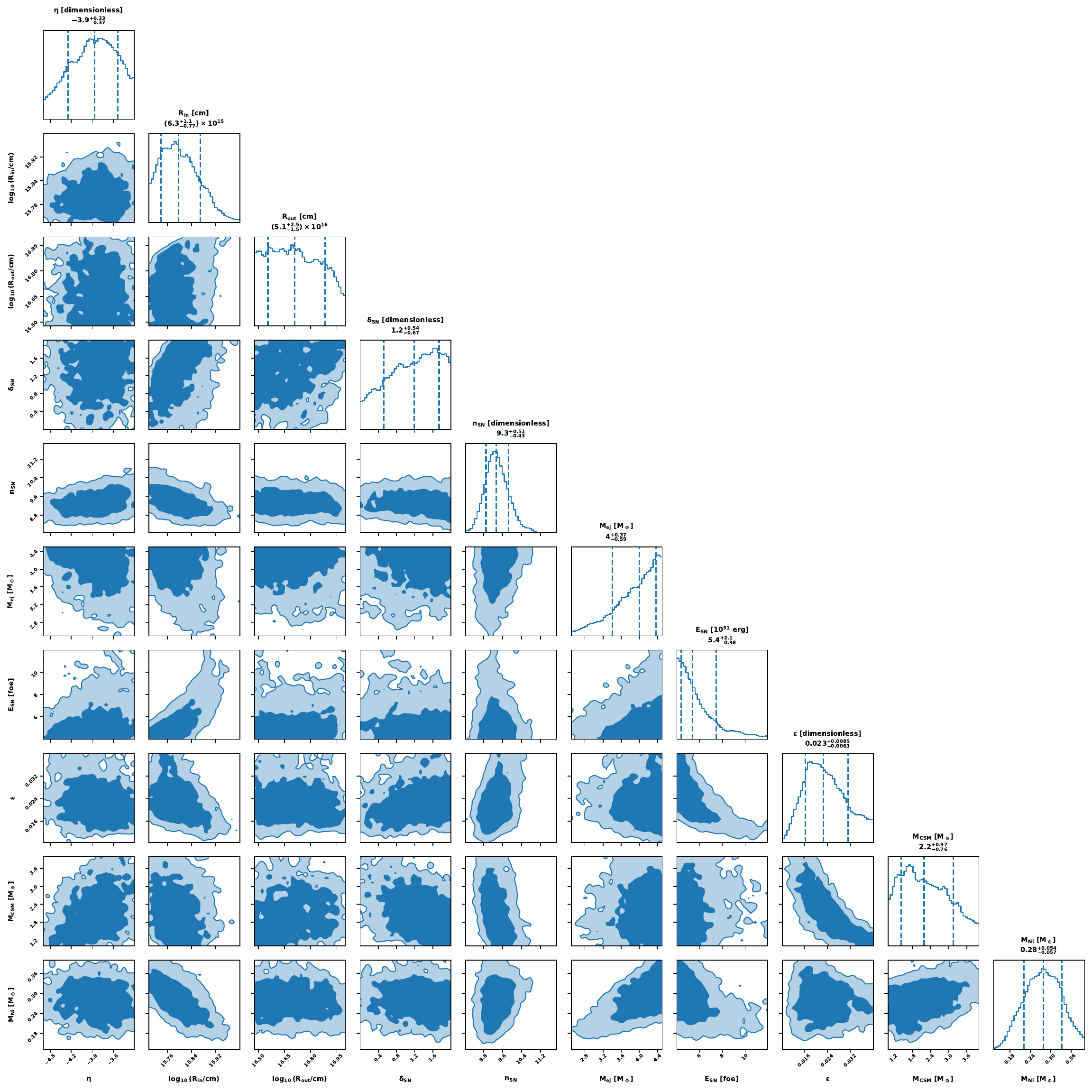}
\caption{Corner plot of the posterior distributions of the finite-shell CSM+$^{56}$Ni model computed with \texttt{redback\_csm} for the bolometric light curve of SN~2025few. The model assumes a finite CSM shell with density $\rho \propto r^{\eta}$ between $R_{in}$ and $R_{out}$ and includes a radioactive $^{56}$Ni contribution. The displayed $^{56}$Ni mass is derived as $M_{Ni}=f_{Ni}M_{ej}$ and was restricted by the adopted hard prior to $M_{Ni}\leq0.40\,M_\odot$. Several CSM parameters retain broad posterior distributions that span substantial fractions of their adopted prior ranges and should not be interpreted as precise independent measurements. Contours enclose the 68\% and 95\% posterior credible regions.}
\label{fig:csm_ni_corner}
\end{figure}

\begin{figure}[!tb]
\centering
\includegraphics[width=0.9\linewidth]{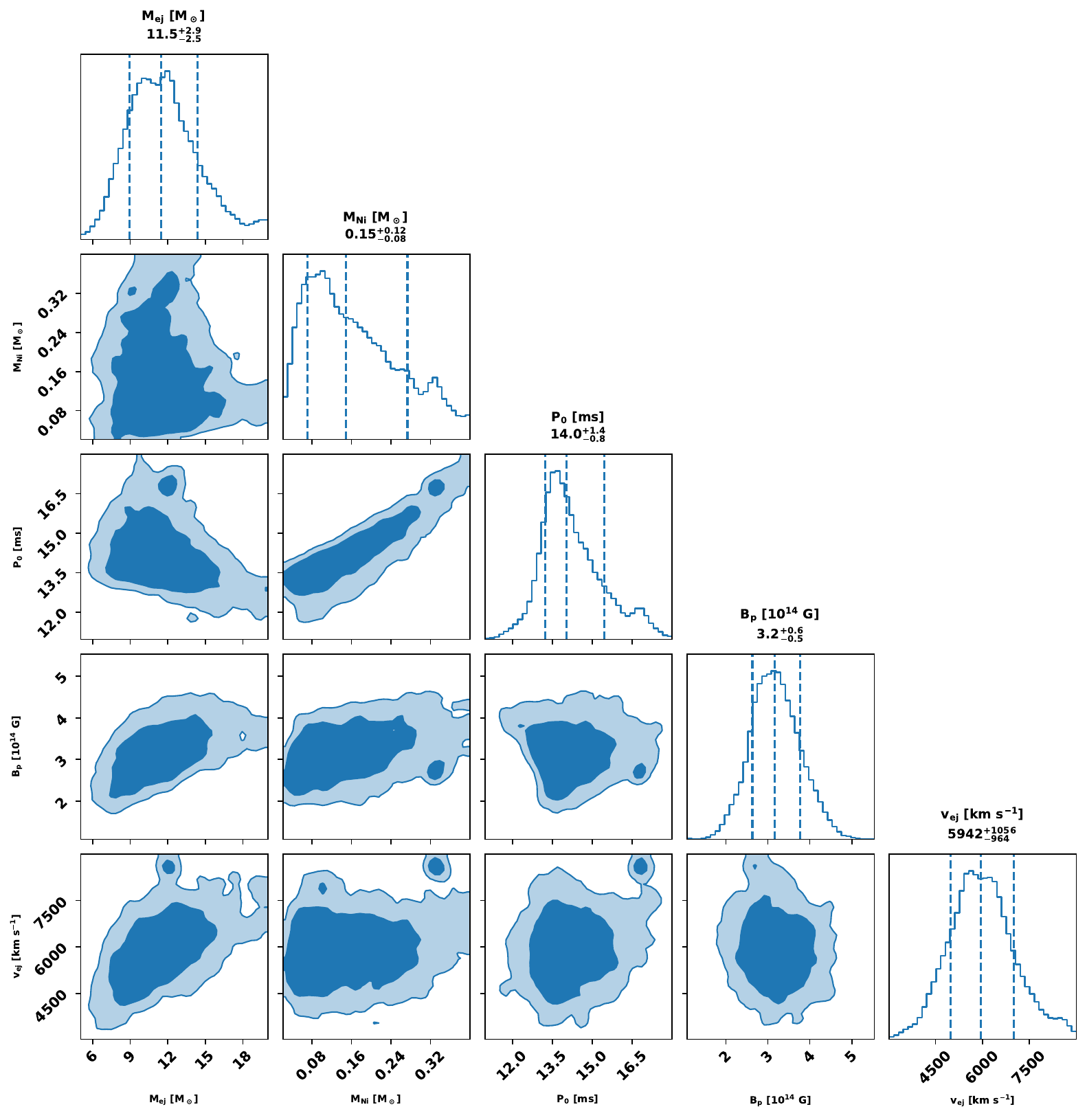}
\caption{Corner plot of the posterior distributions of the combined $^{56}$Ni+magnetar model computed within the \texttt{redback} framework for the bolometric light curve of SN~2025few. The displayed $^{56}$Ni mass is derived as $M_{Ni}=f_{Ni}M_{ej}$ and was restricted by the adopted hard prior to $M_{Ni}\leq0.40\,M_\odot$, which only $16$ of $5172$ posterior samples approach to within $1\%$ (Sect.~\ref{sec:magnetar}). Contours enclose the 68\% and 95\% posterior credible regions.}
\label{fig:magnetar_ni_corner}
\end{figure}

\begin{figure}[!t]
\centering
\includegraphics[width=\linewidth]{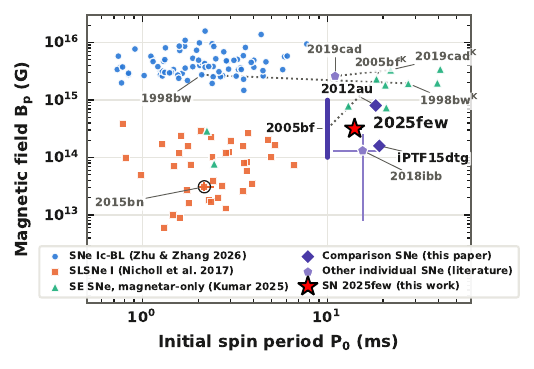}
\caption{Initial spin period versus magnetic-field strength from magnetar light-curve fits. SN~2025few is marked by a star, the comparison SNe of this paper by diamonds, other individual SNe from the literature (SNe~2019cad \citep{Gutierrez2021} and 2018ibb \citep{Schulze2024}) by pentagons, SNe\,Ic-BL by circles, SLSNe\,I (including SN~2015bn) by squares, and magnetar-only fits to SE~SNe by triangles labelled K. The vertical bar shows the range of an alternative estimate for SN~2005bf, while dotted lines connect different fits to the same object.  The error bars for SN~2025few show the central $68\%$ credible intervals of the adopted fit (Table~\ref{tab:redback_postshock_fit}). The plotted values, adopted models, and source references are available at the CDS.}
\label{fig:magnetar_BP}
\end{figure}

\begin{figure}[!htb]
\centering
\includegraphics[width=0.8\linewidth]{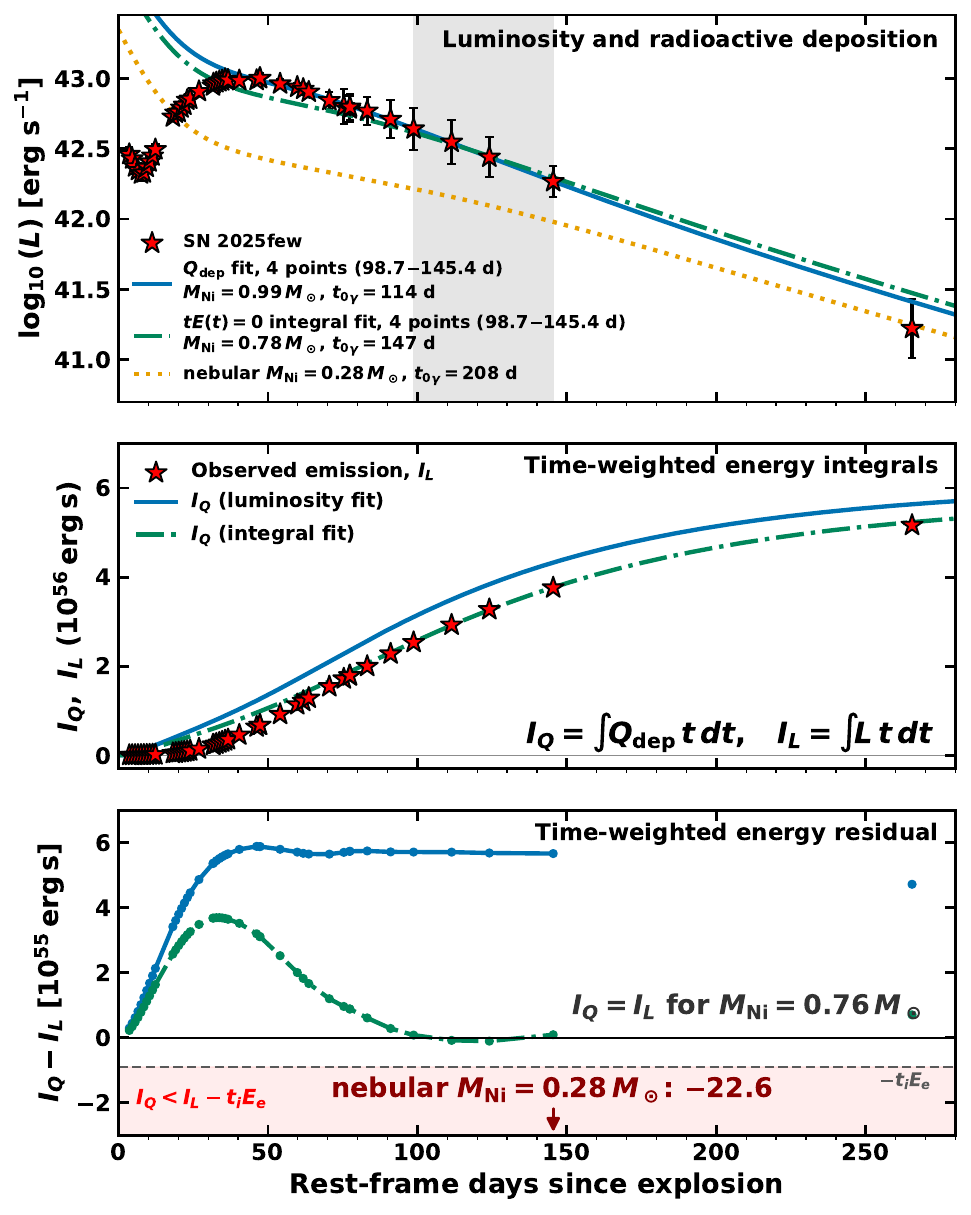}
\caption{ Can radioactive decay alone power SN~2025few?
\textit{Top:} Two radioactive deposition models closely track
the four observed bolometric luminosities (stars) between +98.7
and +145.4 days (shaded interval). The solid blue curve fits these
luminosities directly. The dash-dotted green curve is fitted to the
cumulative time-weighted luminosity at the same four epochs. The dotted orange curve shows deposition
for $t_{0\gamma}=208$~days and a $M_{Ni} = 0.28\,M_\odot$ inferred from nebular spectral synthesis
when the blue continuum is attributed to a non-radioactive
source (Sect.~\ref{sec:neb_model}).
\textit{Middle:} Integrating from explosion reveals the difference
between the fits. The blue model deposits more time-weighted energy
($I_Q$) than is radiated ($I_L$, stars), while the green model
nearly matches $I_L$ at the four fitted epochs.
\textit{Bottom:} The time-weighted energy residual $I_Q-I_L$
is positive where the model curve lies above the stars in the middle panel. The positive blue
residual is consistent with radiation still trapped in the ejecta.
Radioactive powering alone requires the residual to remain non-negative at every sampled epoch through day~145.4. Even with
complete $\gamma$-ray trapping, this requires at least
$0.76\,M_\odot$ of $^{56}$Ni (Appendix~\ref{app:katz}).
For $0.28\,M_\odot$ it leaves a deficit of at least 60\% of $I_L$ at +145.4 days (downward arrow), far exceeding the adopted shock-heated envelope's maximum contribution
(dashed line). The isolated +265.5~days point is excluded from both
fits. The 120-day gap makes its integral and residual uncertain.}
\label{fig:katz_radioactive_test}
\end{figure}



\begin{table*}[!t]
\begin{center}
\small 
\caption{Adopted priors and posterior constraints for the shock-cooling and post-shock bolometric fits of SN~2025few.}
\label{tab:redback_postshock_fit}
\centering
\renewcommand{\arraystretch}{1.1}
\footnotesize
\setlength{\tabcolsep}{3.8pt}
\begin{tabular}{llccc}
\hline\hline
Model & Parameter & Prior & Posterior & $\sigma_{\rm post}/\sigma_{\rm prior}$\tablefootmark{a} \\
\hline
Cooling (CF08)
& $R_{*}$ ($R_{\odot}$) & Log$_{10}$Uniform$\,(0.014$--$907)$ & $63^{+9}_{-8}$ & 0.05 \\
& $t_{exp}$ (MJD) & Gaussian$\,(\texperr)$ & $60755.1^{+0.4}_{-0.5}$ & 0.31 \\
& $E_{K}/M_{ej}$ & fixed, $(3/10)v_{\ion{Fe}{ii}}^{2}$ & $0.18$ & --- \\
& $s_{L}$, $s_{T}$, $s_{R}$ & Log$_{10}$Uniform$\,(10^{-3}$--$2)$ & $1\%$, $13\%$, $24\%$ & 0.19, 0.18, 0.29 \\Extended env. (Piro+2021)
& $R_{e}$ ($R_{\odot}$) & Log$_{10}$Uniform$\,(2$--$1000)$ & $343^{+103}_{-88}$ & 0.16 \\
& $M_{e}$ ($M_{\odot}$) & Log$_{10}$Uniform$\,(10^{-3}$--$6)$ & $0.31^{+0.04}_{-0.04}$ & 0.09 \\
& $E_{e}$ (erg) & Log$_{10}$Uniform$\,(10^{47}$--$10^{51.5})$ & $(1.05^{+0.29}_{-0.22})\times10^{50}$ & 0.10 \\
& $t_{exp}$ (MJD) & $\mathcal{N}(60754.5,2.0)$, $>60751.51$ & $60752.5^{+0.7}_{-0.6}$ & 0.37 \\
& $s_{f}$ & Log$_{10}$Uniform$\,(10^{-3}$--$2)$ & $6.7\%$ & 0.09 \\
\hline
$^{56}$Ni-only
& $t_{exp}$ (MJD) & Trunc. Gaussian$\,(\mu=\texp,\sigma=2.0)$, $\pm2.0$ &  $60755.5\pm0.3$ &  0.30 \\
& $v_{ej}$ (km\,s$^{-1}$) & Trunc. Gaussian$\,(\mu=5430,\sigma=1000)$, $3000$--$9000$ &  $6500\pm900$ &  0.88 \\
& $M_{ej}$ ($M_{\odot}$) & Uniform$\,(1$--$60)$ &  $9.5\pm1.4$ &  0.08 \\
& $f_{Ni}$ & Uniform$\,(0.01$--$0.8)$ &  $0.093^{+0.015}_{-0.011}$ & 0.06 \\
& $M_{Ni}$ ($M_{\odot}$) & Derived &  $0.88\pm0.02$ & 0.002 \\
& $\ln Z$ & -- &  $57.2\pm0.1$ & --- \\
\hline
$^{56}$Ni+magnetar
& $t_{exp}$ (MJD) & Trunc. Gaussian$\,(\mu=\texp,\sigma=2.0)$, $\pm2.0$ & $60753.9^{+0.7}_{-0.7}$ & 0.64  \\
& $v_{ej}$ (km\,s$^{-1}$) & Trunc. Gaussian$\,(\mu=5430,\sigma=1000)$, $3000$--$9000$ & $5940\pm1000$ & 1.07  \\
& $M_{ej}$ ($M_{\odot}$) & Uniform$\,(5$--$20)$ & $11.5^{+2.9}_{-2.5}$ & 0.68  \\
& $f_{Ni}$ & Uniform$\,(0.003$--$0.04)$, $M_{Ni}<0.4\,M_{\odot}$ & $0.013^{+0.013}_{-0.007}$ & 0.94\tablefootmark{b}  \\
& $M_{Ni}$ ($M_{\odot}$) & Derived & $<0.34$ & 0.91  \\
& $P_{0}$ (ms) & Uniform$\,(8$--$18)$ & $14.0^{+1.4}_{-0.8}$ & 0.41  \\
& $P_{0}$ (ms), wide prior\tablefootmark{c} & Uniform$\,(1$--$50)$ & $13.9^{+1.2}_{-0.7}$ & 0.07  \\
& $B_{p}$ ($10^{14}$ G)\tablefootmark{d} & LogUniform$\,(1$--$10)$ & $3.2^{+0.6}_{-0.5}$ & 0.23  \\
& $\ln Z$ & -- & $71.8\pm0.1$ & ---  \\
\hline
$^{56}$Ni+CSM shell
& $t_{exp}$ (MJD) & Trunc. Gaussian$\,(\mu=\texp,\sigma=2.0)$, $\pm2.0$ & $60753.8^{+1.0}_{-0.8}$ & 0.81  \\
& $M_{ej}$ ($M_{\odot}$) & Uniform$\,(2.5$--$4.5)$ & $4.0^{+0.4}_{-0.6}$ & 0.81  \\
& $E_{K}$ ($10^{51}$ erg) & LogUniform$\,(4$--$12)$ & $5.4^{+2.1}_{-1.0}$ & 0.75  \\
& $f_{Ni}$ & LogUniform$\,(0.035$--$0.095)$, $M_{Ni}<0.4\,M_{\odot}$ & $0.071^{+0.012}_{-0.011}$ & 0.64  \\
& $^{56}$Ni ($M_{\odot}$) & Derived & $0.28^{+0.05}_{-0.06}$ & 0.77  \\
& $M_{CSM}$ ($M_{\odot}$) & LogUniform$\,(1$--$4)$ & $2.2^{+1.0}_{-0.8}$ & 0.91  \\
& $\eta$ & Uniform\,($-4.6$ to $-3.3$) & $-3.9\pm0.4$ & 0.86  \\
& $\delta_{SN}$ & Uniform$\,(0$--$2)$ & $1.2^{+0.5}_{-0.7}$ & 0.93  \\
& $n_{SN}$ & Uniform$\,(7$--$14)$ & $9.3\pm0.5$ & 0.24  \\
& $R_{in}$ (cm) & LogUniform$\,(5\times10^{15}$--$10^{16})$ & $(6.3^{+1.1}_{-0.8})\times10^{15}$ & 0.69  \\
& $R_{out}$ (cm) & LogUniform$\,(3\times10^{16}$--$10^{17})$, $R_{out}/R_{in}=4$--$15$ & $(5.1^{+2.5}_{-1.5})\times10^{16}$ & 0.98  \\
& $\epsilon$ & Uniform$\,(0.008$--$0.04)$ & $0.023^{+0.009}_{-0.006}$ & 0.77  \\
& $\ln Z$ & -- & $69.9\pm0.2$ & ---  \\
\hline
$^{56}$Ni+wind CSM\tablefootmark{e}
& $\ln Z$ & -- & $-191.3\pm0.2$ & ---  \\
\hline
\end{tabular}
\tablefoot{Credible intervals are the central 68\% posterior intervals,
rounded to one or two significant figures in the uncertainty; differences from the
corresponding corner plots arise only from rounding. The table gives explosion epochs in MJD. Where shown in the corner plots,
$\Delta t_{exp}$ is the observer-frame offset in days from MJD~60754.5. Also held fixed are $T_{floor}=4000$~K
for the $^{56}$Ni-only and finite-shell CSM models, and $M_{NS}=1.4\,M_{\odot}$
with $\theta_{PB}=\pi/4$ for the $^{56}$Ni+magnetar model, which is a purely
bolometric diffusion calculation and has no temperature floor. The finite-shell
CSM model requires $R_{out}>R_{in}$. The scatter terms $s_{L}$, $s_{T}$ and
$s_{R}$ are fractional. The Piro model is fitted to the broad-band flux
densities and so carries a single fractional scatter $s_{f}$ in place of the
three terms of the CF08 fit (Appendix~\ref{app:piro}). Its density indices are held at $n=10$ and $\delta=1.1$ and its opacity at $0.2$~cm$^{2}$~g$^{-1}$. Figs.~\ref{fig:csm_ni_corner} and
\ref{fig:magnetar_ni_corner} display $M_{Ni}=f_{Ni}M_{ej}$ in place of
$f_{Ni}$.
\tablefoottext{a}{Ratio of the posterior to the prior standard deviation for
each sampled parameter; for derived quantities the posterior is compared with
the prior predictive distribution. Values approaching unity mark parameters on
which the bolometric light curve carries little information.}
\tablefoottext{b}{ The light curve constrains $M_{Ni}$ only weakly: the profile likelihood is flat to $\Delta\chi^{2}<1$ over $0.04$--$0.15\,M_{\odot}$ and the $f_{Ni}$ posterior is $0.94$ of the prior width, so this entry is not a measurement. The $M_{Ni}$ entry is therefore the $\Delta\chi^{2}=4$ upper limit, unchanged when the $0.4\,M_{\odot}$ cap is relaxed to $1.2\,M_{\odot}$; with only 16 of 5172 posterior samples within $1\%$ of the original $0.4\,M_\odot$ cap, the limit is set by the data rather than by the prior (Sect.~\ref{sec:magnetar}).}
\tablefoottext{c}{Spin-period prior-sensitivity test of Appendix~\ref{app:priorsens}; this run gives  $\ln Z=70.4\pm0.1$.}
\tablefoottext{d}{ The interval given is the width at the adopted priors; across the sensitivity tests of Appendix~\ref{app:priorsens} the median ranges from $3.0$ to $3.6\times10^{14}$~G.}
\tablefoottext{e}{The wind evidence is for fixed $t_{exp}$ and the broader priors of Sect.~\ref{sec:csm}.
The corresponding shell fit gives $\ln Z=67.4\pm0.2$. The shell row above
uses the narrower priors listed here and a free $t_{exp}$.}}
\end{center}
\end{table*}

\onecolumn
\section{Online tables}
\label{app:online}
These tables are published as online material with the journal and are
reproduced here for completeness.

\small
\begin{longtable}{rrrcl@{\hspace{8mm}}rrrcl}
\caption{Photometry of SN~2025few.
\label{tab:photometry2025few}}\\
\hline \hline
MJD & mag & mag err\tablefootmark{a} & filter & Facility & MJD & mag & mag err\tablefootmark{a} & filter & Facility \\
\hline
\endfirsthead
\caption{continued.}\\
\hline\hline
MJD & mag & mag err & filter & Facility & MJD & mag & mag err & filter & Facility \\
\hline
\endhead
60758.224 & 18.273 &  0.024 &   $u$ & Swope & 60790.131 & 16.596 &  0.026 &   $r$ & Swope \\
60759.210 & 18.418 &  0.042 &   $u$ & Swope & 60791.068 & 16.628 &  0.027 &   $r$ & MEIA3@TJO \\
60760.208 & 18.601 &  0.051 &   $u$ & Swope & 60791.144 & 16.579 &  0.013 &   $r$ & Swope \\
60761.207 & 18.647 &  0.055 &   $u$ & Swope & 60792.144 & 16.561 &  0.008 &   $r$ & Swope \\
60762.220 & 18.729 &  0.022 &   $u$ & Swope & 60794.028 & 16.535 &  0.010 &   $r$ & NOT \\
60763.214 & 18.795 &  0.051 &   $u$ & Swope & 60796.019 & 16.552 &  0.018 &   $r$ & MEIA3@TJO \\
60764.222 & 18.763 &  0.055 &   $u$ & Swope & 60798.013 & 16.470 &  0.022 &   $r$ & NOT \\
60765.197 & 18.633 &  0.050 &   $u$ & Swope & 60801.968 & 16.519 &  0.039 &   $r$ & MEIA3@TJO \\
60766.204 & 18.523 &  0.060 &   $u$ & Swope & 60803.103 & 16.423 &  0.021 &   $r$ & Swope \\
60767.189 & 18.430 &  0.039 &   $u$ & Swope & 60803.109 & 16.409 &  0.020 &   $r$ & Swope \\
60773.181 & 17.803 &  0.038 &   $u$ & Swope & 60804.296 & 16.333 &  0.026 &   $r$ & ZTF \\  
60774.168 & 17.733 &  0.040 &   $u$ & Swope & 60806.276 & 16.395 &  0.029 &   $r$ & ZTF \\  
60775.191 & 17.802 &  0.048 &   $u$ & Swope & 60810.025 & 16.467 &  0.027 &   $r$ & MEIA3@TJO \\  
60778.152 & 17.556 &  0.054 &   $u$ & Swope & 60810.304 & 16.353 &  0.031 &   $r$ & ZTF \\  
60779.147 & 17.584 &  0.043 &   $u$ & Swope & 60814.380 & 16.524 &  0.018 &   $r$ & ZTF \\  
60782.163 & 17.426 &  0.017 &   $u$ & Swope & 60815.930 & 16.534 &  0.008 &   $r$ & NOT \\
60787.158 & 17.343 &  0.052 &   $u$ & Swope & 60817.249 & 16.449 &  0.033 &   $r$ & ZTF \\
60788.137 & 17.284 &  0.018 &   $u$ & Swope & 60817.976 & 16.501 &  0.034 &   $r$ & MEIA3@TJO \\
60789.172 & 17.294 &  0.013 &   $u$ & Swope & 60819.886 & 16.600 &  0.135 &   $r$ & AsiagoSchmidt \\
60790.136 & 17.304 &  0.017 &   $u$ & Swope & 60820.984 & 16.618 &  0.013 &   $r$ & NOT \\
60791.140 & 17.271 &  0.057 &   $u$ & Swope & 60821.235 & 16.562 &  0.027 &   $r$ & ZTF \\
60792.151 & 17.299 &  0.012 &   $u$ & Swope & 60823.225 & 16.547 &  0.033 &   $r$ & ZTF \\
60794.025 & 17.357 &  0.038 &   $u$ & NOT & 60826.944 & 16.706 &  0.038 &   $r$ & MEIA3@TJO \\
60798.010 & 17.388 &  0.043 &   $u$ & NOT & 60831.270 & 16.606 &  0.029 &   $r$ & ZTF \\
60805.096 & 17.470 &  0.049 &   $u$ & Swope & 60831.921 & 16.821 &  0.020 &   $r$ & MEIA3@TJO \\  
60815.927 & 18.163 &  0.052 &   $u$ & NOT & 60833.235 & 16.657 &  0.029 &   $r$ & ZTF \\
60758.232 & 18.401 &  0.023 &   $B$ & Swope & 60833.909 & 16.848 &  0.014 &   $r$ & MEIA3@TJO \\
60759.204 & 18.495 &  0.020 &   $B$ & Swope & 60834.025 & 16.827 &  0.015 &   $r$ & NOT \\
60760.222 & 18.646 &  0.026 &   $B$ & Swope & 60835.247 & 16.743 &  0.025 &   $r$ & ZTF \\
60761.217 & 18.697 &  0.020 &   $B$ & Swope & 60839.964 & 16.898 &  0.017 &   $r$ & NOT \\
60762.231 & 18.744 &  0.020 &   $B$ & Swope & 60842.198 & 16.850 &  0.028 &   $r$ & ZTF \\
60763.209 & 18.675 &  0.043 &   $B$ & Swope & 60847.998 & 17.049 &  0.015 &   $r$ & NOT \\
60764.203 & 18.547 &  0.032 &   $B$ & Swope & 60850.287 & 17.053 &  0.025 &   $r$ & ZTF \\
60765.208 & 18.478 &  0.021 &   $B$ & Swope & 60850.299 & 17.007 &  0.026 &   $r$ & ZTF \\
60766.199 & 18.379 &  0.026 &   $B$ & Swope & 60853.244 & 17.056 &  0.028 &   $r$ & ZTF \\
60767.185 & 18.291 &  0.040 &   $B$ & Swope & 60855.905 & 17.205 &  0.063 &   $r$ & AsiagoSchmidt \\
60773.173 & 17.679 &  0.026 &   $B$ & Swope & 60856.912 & 17.213 &  0.032 &   $r$ & MEIA3@TJO \\
60774.181 & 17.613 &  0.026 &   $B$ & Swope & 60868.959 & 17.457 &  0.011 &   $r$ & NOT \\
60775.204 & 17.602 &  0.030 &   $B$ & Swope & 60881.929 & 17.691 &  0.011 &   $r$ & NOT \\
60776.168 & 17.503 &  0.023 &   $B$ & Swope & 60903.866 & 18.198 &  0.025 &   $r$ & NOT \\
60777.149 & 17.483 &  0.036 &   $B$ & Swope & 60921.842 & 18.746 &  0.103 &   $r$ & NOT \\
60778.148 & 17.373 &  0.032 &   $B$ & Swope & 61008.190 & 20.561 &  0.123 &   $r$ & MEIA3@TJO \\
60779.158 & 17.342 &  0.025 &   $B$ & Swope & 61010.128 & 20.494 &  0.214 &   $r$ & MEIA3@TJO \\
60782.159 & 17.181 &  0.035 &   $B$ & Swope & 61027.143 & 21.176 &  0.069 &   $r$ & NOT \\
60786.965 & 17.137 &  0.080 &   $B$ & MEIA3@TJO & 60759.219 & 18.465 &  0.022 &   $i$ & Swope \\
60787.156 & 17.030 &  0.023 &   $B$ & Swope & 60760.204 & 18.519 &  0.019 &   $i$ & Swope \\
60788.133 & 17.073 &  0.022 &   $B$ & Swope & 60760.214 & 18.511 &  0.018 &   $i$ & Swope \\
60789.176 & 17.058 &  0.022 &   $B$ & Swope & 60761.203 & 18.473 &  0.020 &   $i$ & Swope \\
60789.970 & 17.086 &  0.021 &   $B$ & MEIA3@TJO & 60762.214 & 18.448 &  0.021 &   $i$ & Swope \\
60790.128 & 17.029 &  0.025 &   $B$ & Swope & 60763.225 & 18.357 &  0.022 &   $i$ & Swope \\
60791.075 & 17.114 &  0.021 &   $B$ & MEIA3@TJO & 60765.193 & 18.094 &  0.035 &   $i$ & Swope \\
60791.137 & 16.974 &  0.026 &   $B$ & Swope & 60766.213 & 17.990 &  0.022 &   $i$ & Swope \\
60792.156 & 17.026 &  0.019 &   $B$ & Swope & 60767.199 & 17.872 &  0.038 &   $i$ & Swope \\
60794.031 & 16.934 &  0.033 &   $B$ & NOT & 60773.181 & 17.372 &  0.025 &   $i$ & Swope \\
60796.030 & 17.066 &  0.034 &   $B$ & MEIA3@TJO & 60774.168 & 17.278 &  0.024 &   $i$ & Swope \\
60798.015 & 16.963 &  0.048 &   $B$ & NOT & 60775.192 & 17.216 &  0.015 &   $i$ & Swope \\
60801.979 & 17.116 &  0.063 &   $B$ & MEIA3@TJO & 60776.175 & 17.160 &  0.025 &   $i$ & Swope \\
60803.128 & 16.986 &  0.028 &   $B$ & Swope & 60777.156 & 17.108 &  0.016 &   $i$ & Swope \\
60803.130 & 16.994 &  0.032 &   $B$ & Swope & 60778.155 & 17.076 &  0.020 &   $i$ & Swope \\
60810.036 & 17.263 &  0.039 &   $B$ & MEIA3@TJO & 60779.148 & 16.994 &  0.028 &   $i$ & Swope \\
60815.932 & 17.395 &  0.048 &   $B$ & NOT & 60782.169 & 16.900 &  0.028 &   $i$ & Swope \\
60817.987 & 17.528 &  0.031 &   $B$ & MEIA3@TJO & 60786.956 & 16.775 &  0.037 &   $i$ & MEIA3@TJO \\
60822.919 & 17.825 &  0.031 &   $B$ & MEIA3@TJO & 60787.165 & 16.734 &  0.022 &   $i$ & Swope \\
60826.956 & 17.875 &  0.050 &   $B$ & MEIA3@TJO & 60788.143 & 16.687 &  0.012 &   $i$ & Swope \\
60831.932 & 18.208 &  0.057 &   $B$ & MEIA3@TJO & 60789.168 & 16.666 &  0.021 &   $i$ & Swope \\
60833.920 & 18.107 &  0.049 &   $B$ & MEIA3@TJO & 60790.133 & 16.643 &  0.030 &   $i$ & Swope \\
60839.967 & 18.159 &  0.022 &   $B$ & NOT & 60791.066 & 16.640 &  0.031 &   $i$ & MEIA3@TJO \\
60848.002 & 18.434 &  0.041 &   $B$ & NOT & 60791.146 & 16.625 &  0.014 &   $i$ & Swope \\
60855.926 & 18.622 &  0.045 &   $B$ & AsiagoSchmidt & 60792.146 & 16.590 &  0.015 &   $i$ & Swope \\
60856.924 & 18.381 &  0.068 &   $B$ & MEIA3@TJO & 60794.029 & 16.544 &  0.025 &   $i$ & NOT \\
60868.963 & 18.848 &  0.064 &   $B$ & NOT & 60796.015 & 16.589 &  0.016 &   $i$ & MEIA3@TJO \\
60881.932 & 19.000 &  0.058 &   $B$ & NOT & 60798.014 & 16.509 &  0.039 &   $i$ & NOT \\
60903.870 & 19.223 &  0.066 &   $B$ & NOT & 60801.964 & 16.523 &  0.044 &   $i$ & MEIA3@TJO \\
61027.147 & 22.194 &  0.092 &   $B$ & NOT & 60803.111 & 16.379 &  0.030 &   $i$ & Swope \\
60758.221 & 18.177 &  0.015 &   $g$ & Swope & 60803.113 & 16.611 &  0.217 &   $i$ & Swope \\
60759.213 & 18.263 &  0.013 &   $g$ & Swope & 60810.021 & 16.429 &  0.028 &   $i$ & MEIA3@TJO \\
60760.212 & 18.382 &  0.019 &   $g$ & Swope & 60815.931 & 16.442 &  0.017 &   $i$ & NOT \\
60761.211 & 18.454 &  0.012 &   $g$ & Swope & 60817.972 & 16.469 &  0.033 &   $i$ & MEIA3@TJO \\
60762.224 & 18.459 &  0.014 &   $g$ & Swope & 60819.891 & 16.490 &  0.048 &   $i$ & AsiagoSchmidt \\
60763.219 & 18.396 &  0.013 &   $g$ & Swope & 60820.985 & 16.495 &  0.018 &   $i$ & NOT \\
60764.218 & 18.253 &  0.035 &   $g$ & Swope & 60829.973 & 16.590 &  0.045 &   $i$ & AsiagoSchmidt \\
60765.200 & 18.182 &  0.018 &   $g$ & Swope & 60831.917 & 16.671 &  0.026 &   $i$ & MEIA3@TJO \\
60766.208 & 18.067 &  0.015 &   $g$ & Swope & 60833.906 & 16.664 &  0.018 &   $i$ & MEIA3@TJO \\
60767.192 & 17.939 &  0.015 &   $g$ & Swope & 60834.026 & 16.634 &  0.021 &   $i$ & NOT \\
60773.183 & 17.414 &  0.014 &   $g$ & Swope & 60839.965 & 16.680 &  0.027 &   $i$ & NOT \\
60774.170 & 17.331 &  0.016 &   $g$ & Swope & 60847.999 & 16.834 &  0.016 &   $i$ & NOT \\
60775.194 & 17.283 &  0.020 &   $g$ & Swope & 60855.911 & 17.031 &  0.043 &   $i$ & AsiagoSchmidt \\
60776.177 & 17.203 &  0.016 &   $g$ & Swope & 60856.909 & 17.078 &  0.031 &   $i$ & MEIA3@TJO \\
60777.154 & 17.163 &  0.022 &   $g$ & Swope & 60868.960 & 17.277 &  0.017 &   $i$ & NOT \\
60778.151 & 17.075 &  0.021 &   $g$ & Swope & 60881.930 & 17.574 &  0.012 &   $i$ & NOT \\
60779.149 & 17.032 &  0.017 &   $g$ & Swope & 60903.867 & 18.115 &  0.025 &   $i$ & NOT \\
60782.165 & 16.927 &  0.013 &   $g$ & Swope & 61027.145 & 21.008 &  0.066 &   $i$ & NOT \\
60786.960 & 16.803 &  0.041 &   $g$ & MEIA3@TJO & 60842.963 & 15.976 &  0.090 &   $J$ & NOT \\
60787.161 & 16.777 &  0.011 &   $g$ & Swope & 60872.909 & 16.740 &  0.051 &   $J$ & NOT \\
60788.139 & 16.760 &  0.013 &   $g$ & Swope & 60895.871 & 17.223 &  0.047 &   $J$ & NOT \\
60789.169 & 16.717 &  0.011 &   $g$ & Swope & 60924.847 & 17.681 &  0.040 &   $J$ & NOT \\
60789.966 & 16.744 &  0.044 &   $g$ & MEIA3@TJO & 60842.972 & 15.270 &  0.064 &   $H$ & NOT \\
60790.134 & 16.701 &  0.018 &   $g$ & Swope & 60872.901 & 15.798 &  0.058 &   $H$ & NOT \\
60791.070 & 16.713 &  0.046 &   $g$ & MEIA3@TJO & 60895.879 & 16.090 &  0.033 &   $H$ & NOT \\
60791.143 & 16.690 &  0.016 &   $g$ & Swope & 60842.980 & 14.385 &  0.134 &   $K$ & NOT \\
60792.148 & 16.695 &  0.021 &   $g$ & Swope & 60872.918 & 14.973 &  0.186 &   $K$ & NOT \\
60796.023 & 16.653 &  0.022 &   $g$ & MEIA3@TJO & 60895.887 & 15.222 &  0.176 &   $K$ & NOT \\
60801.972 & 16.696 &  0.053 &   $g$ & MEIA3@TJO & 61074.119 & 18.353 &  0.206 &   $K$ & NOT \\
60803.115 & 16.677 &  0.029 &   $g$ & Swope & 60757.450 & 18.310 &  0.037 &   $c$ & ATLAS \\
60803.116 & 16.643 &  0.033 &   $g$ & Swope & 60758.500 & 18.251 &  0.035 &   $c$ & ATLAS \\
60804.247 & 16.668 &  0.027 &   $g$ & ZTF & 60761.530 & 18.463 &  0.049 &   $c$ & ATLAS \\
60806.226 & 16.658 &  0.028 &   $g$ & ZTF & 60762.460 & 18.495 &  0.042 &   $c$ & ATLAS \\
60810.029 & 16.812 &  0.026 &   $g$ & MEIA3@TJO & 60791.430 & 16.636 &  0.011 &   $c$ & ATLAS \\
60810.269 & 16.713 &  0.028 &   $g$ & ZTF & 60792.400 & 16.659 &  0.008 &   $c$ & ATLAS \\
60814.302 & 17.010 &  0.023 &   $g$ & ZTF & 60813.350 & 16.680 &  0.011 &   $c$ & ATLAS \\
60815.929 & 16.989 &  0.026 &   $g$ & NOT & 60814.360 & 16.703 &  0.011 &   $c$ & ATLAS \\
60817.258 & 16.994 &  0.031 &   $g$ & ZTF & 60817.500 & 16.778 &  0.014 &   $c$ & ATLAS \\
60817.980 & 17.059 &  0.025 &   $g$ & MEIA3@TJO & 60818.340 & 16.798 &  0.010 &   $c$ & ATLAS \\
60819.881 & 17.166 &  0.076 &   $g$ & AsiagoSchmidt & 60821.350 & 16.881 &  0.011 &   $c$ & ATLAS \\
60821.268 & 17.194 &  0.030 &   $g$ & ZTF & 60822.350 & 16.893 &  0.012 &   $c$ & ATLAS \\
60822.912 & 17.328 &  0.065 &   $g$ & MEIA3@TJO & 60825.310 & 16.964 &  0.012 &   $c$ & ATLAS \\
60823.283 & 17.221 &  0.030 &   $g$ & ZTF & 60826.300 & 16.972 &  0.013 &   $c$ & ATLAS \\
60825.196 & 17.318 &  0.030 &   $g$ & ZTF & 60844.290 & 17.340 &  0.014 &   $c$ & ATLAS \\
60826.948 & 17.369 &  0.054 &   $g$ & MEIA3@TJO & 60847.280 & 17.458 &  0.017 &   $c$ & ATLAS \\
60831.213 & 17.401 &  0.035 &   $g$ & ZTF & 60851.300 & 17.486 &  0.022 &   $c$ & ATLAS \\
60831.925 & 17.536 &  0.043 &   $g$ & MEIA3@TJO & 60874.270 & 17.868 &  0.050 &   $c$ & ATLAS \\
60833.227 & 17.429 &  0.038 &   $g$ & ZTF & 60878.270 & 17.880 &  0.125 &   $c$ & ATLAS \\
60833.913 & 17.535 &  0.032 &   $g$ & MEIA3@TJO & 60995.640 & 19.951 &  0.231 &   $c$ & ATLAS \\
60834.022 & 17.542 &  0.017 &   $g$ & NOT & 60740.560 & $>21.055$ & \ldots &   $o$ & ATLAS \\
60835.203 & 17.531 &  0.037 &   $g$ & ZTF & 60742.440 & $>20.695$ & \ldots &   $o$ & ATLAS \\
60839.961 & 17.679 &  0.015 &   $g$ & NOT & 60743.420 & $>19.549$ & \ldots &   $o$ & ATLAS \\
60842.228 & 17.686 &  0.036 &   $g$ & ZTF & 60744.410 & $>19.189$ & \ldots &   $o$ & ATLAS \\
60846.253 & 17.849 &  0.041 &   $g$ & ZTF & 60745.430 & $>19.675$ & \ldots &   $o$ & ATLAS \\
60847.994 & 17.817 &  0.031 &   $g$ & NOT & 60747.560 & $>18.675$ & \ldots &   $o$ & ATLAS \\
60853.195 & 17.929 &  0.046 &   $g$ & ZTF & 60748.390 & $>19.436$ & \ldots &   $o$ & ATLAS \\
60855.897 & 17.961 &  0.046 &   $g$ & AsiagoSchmidt & 60750.600 & $>19.867$ & \ldots &   $o$ & ATLAS \\
60856.916 & 18.143 &  0.038 &   $g$ & MEIA3@TJO & 60751.510 & $>20.427$ & \ldots &   $o$ & ATLAS \\
60868.955 & 18.137 &  0.014 &   $g$ & NOT & 60752.480 & $>20.037$ & \ldots &   $o$ & ATLAS \\
60881.924 & 18.445 &  0.022 &   $g$ & NOT & 60755.470 & $>17.800$ & \ldots &   $o$ & ATLAS \\
60903.862 & 18.709 &  0.026 &   $g$ & NOT & 60756.480 & 18.651 &  0.051 &   $o$ & ATLAS \\
61027.141 & 21.327 &  0.052 &   $g$ & NOT & 60759.480 & 18.517 &  0.040 &   $o$ & ATLAS \\
60758.229 & 18.319 &  0.023 &   $V$ & Swope & 60760.360 & 18.482 &  0.043 &   $o$ & ATLAS \\
60759.201 & 18.327 &  0.019 &   $V$ & Swope & 60763.480 & 18.363 &  0.041 &   $o$ & ATLAS \\
60760.218 & 18.491 &  0.022 &   $V$ & Swope & 60764.480 & 18.290 &  0.047 &   $o$ & ATLAS \\
60761.214 & 18.473 &  0.022 &   $V$ & Swope & 60765.480 & 18.122 &  0.029 &   $o$ & ATLAS \\
60762.227 & 18.526 &  0.018 &   $V$ & Swope & 60766.470 & 17.925 &  0.029 &   $o$ & ATLAS \\
60763.204 & 18.415 &  0.025 &   $V$ & Swope & 60767.440 & 17.967 &  0.027 &   $o$ & ATLAS \\
60764.199 & 18.301 &  0.044 &   $V$ & Swope & 60768.480 & 17.792 &  0.025 &   $o$ & ATLAS \\
60765.204 & 18.193 &  0.034 &   $V$ & Swope & 60769.370 & 17.668 &  0.052 &   $o$ & ATLAS \\
60766.195 & 18.113 &  0.022 &   $V$ & Swope & 60770.390 & 17.658 &  0.187 &   $o$ & ATLAS \\
60767.182 & 17.967 &  0.021 &   $V$ & Swope & 60771.350 & 17.509 &  0.022 &   $o$ & ATLAS \\
60773.171 & 17.424 &  0.031 &   $V$ & Swope & 60772.380 & 17.475 &  0.026 &   $o$ & ATLAS \\
60774.178 & 17.331 &  0.021 &   $V$ & Swope & 60774.380 & 17.271 &  0.030 &   $o$ & ATLAS \\
60775.201 & 17.248 &  0.036 &   $V$ & Swope & 60777.550 & 16.965 &  0.358 &   $o$ & ATLAS \\
60776.162 & 17.222 &  0.026 &   $V$ & Swope & 60779.410 & 17.012 &  0.019 &   $o$ & ATLAS \\
60776.165 & 17.229 &  0.025 &   $V$ & Swope & 60780.410 & 17.012 &  0.019 &   $o$ & ATLAS \\
60777.145 & 17.169 &  0.021 &   $V$ & Swope & 60781.420 & 16.959 &  0.018 &   $o$ & ATLAS \\
60778.145 & 17.081 &  0.025 &   $V$ & Swope & 60782.440 & 16.384 &  0.308 &   $o$ & ATLAS \\
60779.156 & 17.057 &  0.025 &   $V$ & Swope & 60789.290 & 16.646 &  0.010 &   $o$ & ATLAS \\
60782.157 & 16.951 &  0.037 &   $V$ & Swope & 60790.390 & 16.607 &  0.010 &   $o$ & ATLAS \\
60786.963 & 16.778 &  0.068 &   $V$ & MEIA3@TJO & 60793.390 & 16.527 &  0.010 &   $o$ & ATLAS \\
60787.154 & 16.771 &  0.027 &   $V$ & Swope & 60797.350 & 16.466 &  0.010 &   $o$ & ATLAS \\
60788.131 & 16.754 &  0.015 &   $V$ & Swope & 60798.390 & 16.456 &  0.009 &   $o$ & ATLAS \\
60789.174 & 16.718 &  0.019 &   $V$ & Swope & 60799.370 & 16.478 &  0.009 &   $o$ & ATLAS \\
60789.968 & 16.698 &  0.037 &   $V$ & MEIA3@TJO & 60800.340 & 16.353 &  0.137 &   $o$ & ATLAS \\
60790.126 & 16.680 &  0.030 &   $V$ & Swope & 60801.260 & 16.407 &  0.038 &   $o$ & ATLAS \\
60791.073 & 16.718 &  0.032 &   $V$ & MEIA3@TJO & 60803.350 & 16.418 &  0.013 &   $o$ & ATLAS \\
60791.135 & 16.690 &  0.016 &   $V$ & Swope & 60804.370 & 16.424 &  0.014 &   $o$ & ATLAS \\
60792.154 & 16.684 &  0.013 &   $V$ & Swope & 60805.360 & 16.376 &  0.014 &   $o$ & ATLAS \\
60794.032 & 16.648 &  0.014 &   $V$ & NOT & 60806.470 & 16.417 &  0.021 &   $o$ & ATLAS \\
60796.027 & 16.641 &  0.024 &   $V$ & MEIA3@TJO & 60807.360 & 16.420 &  0.014 &   $o$ & ATLAS \\
60798.016 & 16.613 &  0.046 &   $V$ & NOT & 60808.360 & 16.402 &  0.013 &   $o$ & ATLAS \\
60801.976 & 16.649 &  0.031 &   $V$ & MEIA3@TJO & 60809.370 & 16.436 &  0.025 &   $o$ & ATLAS \\
60803.121 & 16.562 &  0.032 &   $V$ & Swope & 60810.250 & 16.474 &  0.020 &   $o$ & ATLAS \\
60803.123 & 16.598 &  0.034 &   $V$ & Swope & 60811.390 & 16.464 &  0.010 &   $o$ & ATLAS \\
60810.032 & 16.720 &  0.036 &   $V$ & MEIA3@TJO & 60812.430 & 16.452 &  0.010 &   $o$ & ATLAS \\
60817.983 & 16.773 &  0.040 &   $V$ & MEIA3@TJO & 60815.390 & 16.472 &  0.009 &   $o$ & ATLAS \\
60826.952 & 17.061 &  0.061 &   $V$ & MEIA3@TJO & 60816.360 & 16.486 &  0.009 &   $o$ & ATLAS \\
60831.929 & 17.188 &  0.079 &   $V$ & MEIA3@TJO & 60819.340 & 16.520 &  0.010 &   $o$ & ATLAS \\
60833.917 & 17.250 &  0.026 &   $V$ & MEIA3@TJO & 60820.350 & 16.543 &  0.009 &   $o$ & ATLAS \\
60834.031 & 17.185 &  0.027 &   $V$ & NOT & 60823.320 & 16.557 &  0.017 &   $o$ & ATLAS \\
60839.970 & 17.260 &  0.019 &   $V$ & NOT & 60824.290 & 16.602 &  0.009 &   $o$ & ATLAS \\
60848.005 & 17.425 &  0.024 &   $V$ & NOT & 60827.280 & 16.617 &  0.010 &   $o$ & ATLAS \\
60855.918 & 17.589 &  0.057 &   $V$ & AsiagoSchmidt & 60829.330 & 16.603 &  0.015 &   $o$ & ATLAS \\
60856.920 & 17.648 &  0.041 &   $V$ & MEIA3@TJO & 60830.330 & 16.725 &  0.246 &   $o$ & ATLAS \\
60868.966 & 17.808 &  0.026 &   $V$ & NOT & 60831.330 & 16.672 &  0.020 &   $o$ & ATLAS \\
60903.872 & 18.332 &  0.024 &   $V$ & NOT & 60833.330 & 16.704 &  0.017 &   $o$ & ATLAS \\
60921.848 & 18.634 &  0.039 &   $V$ & NOT & 60834.320 & 16.702 &  0.016 &   $o$ & ATLAS \\
60758.215 & 18.315 &  0.014 &   $r$ & Swope & 60835.320 & 16.752 &  0.015 &   $o$ & ATLAS \\
60759.216 & 18.367 &  0.018 &   $r$ & Swope & 60836.320 & 16.757 &  0.057 &   $o$ & ATLAS \\
60760.201 & 18.427 &  0.013 &   $r$ & Swope & 60837.320 & 16.748 &  0.054 &   $o$ & ATLAS \\
60761.200 & 18.463 &  0.015 &   $r$ & Swope & 60838.350 & 16.734 &  0.016 &   $o$ & ATLAS \\
60762.211 & 18.422 &  0.019 &   $r$ & Swope & 60839.320 & 16.785 &  0.025 &   $o$ & ATLAS \\
60763.222 & 18.343 &  0.017 &   $r$ & Swope & 60840.300 & 16.822 &  0.011 &   $o$ & ATLAS \\
60764.212 & 18.198 &  0.052 &   $r$ & Swope & 60841.300 & 16.835 &  0.021 &   $o$ & ATLAS \\
60765.190 & 18.104 &  0.032 &   $r$ & Swope & 60843.270 & 16.871 &  0.012 &   $o$ & ATLAS \\
60766.210 & 17.984 &  0.020 &   $r$ & Swope & 60853.270 & 17.210 &  0.052 &   $o$ & ATLAS \\
60767.194 & 17.845 &  0.029 &   $r$ & Swope & 60857.260 & 17.133 &  0.020 &   $o$ & ATLAS \\
60773.178 & 17.357 &  0.025 &   $r$ & Swope & 60858.290 & 17.155 &  0.020 &   $o$ & ATLAS \\
60774.164 & 17.301 &  0.011 &   $r$ & Swope & 60862.280 & 17.212 &  0.021 &   $o$ & ATLAS \\
60775.189 & 17.211 &  0.015 &   $r$ & Swope & 60865.280 & 17.284 &  0.029 &   $o$ & ATLAS \\
60776.172 & 17.121 &  0.027 &   $r$ & Swope & 60866.290 & 17.317 &  0.043 &   $o$ & ATLAS \\
60777.152 & 17.072 &  0.018 &   $r$ & Swope & 60867.310 & 17.316 &  0.033 &   $o$ & ATLAS \\
60778.153 & 17.031 &  0.021 &   $r$ & Swope & 60869.280 & 17.347 &  0.019 &   $o$ & ATLAS \\
60779.145 & 16.956 &  0.020 &   $r$ & Swope & 60870.270 & 17.363 &  0.020 &   $o$ & ATLAS \\
60782.167 & 16.847 &  0.029 &   $r$ & Swope & 60872.270 & 17.404 &  0.020 &   $o$ & ATLAS \\
60786.958 & 16.721 &  0.040 &   $r$ & MEIA3@TJO & 60887.250 & 17.758 &  0.041 &   $o$ & ATLAS \\
60787.163 & 16.675 &  0.024 &   $r$ & Swope & 60888.270 & 17.865 &  0.038 &   $o$ & ATLAS \\
60788.141 & 16.649 &  0.012 &   $r$ & Swope & 60889.260 & 17.766 &  0.047 &   $o$ & ATLAS \\
60789.166 & 16.608 &  0.020 &   $r$ & Swope & 60890.260 & 17.802 &  0.076 &   $o$ & ATLAS \\
60789.963 & 16.592 &  0.034 &   $r$ & MEIA3@TJO & 60751.975 & $>19.767$ & \ldots &   $w$ & ATLAS \\
 &  &  &  &  & 60761.163 & 18.458 &  0.022 &   $w$ & ATLAS \\
\hline
\multicolumn{10}{l}{\tablefootmark{a} Uncertainties are $1\sigma$ statistical uncertainties on the galaxy-subtracted photometry.}\\
\multicolumn{10}{l}{$ugri$ magnitudes are on the AB system, while $BV$ and $JHK$ are on the Vega system, with $JHK$ calibrated to 2MASS.}\\
\multicolumn{10}{l}{ATLAS and ZTF entries are forced photometry on difference images, with ATLAS values reported as one-day stacks.}\\
\multicolumn{10}{l}{Magnitudes preceded by $>$ are $3\sigma$ upper limits. The ATLAS $w$ filter spans $\simeq4200$--7200~\AA.}\\
\end{longtable}
\clearpage
\clearpage
\begingroup
\scriptsize
\renewcommand{\arraystretch}{0.92}
\setlength{\tabcolsep}{4pt}
\begin{longtable}{llllllr}
\caption{Journal of spectroscopic observations.\label{tab:specjor}}\\
\toprule
Date UT & MJD & Phase$^{a}$ & Telescope$^{b}$ & Instrument & Grating & Exp.\ (s) \\
\midrule
\endfirsthead

\caption[]{Journal of spectroscopic observations (continued).}\\
\toprule
Date UT & MJD & Phase$^{a}$ & Telescope$^{b}$ & Instrument & Grating & Exp.\ (s) \\
\midrule
\endhead

\midrule
\multicolumn{7}{r}{Continued on next page}\\
\endfoot

\bottomrule
\multicolumn{7}{@{}p{0.98\linewidth}@{}}{\vspace{1mm}\footnotesize \textsuperscript{a} Rest-frame days past
$t_{\rm exp,ref}=\mathrm{MJD}\ \texperr$.\par 
\textsuperscript{b} UH88 is the University of Hawaii 88-inch telescope; NOT is the 2.56-m Nordic Optical Telescope; NTT is the European Southern Observatory's 3.58-m New Technology Telescope; Baade is the Las Campanas Observatory's 6.5-m Magellan Baade telescope; Shane is the Lick Observatory's 120-inch Donald Shane telescope; SSO is the Siding Spring Observatory's 2.3-m Australian National University telescope; Keck is the 10-m W. M. Keck Observatory; GTC is the 10.4-m Gran Telescopio Canarias; and IRTF is the 3-m NASA Infrared Telescope Facility.\par 
\textsuperscript{c} Classification spectrum reported to \href{https://www.wis-tns.org/object/2025few}{TNS}.\par 
\textsuperscript{d} Spectrum obtained from \href{https://www.wiserep.org/object/27727}{WISeREP}.}
\endlastfoot

\multicolumn{7}{c}{Optical}\\
\midrule
\rowcolor{gray!15}
2025 March 24$^{c}$ & 60758.38 & 3.8 & UH88 & SNIFS & B+R & 1800\\
March 31 & 60765.42 & 10.7 & UH88 & SNIFS & B+R & 1800\\
\rowcolor{gray!15}
March 31 & 60766.01 & 11.2 & NOT & ALFOSC & Gr\#4 & 2400\\
April 04 & 60769.23 & 14.4 & NTT & EFOSC2 & Gr\#13 & 1800\\
\rowcolor{gray!15}
April 06 & 60771.24 & 16.3 & Baade & IMACS & Gri-300-17.5 & 900\\
April 06 & 60771.38 & 16.5 & UH88 & SNIFS & B+R & 1800\\
\rowcolor{gray!15}
April 09$^{d}$ & 60774.30 & 19.3 & Shane & Kast & B+R & 1500\\
April 09 & 60774.38 & 19.4 & UH88 & SNIFS & B+R & 1800\\
\rowcolor{gray!15}
April 12 & 60776.52 & 21.5 & SSO & WiFeS & BR3000 & 600\\
April 12 & 60777.49 & 22.4 & UH88 & SNIFS & B+R & 1800\\
\rowcolor{gray!15}
April 14 & 60779.12 & 24.0 & NTT & EFOSC2 & Gr\#13 & 1800\\
April 18 & 60783.01 & 27.8 & NOT & ALFOSC & Gr\#4 & 1800\\
\rowcolor{gray!15}
April 21 & 60786.44 & 31.2 & UH88 & SNIFS & B+R & 1800\\
April 23 & 60788.38 & 33.0 & UH88 & SNIFS & B+R & 1800\\
\rowcolor{gray!15}
April 25 & 60790.47 & 35.1 & UH88 & SNIFS & B+R & 1800\\
April 27 & 60792.02 & 36.6 & NOT & ALFOSC & Gr\#4 & 1800\\
\rowcolor{gray!15}
May 02 & 60797.99   & 42.4 & NOT  & ALFOSC &   Gr\#4    & 600 \\
May 03 & 60798.14 & 42.6 & NTT & EFOSC2 & Gr\#13 & 1950\\
\rowcolor{gray!15}
May 03 & 60798.48 & 42.9 & SSO & WiFeS & BR3000 & 600\\
May 04 & 60799.46 & 43.9 & UH88 & SNIFS & B+R & 1800\\
\rowcolor{gray!15}
May 16 & 60811.30 & 55.4 & UH88 & SNIFS & B+R & 1800\\
May 19 & 60814.39 & 58.4 & UH88 & SNIFS & B+R & 1800\\
\rowcolor{gray!15}
May 20 & 60815.94 & 59.9 & NOT & ALFOSC & Gr\#4 & 900\\
May 22 & 60817.00 & 61.0 & NTT & EFOSC2 & Gr\#13 & 1500\\
\rowcolor{gray!15}
May 25 & 60820.41 & 64.3 & UH88 & SNIFS & B+R & 1800\\
May 25 & 60820.99 & 64.9 & NOT  & ALFOSC &   Gr\#4  &   600  \\
\rowcolor{gray!15}
May 26 & 60821.06 & 64.9 & NTT & EFOSC2 & Gr\#13 & 2000\\
May 30 & 60825.35 & 69.1 & UH88 & SNIFS & B+R & 1800\\
\rowcolor{gray!15}
May 30 & 60825.96 & 69.7 & NTT & EFOSC2 & Gr\#13 & 1500\\
June 01$^{d}$ & 60827.01 & 70.7 & NOT & ALFOSC & Gr\#4 & 1200\\
\rowcolor{gray!15}
June 07 & 60833.31 & 76.9 & UH88 & SNIFS & B+R & 1800\\
June 19 & 60845.25 & 88.5 & Keck & LRIS & 400\&8500  & 900\\
\rowcolor{gray!15}
June 20 & 60846.33 & 89.6 & UH88 & SNIFS & B+R & 1800\\
June 21 & 60847.97 & 91.2 & NOT  & ALFOSC &Gr\#4  & 900\\
\rowcolor{gray!15}
July 14 & 60870.98 & 113.6 & NTT & EFOSC2 & Gr\#13 & 1950\\
July 15 & 60871.26 & 113.9 & UH88 & SNIFS & B+R & 1800\\
\rowcolor{gray!15}
July 20 & 60876.89 & 119.4 & NOT & ALFOSC & Gr\#4   & 1200 \\ 
December 31 & 61040.84 & 279.3 & Baade & IMACS & Gri-300-17.5 & 1600\\
\rowcolor{gray!15}
2026 January 15 & 61056.17 & 294.3 & GTC & OSIRIS & R1000B, R1000R & 1200\\
February 19 & 61090.27 & 327.5 & GTC & OSIRIS & R1000B & 900\\
\rowcolor{gray!15}
February 22 & 61092.07 & 329.3 & GTC & OSIRIS & R1000R & 1200\\
\midrule
\multicolumn{7}{c}{Near-IR}\\
\midrule
2025 April 01 & 60766.52 & 11.7 & IRTF & SpeX & Prism & 3586\\
\rowcolor{gray!15}
April 08 & 60773.16 & 18.2 & Baade & FIRE & Prism & 887.6\\
May 04 & 60799.38 & 43.8 & IRTF & SpeX & Prism & 1673\\
\rowcolor{gray!15}
May 11 & 60806.34 & 50.6 & IRTF & SpeX & Prism & 1197\\
June 04 & 60830.07 & 73.7 & Baade & FIRE & Prism & 887.6\\
\rowcolor{gray!15}
June 19 & 60845.24 & 88.5 & IRTF & SpeX & Prism & 956\\
July 02 & 60858.95 & 101.9 & Baade & FIRE & Prism & 760.8\\
\end{longtable}
\endgroup

\begin{table}[!htb]
\centering
\caption{Magnetar parameters inferred from light-curve modelling.}
\label{tab:magnetar_lit}
\setlength{\tabcolsep}{4pt}
\small

\begin{tabular}{llccll}
\toprule
SN & Type & $P_0$ & $B$ & Model & Reference \\
 & & (ms) & ($10^{14}$\,G) & & \\
\midrule
2025few & Ib & $14.0^{+1.4}_{-0.8}$ & $3.2^{+0.6}_{-0.5}$ & magnetar\,+\,$^{56}$Ni & This work \\
iPTF15dtg & Ic & 19.1 & 1.6 & magnetar\,+\,$^{56}$Ni\tablefootmark{a} & \citet{Taddia2019} \\
2012au & Ib & $18.26\pm0.01$ & $8.05\pm0.15$ & magnetar only & \citet{Pandey2021} \\
2005bf & Ib (pec.) & $\sim10$ & $\sim1$--10 & magnetar (nebular phase) & \citet{Maeda2007} \\
 & & $18.4\pm0.2$ & $23.3\pm0.4$ & magnetar only & \citet{Kumar2025} \\
2019cad & Ic & $\sim11$ & $\sim26$ & double $^{56}$Ni\,+\,magnetar\tablefootmark{b} & \citet{Gutierrez2021} \\
 & & $22.0\pm0.3$ & $33.3\pm0.7$ & magnetar only & \citet{Kumar2025} \\
 \midrule
2015bn & SLSN~I & $2.2^{+0.3}_{-0.2}$ & $0.31^{+0.07}_{-0.05}$ & magnetar & \citet{Nicholl2017} \\
2018ibb & SLSN~I & $15.5^{+3.0}_{-4.8}$ & $1.3^{+1.3}_{-1.2}$ & magnetar\,+\,$^{56}$Ni\tablefootmark{c} & \citet{Schulze2024} \\
SNe\,Ic-BL (80) & Ic-BL & $2.0^{+1.8}_{-1.0}$ & $40^{+33}_{-14}$ & magnetar\,+\,$^{56}$Ni & \citet{Zhu2026}\tablefootmark{d} \\
SLSNe\,I (38) & SLSN~I & $2.4^{+1.3}_{-0.9}$ & $0.8^{+1.2}_{-0.6}$ & magnetar & \citet{Nicholl2017}\tablefootmark{d} \\
SE~SNe (6) & Ib/Ibc/Ic & 18--39 & 7--33 & magnetar only & \citet{Kumar2025}\tablefootmark{e} \\
\bottomrule
\end{tabular}
\tablefoot{Parameters depend strongly on the model (magnetar only or with $^{56}$Ni), the fitting code, and the priors; e.g. SN~1998bw has $P=2.1$\,ms and $B=27\times10^{14}$\,G in \citet{Zhu2026} but $P=27$\,ms and $B=19\times10^{14}$\,G in \citet{Kumar2025}. For SN~2025few the priors were $8<P<18$\,ms and $10^{14}<B<10^{15}$\,G (see Table~B.1 of the main paper).
\tablefoottext{a}{Favored model; their magnetar-only fit gives
$P_0=14.8$\,ms, $B=2.6\times10^{14}$\,G.}
\tablefoottext{b}{For $E(B-V)_{\rm host}=0$; with
$E(B-V)_{\rm host}=0.49$\,mag, $P_0=4$\,ms and
$B=12\times10^{14}$\,G.}
\tablefoottext{c}{The magnetar models are considered physically implausible by \citet{Schulze2024}.}
\tablefoottext{d}{Median and 16th--84th percentile range of the sample.}
\tablefoottext{e}{Range for SNe 1997ef, 2005bf, 2007ru, PTF11mnb, 2012au, and 2019cad.}}
\end{table}

\end{appendix}

\end{document}